\documentclass[aap]{imsart}
\makeatletter\def\journal@name{}\makeatother 
\RequirePackage{cmap}
\input{glyphtounicode}\pdfgentounicode=1
\RequirePackage{amsthm,amsmath,amssymb,amsfonts,mathrsfs}
\RequirePackage[numbers]{natbib}
\RequirePackage{mathtools,booktabs,array,enumitem,adjustbox,graphicx,xcolor}
\RequirePackage{algorithm}
\RequirePackage{algorithmicx}
\RequirePackage{algpseudocode}
\RequirePackage[colorlinks,citecolor=blue,linkcolor=blue,urlcolor=blue]{hyperref}
\startlocaldefs
\setpkgattr{title}{case}{} 
\setpkgattr{author}{size}{\normalsize\upshape}
\def\fnms@size#1{#1}\def\snm@size#1{#1} 
\theoremstyle{plain}
\newtheorem{theorem}{Theorem}
\newtheorem{proposition}{Proposition}
\newtheorem{lemma}{Lemma}

\theoremstyle{definition}
\newtheorem{definition}{Definition}

\newcommand{\PP}{\mathbb{P}}
\newcommand{\EE}{\mathbb{E}}
\newcommand{\T}{\mathbb{T}}
\newcommand{\G}{\mathcal{G}}
\newcommand{\Shat}{\widehat{S}}

\newcommand{\1}{\mathbf{1}}
\newcommand{\Sh}{\mathrm{Sh}}
\newcommand{\vol}{\operatorname{vol}}
\numberwithin{equation}{section}
\endlocaldefs

\begin{document}

\begin{frontmatter}
\title{Sharp recovery thresholds for planted cliques and dense subgraphs in random geometric graphs}
\runtitle{Recovering planted cliques and dense subgraphs in RGG}

\begin{aug}
\author[A]{\fnms{Mingao}~\snm{Yuan}\ead[label=e1]{myuan2@utep.edu}}
\address[A]{Department of Mathematical Sciences, The University of Texas at El Paso, El Paso, Texas 79968, USA\printead[presep={,\ }]{e1}}
\end{aug}

\begin{abstract}
We study exact and almost-exact recovery of a planted $k$-clique $S$ or a planted dense subgraph $S$ of size $k$ in a random geometric graph on a fixed-dimensional torus. The $n$ vertices are independently and uniformly distributed on the torus. A pair of vertices not both contained in $S$ is joined by an edge if the distance between them is at most $r_n$. A pair of vertices within $S$ is either always joined (the planted $k$-clique model) or joined whenever the distance between them is at most the dilated radius $\lambda r_n$ for some constant $\lambda>1$ (the planted dense subgraph model). For both models, we establish sharp information-theoretic thresholds for the exact and almost-exact recovery of $S$. Our results show that the geometric structure significantly relaxes the recovery requirements compared to the classical Erd\H{o}s--R\'enyi setting. Moreover, all of these thresholds are attained by polynomial-time algorithms, even when $k$ is bounded in the planted $k$-clique problem. This behavior stands in stark contrast to the classical Erd\H{o}s--R\'enyi setting, where the known polynomial-time algorithms for the planted $k$-clique require $k=\Omega(\sqrt n)$ in the dense regime.
\end{abstract}



\end{frontmatter}

\section{Introduction}\label{sec:intro}

The planted clique problem seeks to identify a subset of $k$ vertices that have been made pairwise adjacent within an otherwise random graph. Its natural generalization, the planted dense subgraph problem, seeks to recover a $k$-vertex subset whose internal edge density exceeds that of the background graph, without requiring the subset to form a clique. For the Erd\H{o}s--R\'enyi graph $G(n,p)$ with constant $p$, the recovery threshold for the planted clique is classical: the clique number of $G(n,p)$ concentrates around $2\log_{1/p}n$ \cite{BE76}, and information-theoretic recovery becomes possible as soon as $k$ exceeds this value by an arbitrarily small multiplicative constant \cite{HWX17}. Moreover, no known polynomial-time algorithm can recover a planted clique with high probability when $k=o(\sqrt{n})$ \cite{Jerrum92,AKS98,DM15}. For the dense subgraph problem, sharp information-theoretic limits for recovery were established in \cite{HWX17,YS21}. The detection of a planted dense subgraph in an Erd\H{o}s--R\'enyi graph is studied in~\cite{AV14,VA15,YS22}.

A common feature of the models above is that the edges appear independently of one another. This assumption is often too restrictive for spatial data. In a protein--protein interaction network, for instance, proteins can be viewed as points in a latent space, and interactions are more likely between proteins that lie close to each other \cite{HRP08}. The random geometric graph (RGG) formalizes this picture: vertices are independent random points in a metric space, and two vertices are joined whenever their distance does not exceed a given radius. The model goes back to Gilbert \cite{Gil61}; a comprehensive treatment is given in \cite{Penrose03}, and a recent survey is \cite{DD23}. Since all edges are driven by the same vertex positions, they are strongly dependent. For example, two neighbors of a vertex are both close to that vertex, and hence they are more likely to be adjacent to each other than in a graph with independent edges. This dependence also creates an abundance of natural cliques and dense subgraphs, because any group of points that falls in a small region of the space is highly connected. As a consequence, it is not clear whether planted structures in an RGG are easier or harder to recover than in the Erd\H{o}s--R\'enyi random graph.

Planted structures in geometric graphs have been investigated from several perspectives. Abbe, Baccelli, and Sankararaman~\cite{ABS21} and Galhotra, Mazumdar, Pal, and Saha~\cite{GMPS23} examine community recovery in random geometric graphs, where the connection radius depends on whether two vertices share a label. This setting is conceptually close to our planted dense subgraph model, which enlarges the connection radius within the planted set. Bet, Bogerd, Castro, and van der Hofstad \cite{Bet20} study botnet detection in geometric networks. In their model, background vertices form a random geometric graph, whereas botnet vertices connect independently of the underlying geometry. Yuan \cite{Yuan26} investigates the detection and recovery of core--periphery structures in random geometric graphs, where the connection radius is largest between core vertices, intermediate between core and periphery vertices, and smallest between periphery vertices. Most closely related to our work is~\cite{ABLM26}, which studies the planted clique problem on a random geometric graph over the $\ell_{2}$ torus with connection radius $r_n < 1/4$ and fixed dimension. The authors analyze two polynomial-time algorithms based on vertex degrees and common neighbors, establishing sufficient conditions for exact recovery. However, whether their sufficient conditions for exact recovery are necessary remains unknown. In addition, almost exact recovery, the parameter regime $1/4\le r_n<1/2$, and the planted dense subgraph problem are not addressed in their work.

In this paper, we characterize the information-theoretic limits for recovering a planted clique and a planted dense subgraph in a random geometric graph on the $\ell_{\infty}$ torus. Formally, $n$ vertices are distributed independently and uniformly over the $m$-dimensional torus $\T^m=[0,1]^m$ with opposite faces identified. A $k$-vertex subset $S$ is selected uniformly at random to form the planted structure. In the \emph{planted clique} model, all vertex pairs within $S$ are adjacent, whereas all other pairs connect if their distance is at most $r_n$ (Definition~\ref{def:clique}). In the \emph{planted dense subgraph} model, pairs within $S$ connect if their distance is at most $\lambda r_n$ for a fixed constant $\lambda>1$, while all remaining pairs connect within distance $r_n$ (Definition~\ref{def:dense}). Throughout, we assume that the dimension $m$ of the random geometric graph is fixed. This choice is motivated by the fact that real-world networks typically exhibit low intrinsic dimensionality (see, e.g., \cite{HRP08,YY26}). Moreover, as $m$ grows, random geometric graphs converge to the classical Erd\H{o}s--R\'enyi model and lose the latent geometric structure characteristic of real-world networks (see, e.g., \cite{BDER16}). A fixed dimension is also assumed in \cite{ABLM26}. We observe only the graph, without the vertex positions or the identity of $S$, and ask when $S$ can be recovered. An estimator of $S$ achieves \emph{exact recovery} if it coincides with $S$ with probability tending to one as $n\to\infty$, and \emph{almost exact recovery} if its symmetric difference with $S$ is $o(|S|)$ with high probability (Definition~\ref{def:recovery}). We say that recovery is \emph{possible} if such an estimator exists, and \emph{impossible} otherwise.

The sharp recovery thresholds are summarized in Tables~\ref{tab:clique} and~\ref{tab:dense}. For the planted $k$-clique problem, exact and almost exact recovery share the same threshold: recovery is possible if and only if $(2r_n)^{m(k-1)}\to0$ and $\max\{k\,n\,(2r_n)^m,\ \Lambda_n^{-1}\}\to\infty$, where $\Lambda_n=\binom nk\,k^m\,r_n^{m(k-1)}$ (Theorem~\ref{thm:clique-sharp}). The second condition excludes only very sparse graphs, in which the planted clique can form a connected component of the graph that cannot be told apart from a $k$-clique of the random geometric graph itself; it holds whenever the expected degree $n(2r_n)^m$ tends to infinity. In particular, if $n(2r_n)^m\to\infty$, recovery is always possible when $k\to\infty$, or when $k=O(1)$ and $r_n=o(1)$. These conditions are significantly weaker than those in the classical Erd\H{o}s--R\'enyi setting. Indeed, in the Erd\H{o}s--R\'enyi graph $G(n,p)$ with constant $p\in(0,1)$, exact recovery of a $k$-clique requires $k\ge(2+\epsilon)\log_{1/p}n$ for some constant $\epsilon>0$ \cite{BE76,HWX17}. This $\Theta(\log n)$ requirement is much more stringent than the condition $(2r_n)^{m(k-1)}\to0$ in the geometric setting, which, for a constant radius, only requires $k\to\infty$. Moreover, the geometric threshold is attained in polynomial time, whereas polynomial-time algorithms in the Erd\H{o}s--R\'enyi model are known only for $k=\Omega(\sqrt{n})$ \cite{AKS98,DM15}.

For the planted dense subgraph problem with $k\le cn$ for a constant $c\in(0,1)$, almost exact recovery is possible if and only if $k(2r_n)^m\to\infty$ (Theorem~\ref{cor:dense-sharp}(i)). If, in addition, $c\le c_1$, where $c_1=1/(1+C_{m,\lambda}(\lambda^m-1))\le1/25$ and $C_{m,\lambda}$ is a constant depending only on $m$ and $\lambda$ (see~\eqref{eq:dens-exact}), then exact recovery is possible if and only if $(\lambda^m-1)(k-1)(2r_n)^m-\log k\to\infty$ (Theorem~\ref{cor:dense-sharp}(ii)). The restriction $k\le c_1n$ is stronger than the condition $k\le cn$ for an arbitrary constant $c\in(0,1)$ in~\cite{HWX17}, although both allow $k$ of order $n$. It stems from our method of proof. We do not analyze the maximum likelihood estimator, because the edges are dependent and the likelihood is intractable; instead, we analyze a polynomial-time algorithm that exploits the geometry of the graph and needs sufficiently many vertices outside $S$. Whether the same exact recovery threshold holds for $c_1n<k\le cn$ remains open. These recovery thresholds are less demanding than their Erd\H{o}s--R\'enyi counterparts, except in the range $c_1n<k\le cn$, where our results do not determine the exact recovery threshold; for exact recovery, the comparison is made precise when $k\to\infty$ and $k=n^{o(1)}$ (see the discussion after Theorem~\ref{cor:dense-sharp}). Moreover, all of these thresholds are achieved by polynomial-time algorithms. By contrast, in the Erd\H{o}s--R\'enyi model, achieving the information-theoretic thresholds relies on the maximum likelihood estimator, which requires super-polynomial time \cite{HWX17}.

\begin{table}[h]
\centering
\caption{Planted clique recovery with \(\Lambda_n = \binom{n}{k} k^m r_n^{m(k-1)}\).}
\begin{tabular}{p{0.52\textwidth}p{0.33\textwidth}}
\toprule
Regime & Exact and almost exact recovery \\
\midrule
$(2r_n)^{m(k-1)}\to0$ and $\max\{kn(2r_n)^m,\Lambda_n^{-1}\}\to\infty$ & Possible \\
$(2r_n)^{m(k-1)}\not\to0$ \ or \  $\max\{kn(2r_n)^m,\Lambda_n^{-1}\}\not\to\infty$ & Impossible \\
\bottomrule
\end{tabular}\label{tab:clique}
\end{table}

\begin{table}[h]
\centering
\caption{Planted dense subgraph recovery with constants $c\in(0,1)$, $\lambda>1$, and $c_1=1/(1+C_{m,\lambda}(\lambda^m-1))$.}
\begin{tabular}{p{0.5\textwidth}p{0.4\textwidth}}
\toprule
Regime & Recovery \\[6pt]
\midrule
$k\le cn$ and $k(2r_n)^m\to\infty$ & Almost exact recovery is possible \\[6pt]
$k\le cn$ and $k(2r_n)^m\not\to\infty$ & Almost exact recovery is impossible \\[6pt]
\midrule
$k\le c_1n$ and $(\lambda^m-1)(k-1)(2r_n)^m-\log k\to\infty$ & Exact recovery is possible \\[6pt]
$k\le c_1n$ and $(\lambda^m-1)(k-1)(2r_n)^m-\log k\not\to\infty$ & Exact recovery is impossible \\[6pt]
\bottomrule
\end{tabular}\label{tab:dense}
\end{table}

The remainder of the paper is organized as follows. Section~\ref{sec:models} fixes the notation, defines the two graph models, and introduces the notions of recovery. Sections~\ref{sec:clique-results} and~\ref{sec:dense-results} state the results for the planted clique and for the planted dense subgraph, respectively. Section~\ref{sec:clique-proofs} contains the proofs for the planted clique, Section~\ref{sec:dense} contains the proofs for the planted dense subgraph, and Section~\ref{sec:sparse} completes the proof of Theorem~\ref{thm:uncond} for sparse graphs.

\section{Models and recovery metrics}\label{sec:models}

This section introduces the notation (Section~\ref{sec:notation}), defines the two graph models (Section~\ref{sec:model}), and the notions of recovery (Section~\ref{sec:recovery-def}).

\subsection{Notation}\label{sec:notation}

Throughout, $\T^m=[0,1]^m$ is the unit cube with opposite faces identified, equipped with the toroidal $\ell_\infty$ distance
\begin{equation}\label{eq:dist}
d(x,y)=\max_{1\le l\le m}\min\bigl\{|x_l-y_l|,\;1-|x_l-y_l|\bigr\}.
\end{equation}
For positive sequences $(a_n)$ and $(b_n)$ we write $a_n=O(b_n)$ if $\limsup a_n/b_n<\infty$; $a_n=\Omega(b_n)$ if $\liminf a_n/b_n>0$; $a_n=\Theta(b_n)$ if both hold; and $a_n=o(b_n)$ if $a_n/b_n\to0$. We write $a_n\ll b_n$ if $a_n=o(b_n)$ and $a_n\gg b_n$ if $b_n=o(a_n)$. All limits are as $n\to\infty$, and the quantities $k=k_n$ and $r_n$ may depend on $n$. An event holds with high probability if its probability tends to one. Further, $[n]=\{1,\dots,n\}$, $|A|$ denotes the cardinality of a finite set $A$, $\vol(A)$ is the Lebesgue measure of a set $A\subset\T^m$, $\1\{\cdot\}$ is the indicator function, and $\log$ is the natural logarithm. For a random variable $Z$, $Z\sim\mathrm{Bin}(N,p)$ means that $Z$ has the binomial distribution with $N$ trials and success probability $p$.

\subsection{The planted clique and dense subgraph models}\label{sec:model}

\begin{definition}[Random geometric graph with a planted clique]\label{def:clique}
Let $m\ge1$, $n\ge2$ and $2\le k\le n$ be integers and let $r_n\in(0,1/2)$. Let $X_1,\dots,X_n$ be i.i.d.\ uniform on $\T^m$ and, independently, let $S$ be a uniformly random subset of $[n]$ with $|S|=k$. The random geometric graph with planted $k$-clique $\G_{n,m}(r_n,k)$ has adjacency matrix $A_{ii}=0$ and, for $i\neq j$,
\begin{equation}\label{eq:model}
A_{ij}=\begin{cases}1, & i,j\in S,\\[2pt]
\1\{d(X_i,X_j)\le r_n\}, & i\notin S \text{ or } j\notin S.\end{cases}
\end{equation}
\end{definition}

In Definition~\ref{def:clique}, the vertices in $S$ form a clique of size $k$. Since $S$ is independent of the positions, the planted set is spread uniformly over the torus. Every pair of vertices that are not both in $S$ is adjacent if and only if the distance between their positions is at most $r_n$, so these edges are not independent. Definition~\ref{def:clique} is the geometric analogue of the planted clique model in the Erd\H{o}s--R\'enyi graph $G(n,p)$ \cite{Jerrum92,AKS98,AV14}. In that model, the edges outside the clique are independent, whereas here they are driven by the common positions. The model is also similar to the random geometric graph with a planted $k$-clique studied in \cite{ABLM26}, where the distance is the $\ell_2$ torus distance. In this paper, we adopt the $\ell_{\infty}$ metric \eqref{eq:dist} for computational convenience, a choice that is also widely used in the random geometric graph literature (see, e.g.,~\cite{BB24,YY26,BKL19}).

\begin{definition}[Random geometric graph with a planted dense subgraph]\label{def:dense}
Let $m\ge1$, $n\ge2$ and $2\le k\le n$ be integers, let $\lambda>1$ be a constant, and let $r_n>0$ with $\lambda r_n<1/2$. Let $X_1,\dots,X_n$ be i.i.d.\ uniform on $\T^m$ and, independently, let $S$ be a uniformly random subset of $[n]$ with $|S|=k$. The random geometric graph with planted dense subgraph $\G_{n,m}(\lambda,r_n,k)$ has $A_{ii}=0$ and, for $i\ne j$,
\[
A_{ij}=\begin{cases}\1\{d(X_i,X_j)\le\lambda r_n\}, & i,j\in S,\\[2pt]
\1\{d(X_i,X_j)\le r_n\}, & i\notin S\text{ or }j\notin S.\end{cases}
\]
\end{definition}

In Definition~\ref{def:dense}, the vertices in $S$ form a dense subgraph of size $k$. Since $\lambda>1$, the probability that two vertices of $S$ are adjacent is larger than the probability that two vertices are adjacent when at least one of them lies outside $S$. The model is the geometric analogue of the planted dense subgraph model in the Erd\H{o}s--R\'enyi graph $G(n,p)$, in which the edges are independent and the edge probability inside the planted set exceeds that outside \cite{AV14,HWX17}. Because $\lambda^m$ represents the ratio between the edge probabilities inside and outside the planted dense subgraph, assuming that $\lambda>1$ is a constant is standard and natural. This assumption is directly analogous to Assumption~1 in~\cite{HWX17}.

\subsection{Recovery of the planted set}\label{sec:recovery-def}

Recovery is an estimation problem: from the graph alone we must name the planted set. Exact recovery requires the estimate to coincide with the planted set, whereas almost exact recovery only requires the number of misclassified vertices to be small compared with the size of the set. An estimator is a map $\Shat=\Shat(A)$ from adjacency matrices to $k$-subsets of $[n]$; it may depend on $A$ and on the known parameters, but not on the positions $X$ or on $S$, which are not observed. Let $\triangle$ denote the symmetric difference.

\begin{definition}[Exact and almost exact recovery]\label{def:recovery}
An estimator $\Shat=\Shat_n$ achieves
\begin{itemize}
\item[(a)] \emph{exact recovery} if
\[
\PP(\Shat=S)\to1;
\]
\item[(b)] \emph{almost exact recovery} if, for every $\varepsilon>0$,
\[
\PP\bigl(|\Shat\triangle S|\ge\varepsilon|S|\bigr)\to0,
\]
that is, $|\Shat\triangle S|/|S|\to0$ in probability.
\end{itemize}
\end{definition}

Exact (respectively, almost exact) recovery is said to be possible if there exists an estimator that achieves it, and impossible if no estimator achieves it. Clearly exact recovery implies almost exact recovery, so exact recovery generally requires stronger conditions. When $|S|$ stays bounded the two notions coincide, since $|\Shat\triangle S|$ takes integer values. In part (b) the number of misclassified vertices is compared with $|S|$ and not with $n$, because an error of order $|S|$ is negligible relative to $n$ when $|S|\ll n$ but is as large as the whole planted set.

\section{Results for the planted clique}\label{sec:clique-results}

This section states the sharp recovery thresholds for the planted clique model of Definition~\ref{def:clique}.

We first establish sufficient conditions for the recovery of the planted clique. These conditions are obtained by analyzing four polynomial-time algorithms: the common-neighbour algorithm, Algorithm~\ref{alg:cn} (Section~\ref{sec:cn}); the largest-degree algorithm, Algorithm~\ref{alg:degree} (Section~\ref{sec:cn}); the three-path algorithm, Algorithm~\ref{alg:three} (Section~\ref{sec:large-r}); and, for sparse graphs, the sparse-clique algorithm, Algorithm~\ref{alg:sparse} (Section~\ref{sec:sparse}), which builds on the induced-star algorithm, Algorithm~\ref{alg:star} (Section~\ref{sec:star}). We do not analyze the maximum likelihood estimator (MLE), which attains the information-theoretic limits in the Erd\H{o}s--R\'enyi setting~\cite{HWX17}. There, the edges are independent, so the likelihood factors over vertex pairs and is tractable. In the random geometric graph, the edges are instead dependent through the latent vertex positions. Direct analysis of the MLE is intractable.

\begin{theorem}[Sufficient condition for recovery]\label{thm:uncond}
Let $m$ be fixed and let $r_n\le r_0$ for a constant $r_0<1/2$. Exact recovery and almost exact recovery are possible if
\begin{equation}\label{eq:clique-cond}
(2r_n)^{m(k-1)}\to0\qquad\text{and}\qquad\max\Bigl\{k\,n\,(2r_n)^m,\ \frac1{\Lambda_n}\Bigr\}\longrightarrow\infty,
\end{equation}
where
\[
\Lambda_n=\binom nk\,k^m\,r_n^{m(k-1)}.
\]
\end{theorem}

The first part of~\eqref{eq:clique-cond} reduces to $k\to\infty$ when $r_n$ is a constant, and to $r_n\to0$ when $k$ is bounded. The second part holds whenever $n(2r_n)^m\to\infty$, in particular whenever $r_n$ is a constant or $n(2r_n)^m\ge C\log n$ for some positive constant $C$. The latter condition is of the same order as the connectivity threshold of the random geometric graph, and a condition of this type is assumed in \cite{ABLM26} for exact recovery of a planted clique in a random geometric graph on the $\ell_2$ torus. The second part of~\eqref{eq:clique-cond} is much weaker: if $k\to\infty$, it allows the expected degree $n(2r_n)^m$ to tend to zero, as long as $kn(2r_n)^m\to\infty$.

Depending on the parameter regime, recovery in Theorem~\ref{thm:uncond} is achieved by one of four polynomial-time algorithms. Assume first that
\begin{equation}\label{eq:D3}
n\,(2r_n)^m\ \ge\ 2^{2m+17}\log n .
\end{equation}
If $r_n\le1/4$ and $k<16\sqrt{n(2r_n)^m\log n}$, recovery is achieved by the common-neighbour algorithm (Algorithm~\ref{alg:cn}, Section~\ref{sec:cn}). If $r_n>1/4$ and $k<(7/c_0)\sqrt{n(2r_n)^m\log n}$, with $c_0=1-(2r_0)^m$, recovery is achieved by the three-path algorithm (Algorithm~\ref{alg:three}, Section~\ref{sec:large-r}). These two algorithms compare, for each pair of adjacent vertices, the number of common neighbours or of paths of length three, respectively, with its geometric benchmark. In all remaining cases under~\eqref{eq:D3}, recovery is achieved by the largest-degree algorithm (Algorithm~\ref{alg:degree}, Section~\ref{sec:cn}), which returns the $k$ vertices of largest degree. If~\eqref{eq:D3} fails, then $r_n\to0$, and recovery is achieved by the largest-degree algorithm when $k\ge13\max\{\sqrt{n(2r_n)^m\log n},\log n\}$, and otherwise by the sparse-clique algorithm (Algorithm~\ref{alg:sparse}, Section~\ref{sec:sparse}). Since all four algorithms run in polynomial time, exact and almost exact recovery are achieved efficiently whenever~\eqref{eq:clique-cond} holds.

We now turn to a necessary condition for recovery of the planted clique. In the Erd\H{o}s--R\'enyi setting, such a condition is typically obtained by analyzing the maximum likelihood estimator. Here the likelihood is not tractable, because the edges of a random geometric graph are dependent. Instead, we exploit a structural feature of the planted clique model. Call a vertex $i\in S$ \emph{hidden} if $d(X_i,X_s)\le r_n$ for every $s\in S\setminus\{i\}$, so that every clique edge at $i$ would be present even without planting. Suppose that $i\in S$ is hidden and that there is a competitor $j\notin S$ with $d(X_j,X_s)\le r_n$ for every $s\in S\setminus\{i\}$. Then the planted sets $S$ and $(S\setminus\{i\})\cup\{j\}$ produce the same observed graph, so no estimator can distinguish them. If this happens with probability bounded away from zero, exact recovery is impossible; if a positive fraction of the vertices of $S$ are hidden and have competitors, almost exact recovery is impossible as well. This obstruction corresponds to the first part of condition~\eqref{eq:clique-cond}. The second part comes from a different obstruction. If $kn(2r_n)^m$ is bounded, then with probability bounded away from zero no vertex of $S$ has a neighbour outside $S$, so that $S$ is a connected component of the graph. If, in addition, $\Lambda_n$ is bounded away from zero, then with probability bounded away from zero the random geometric graph has another connected component that is a $k$-clique, and, by symmetry, no estimator can tell the two components apart. The following theorem shows that both obstructions are genuine: recovery fails unless both parts of condition~\eqref{eq:clique-cond} hold.

\begin{theorem}[Necessary conditions for recovery]\label{thm:nec-free}
Let $m$ be fixed and let $r_n\le r_0$ for a constant $r_0<1/2$. If almost exact recovery is possible, or exact recovery is possible, then condition~\eqref{eq:clique-cond} holds.
\end{theorem}

Theorem~\ref{thm:nec-free} shows that neither condition of Theorem~\ref{thm:uncond} can be weakened, so the two theorems together give a sharp threshold, and exact and almost exact recovery share this threshold.

\begin{theorem}[Sharp threshold for planted clique recovery]\label{thm:clique-sharp}
Let $m$ be fixed and let $r_n\le r_0$ for a constant $r_0<1/2$. Exact recovery and almost exact recovery of the planted clique are possible if and only if
\[
(2r_n)^{m(k-1)}\to0\qquad\text{and}\qquad\max\Bigl\{k\,n\,(2r_n)^m,\ \frac1{\Lambda_n}\Bigr\}\longrightarrow\infty,
\]
where
\[
\Lambda_n=\binom nk\,k^m\,r_n^{m(k-1)}.
\]
\end{theorem}

The threshold in Theorem~\ref{thm:clique-sharp} stands in stark contrast to that in the classical Erd\H{o}s--R\'enyi graph $G(n,p)$. To compare the two models at the same edge density, let $p = (2r_n)^m$ denote the marginal connection probability in the geometric model, and consider $G(n,p)$ with the same parameter $p$. When $r_n$ is a fixed constant, $p$ is also a fixed constant, and, as noted after Theorem~\ref{thm:uncond}, condition~\eqref{eq:clique-cond} reduces to $k\to\infty$. In this regime, almost-exact recovery of a planted $k$-clique in $G(n,p)$ is possible when $k > 2(1+\epsilon)\log_{1/p} n$ and impossible when $k < 2(1-\epsilon)\log_{1/p} n$ for any constant $\epsilon > 0$ \cite{BE76,HWX17}. Thus, almost-exact recovery in the Erd\H{o}s--R\'enyi setting requires $k$ to grow at least at the rate $\Omega(\log n)$, whereas in the random geometric graph setting any diverging $k \to \infty$ suffices. Moreover, exact recovery in $G(n,p)$ imposes an even stricter threshold than almost-exact recovery \cite{HWX17}. By contrast, both notions of recovery share the same threshold condition in the random geometric graph. Consequently, the geometric model demands strictly weaker conditions on the planted clique for both notions of recovery. Furthermore, the threshold is attained by polynomial-time algorithms in the random geometric graph setting, in contrast to the Erd\H{o}s--R\'enyi setting, where known polynomial-time algorithms require $k$ to be of order at least $\sqrt{n}$ when $p$ is constant \cite{AKS98,DM15}.

The work \cite{ABLM26} studies exact recovery of a planted clique in a random geometric graph of fixed dimension on the $\ell_2$ torus with $r_n < 1/4$ and expected degree $\mu_n=\Theta(n(2r_n)^m)$. The authors analyze two polynomial-time algorithms: a vertex-degree algorithm (VD) and a common-neighbor algorithm (CN). Specifically, the CN algorithm recovers a clique of size $k \le \alpha n$ (for any constant $\alpha < 1$) whenever $\mu_n = o(n)$ and $\mu_n \ge C \log n$ for a sufficiently large dimension-dependent constant $C$. Meanwhile, the VD algorithm succeeds when $k=\Omega(\mu_n)$ and $\mu_n \gg \log n$, whereas no degree-based algorithm of this type succeeds when $k = o(\sqrt{\mu_n})$ in the regime $\log n \ll \mu_n \ll n$.

The results of \cite{ABLM26} are consistent with ours, and the regimes they consider fall within the scope of Theorem~\ref{thm:clique-sharp}. In both regimes $\mu_n\ge C\log n$ for a constant $C>0$, so $n(2r_n)^m\to\infty$; moreover, $k\to\infty$ in the regime of VD, and $r_n\to0$ in the regime of CN. Hence condition~\eqref{eq:clique-cond} holds in both regimes. The algorithms are related to ours as follows. The VD algorithm coincides with our largest-degree algorithm (Algorithm~\ref{alg:degree}, Section~\ref{sec:cn}). The CN algorithm identifies edges whose endpoints have exactly $k-2$ common neighbors forming a clique; this is the last step of our sparse-clique algorithm (Algorithm~\ref{alg:sparse}), which we use when the planted clique is the only $k$-clique of the graph. In contrast, our common-neighbor algorithm (Algorithm~\ref{alg:cn}, Section~\ref{sec:cn}) flags edges whose common-neighbor count falls below its geometric benchmark. The three-path algorithm (Algorithm~\ref{alg:three}, Section~\ref{sec:large-r}), the induced-star algorithm (Algorithm~\ref{alg:star}) and the sparse-clique algorithm (Algorithm~\ref{alg:sparse}), apart from its last step, have no counterpart in \cite{ABLM26}. In addition, we establish sharp thresholds for both almost exact and exact recovery over the full range of radii $r_n\le r_0<1/2$.

\section{Results for the planted dense subgraph}\label{sec:dense-results}

This section states the recovery thresholds for the planted dense subgraph of Definition~\ref{def:dense}.

We first establish sufficient conditions for exact and almost-exact recovery of the planted dense subgraph. These conditions are obtained by analyzing three polynomial-time algorithms. If $\lambda r_n \le 1/4$, both sufficient conditions are derived by analyzing the induced-star algorithm, Algorithm~\ref{alg:star} (Section~\ref{sec:star}), which flags the vertices that have $2^m+1$ pairwise non-adjacent neighbours. If $1/4 < \lambda r_n \le r_0 < 1/2$, the sufficient condition for exact recovery, and hence for almost-exact recovery, is obtained via the three-path algorithm, Algorithm~\ref{alg:three} (Section~\ref{sec:large-r}), for small $k$, and via the largest-degree algorithm, Algorithm~\ref{alg:degree} (Section~\ref{sec:cn}), for large $k$ (see Section~\ref{sec:dense-large}). As in the planted clique problem, we do not analyze the maximum likelihood estimator, because the edges of the random geometric graph are dependent and the likelihood is not tractable.

\begin{theorem}[Sufficient conditions]\label{thm:dense-uncond}
Assume $m$ is fixed and $\lambda r_n\le r_0$ for a constant $r_0<1/2$.
\begin{enumerate}
\item[(a)] Almost exact recovery is possible if
\[
k\,(2r_n)^m\to\infty.
\]

\item[(b)] Assume
\begin{equation}\label{eq:dens-exact}
(n-k)\,(2r_n)^m-C_{m,\lambda}\log k\to\infty,\qquad\text{where}\quad C_{m,\lambda}=\frac{3\cdot2^{3m}}{\min\{1,\lambda-1\}} .
\end{equation}
Exact recovery is possible if
\[
(\lambda^m-1)(k-1)\,(2r_n)^m-\log k\to\infty .
\]
\end{enumerate}
\end{theorem}

Condition~\eqref{eq:dens-exact} is a condition on the edge density: $(n-k)(2r_n)^m$ is the expected number of neighbours that a vertex has outside $S$. It follows from the threshold condition $(\lambda^m-1)(k-1)(2r_n)^m-\log k\to\infty$ whenever $k\le n/(1+C_{m,\lambda}(\lambda^m-1))$, because then $n-k\ge C_{m,\lambda}(\lambda^m-1)(k-1)$ and hence
\[
(n-k)(2r_n)^m-C_{m,\lambda}\log k\ \ge\ C_{m,\lambda}\bigl((\lambda^m-1)(k-1)(2r_n)^m-\log k\bigr).
\]
Thus a density condition is needed only for exact recovery of planted subgraphs whose size is of order $n$.

We now turn to the necessary conditions. As in the planted clique problem, the likelihood is intractable because of the dependence among edges, so the proof of necessity does not analyze the maximum likelihood estimator and relies instead on a competitor argument: as for the planted clique, exchanging a planted vertex with a suitable vertex outside $S$ leaves the observed graph unchanged. In the dense subgraph model, however, these competitors are not confined to a neighbourhood of the planted vertex. This allows us to establish the necessary conditions under the single size restriction $k\le cn$.

\begin{theorem}[Necessary conditions]\label{thm:dense-nec}
Assume that the dimension $m$ is fixed, $\lambda r_n\le r_0$ for a constant $r_0<1/2$, and $k\le cn$ for a constant $c\in(0,1)$.
\begin{enumerate}
\item[(i)] If almost exact recovery is possible, then
\[
k\,(2r_n)^m\to\infty .
\]
\item[(ii)] If exact recovery is possible, then
\[
(\lambda^m-1)(k-1)\,(2r_n)^m-\log k\to\infty .
\]
\end{enumerate}
\end{theorem}

The only restriction of Theorem~\ref{thm:dense-nec} on the size of the planted subgraph is $k\le cn$, which is also assumed in \cite{HWX17}. Combining Theorems~\ref{thm:dense-uncond} and~\ref{thm:dense-nec} yields the following sharp thresholds for the recovery of the planted dense subgraph.

\begin{theorem}[Sharp thresholds]\label{cor:dense-sharp}
Assume that the dimension $m$ is fixed, $\lambda r_n\le r_0$ for a constant $r_0<1/2$, and $k\le cn$ for a constant $c\in(0,1)$.
\begin{enumerate}
\item[(i)] Almost exact recovery is possible if and only if
\[
k\,(2r_n)^m\to\infty .
\]
\item[(ii)] Assume~\eqref{eq:dens-exact}. Then exact recovery is possible if and only if
\[
(\lambda^m-1)(k-1)\,(2r_n)^m-\log k\to\infty .
\]
If $k\le n/(1+C_{m,\lambda}(\lambda^m-1))$, then assumption~\eqref{eq:dens-exact} can be dropped.
\end{enumerate}
\end{theorem}

Theorem~\ref{cor:dense-sharp}(i) characterizes almost exact recovery for every $k\le cn$ and every radius with $\lambda r_n\le r_0$. Theorem~\ref{cor:dense-sharp}(ii) characterizes exact recovery under condition~\eqref{eq:dens-exact}, which, as explained after Theorem~\ref{thm:dense-uncond}, follows from the threshold condition itself unless $k$ is of order $n$; the last assertion of part~(ii) is proved in the same way. The constant in this assertion satisfies
\[
C_{m,\lambda}(\lambda^m-1)=\frac{3\cdot2^{3m}(\lambda^m-1)}{\min\{1,\lambda-1\}}\in[24,\infty).
\]
Hence assumption~\eqref{eq:dens-exact} can be dropped at most for $k\le n/25$, and the admissible range shrinks as $m$ or $\lambda$ grows. The only case left open is exact recovery when $k$ is of order $n$ and condition~\eqref{eq:dens-exact} fails; since the threshold condition forces $n(2r_n)^m\ge\log k/(c(\lambda^m-1))$ for large $n$ when $k\le cn$, this concerns expected degrees of order $\log n$. There, the necessary condition of Theorem~\ref{thm:dense-nec}(ii) remains valid, and it is open whether it is still sufficient. Condition~\eqref{eq:dens-exact} comes from our polynomial-time algorithm, which needs sufficiently many vertices outside $S$, whereas the results for the Erd\H{o}s--R\'enyi model in~\cite{HWX17} require no assumption of this type, because the likelihood there is tractable.

All of these thresholds are achieved by polynomial-time algorithms. By contrast, in the Erd\H{o}s--R\'enyi model, the information-theoretic thresholds are attained by the maximum likelihood estimator, which searches over all $k$-subsets and therefore requires super-polynomial time. Polynomial-time algorithms are believed to be unable to achieve them across a broad parameter regime~\cite{HWX17}.

The conditions for almost exact recovery, and for exact recovery under condition~\eqref{eq:dens-exact}, are weaker in the geometric model than in the Erd\H{o}s--R\'enyi model, in the sense made precise below. To see this, recall the setting of~\cite{HWX17}: $k$ vertices are planted, pairs inside the dense subgraph connect with probability $p$, and all other pairs connect with probability $q<p$. For $k\le cn$ with a constant $c\in(0,1)$ and bounded $\log(p/q)$ and $\log((1-p)/(1-q))$, almost exact recovery (weak recovery in their terminology) is possible if and only if
\[
k\,d(p\|q)\to\infty\qquad\text{and}\qquad\liminf_{n\to\infty}\frac{k\,d(p\|q)}{\log\frac nk}>2,
\]
where
\[
d(p\|q)=p\log\frac pq+(1-p)\log\frac{1-p}{1-q}.
\]
The geometric dense subgraph has $p=(2\lambda r_n)^m$ and $q=(2r_n)^m$, so $p/q=\lambda^m$ is constant and $d(p\|q)$ is of order $(2r_n)^m$ whenever $\lambda r_n\le r_0<1/2$. The Erd\H{o}s--R\'enyi condition for almost exact recovery therefore reads $k(2r_n)^m\to\infty$ and $k(2r_n)^m=\Omega(\log(n/k))$. In contrast, Theorem~\ref{cor:dense-sharp}(i) requires only $k(2r_n)^m\to\infty$, which is strictly weaker.

Note that exact recovery implies almost exact recovery. Hence, in the Erd\H{o}s--R\'enyi model, the weak recovery condition above is also necessary for exact recovery, and it forces $k\,d(p\|q)\ge(2-o(1))\log(n/k)$. Because $d(p\|q)$ is of order $(2r_n)^m$ whenever $\lambda r_n\le r_0<1/2$, exact recovery in the Erd\H{o}s--R\'enyi model requires $k(2r_n)^m$ to be at least of order $\log(n/k)$. In the geometric model, exact recovery (Theorem~\ref{cor:dense-sharp}(ii)) requires only $(\lambda^m-1)(k-1)(2r_n)^m-\log k\to\infty$, that is, $k(2r_n)^m$ of order $\log k$. If $k\to\infty$ and $k=n^{o(1)}$, then $\log(n/k)=(1-o(1))\log n$, whereas $\log k=o(\log n)$; in this case $k=o(n)$, so assumption~\eqref{eq:dens-exact} can be dropped, and the geometric condition allows $k(2r_n)^m=o(\log n)$, whereas the Erd\H{o}s--R\'enyi condition does not. In this sense, the exact recovery condition in the random geometric graph case is also weaker than that in the Erd\H{o}s--R\'enyi case.

\section{Proofs for the planted clique}\label{sec:clique-proofs}

All the results for the clique rest on one geometric fact and one symmetry. The geometric fact is that an edge of the planted clique between two vertices at distance larger than $r_n$ cannot be produced by the geometry, so it reveals both of its endpoints. A clique vertex all of whose clique edges are short is called \emph{hidden}. The symmetry is an exact label-swap identity: a hidden vertex can be exchanged with any outside vertex lying in the region consistent with the rest of the clique, without changing the observed graph. Section~\ref{sec:prelim} computes the first two moments of the number of hidden vertices. Section~\ref{sec:achieve} proves the sufficient conditions with a common-neighbour algorithm under the density condition~\eqref{eq:D3}, and Section~\ref{sec:large-r} treats the radii above $1/4$; sparse graphs, in which~\eqref{eq:D3} fails, are treated in Section~\ref{sec:sparse}. Section~\ref{sec:converse} turns the swap identity into the necessary condition under a density assumption through a genie argument, and Section~\ref{sec:nodensity} proves Theorem~\ref{thm:nec-free}, using in addition a second obstruction: connected components of the graph that are $k$-cliques.

\subsection{Preliminaries}\label{sec:prelim}

\begin{lemma}[Edge probability]\label{lem:edge}
For $i\ne j$,
\[
\PP\bigl(d(X_i,X_j)\le r_n\bigr)=(2r_n)^m.
\]
\end{lemma}

\begin{proof}
For $x\in\T^m$ and $\rho<1/2$, let $B(x,\rho)=\{y:d(x,y)\le\rho\}$ be the closed ball, an axis-parallel cube of side $2\rho$ and volume $(2\rho)^m$. Since $r_n<1/2$, $B(X_i,r_n)$ is a product of $m$ arcs of length $2r_n$ and has volume $(2r_n)^m$. The point $X_j$ is uniform and independent of $X_i$.
\end{proof}

\begin{lemma}[Independence]\label{lem:indep}
$S$ is independent of $X$. Consequently, conditional on $S$, the clique positions $\{X_s:s\in S\}$ are i.i.d.\ uniform and independent of the outside positions $\{X_j:j\notin S\}$. In particular, for $s\in S$ and $j\notin S$, the edge $A_{js}=\1\{d(X_j,X_s)\le r_n\}$ is not planted: it is present if and only if $X_j$ and $X_s$ are within distance $r_n$, exactly as in the unplanted random geometric graph.
\end{lemma}

Lemma~\ref{lem:indep} holds without change for the planted dense subgraph model, with $S$ the planted set and ``clique positions'' meaning the positions $\{X_s:s\in S\}$: the set $S$ is again chosen independently of $X$, and a pair $\{j,s\}$ with $j\notin S$ is adjacent if and only if $d(X_j,X_s)\le r_n$.

\begin{definition}[Long edges and hidden vertices]\label{def:hidden}
A pair $\{i,i'\}\subseteq S$ is a \emph{long edge} if its endpoints are farther apart than the connection radius, that is, $d(X_i,X_{i'})>r_n$. Such an edge is present in $A$ only because of the planting. Every non-geometric edge of $A$ is a long edge. For $\omega\ge0$, a vertex $i\in S$ is \emph{$\omega$-hidden} if
\[
S\setminus\{i\}\subseteq B\bigl(X_i,(1+\omega)r_n\bigr),
\]
and $H_\omega$ denotes the number of $\omega$-hidden vertices. A $0$-hidden vertex is called \emph{hidden}, and $H=H_0$; a hidden vertex lies on no long edge.
\end{definition}

\begin{lemma}[First moment]\label{lem:first}
For every $\omega\ge0$,
\[
\EE[H_\omega]\le k\bigl((1+\omega)^m (2r_n)^m\bigr)^{k-1},
\]
with equality when $(1+\omega)r_n<1/2$. In particular $\EE[H]=k\,(2r_n)^{m(k-1)}$.
\end{lemma}

\begin{proof}
Fix $i\in S$ and condition on $X_i$. By Lemma~\ref{lem:indep}, the other $k-1$ clique positions are independent and uniform, and each lies in $B(X_i,(1+\omega)r_n)$ with probability at most
\[
\bigl(\min\{1,2(1+\omega)r_n\}\bigr)^m\le(1+\omega)^m (2r_n)^m,
\]
with equality when $(1+\omega)r_n<1/2$. Taking expectation and summing over $i\in S$ yields the result.
\end{proof}

For $i\in S$ define the set of \emph{competitors} of $i$,
\[
Q_i=\bigl\{j\notin S:\ A_{js}=1\ \text{for all } s\in S\setminus\{i\}\bigr\}.
\]

\begin{lemma}[Competitors of a hidden vertex]\label{lem:competitors}
Let $m$ be fixed, $k\le cn$ for a constant $c\in(0,1)$, $i\in S$ and $M>0$. If
\begin{equation}\label{eq:Dweak}
\frac{n\,(2r_n)^m}{k^{m}}\longrightarrow\infty
\end{equation}
then
\[
\PP\bigl(|Q_i|\le M\mid i\text{ hidden}\bigr)\to0.
\]
If
\begin{equation}\label{eq:Dstrong}
\frac{n\,(2r_n)^m}{k^{m+1}}\longrightarrow\infty,
\end{equation}
then
\[
\PP\bigl(|Q_i|\le Mk\mid i\text{ hidden}\bigr)\to0.
\]
\end{lemma}

\begin{proof}
Condition on $i$ being hidden and on $X_i$. Translating so that $X_i=0$, the points $X_s$, $s\in S\setminus\{i\}$, are i.i.d.\ uniform in the cube $[-r_n,r_n]^m$ (they are uniform on the torus, conditioned on lying within distance $r_n$ of $X_i$). A point $y$ is adjacent to all of them if and only if
\[
y\in V=\bigcap_{s\in S\setminus\{i\}}B(X_s,r_n).
\]
In coordinate $l$, write $X_{s,l}=r_n(2U_{s,l}-1)$, so that $\{U_{s,l}\}_{s\in S\setminus\{i\}}$ are $k-1$ i.i.d.\ uniform variables on $[0,1]$, and let $R_l$ be their range. Since $\ell_\infty$ balls are cubes, $B(X_s,r_n)=\prod_{l=1}^m[X_{s,l}-r_n,\,X_{s,l}+r_n]$, and so $V$ is a product over the coordinates $l$ of the sets $\bigcap_s[X_{s,l}-r_n,\,X_{s,l}+r_n]$. A real number lies in all of these intervals if and only if it is at least $\max_s X_{s,l}-r_n$ and at most $\min_s X_{s,l}+r_n$. Hence $V$ contains the interval $[\max_s X_{s,l}-r_n,\ \min_s X_{s,l}+r_n]$, whose length is $2r_n-(\max_s X_{s,l}-\min_s X_{s,l})=2r_n(1-R_l)$. (Wrap-around can only enlarge $V$.) For $k=2$, $R_l=0$. For $k\ge3$, $1-R_l\sim\mathrm{Beta}(2,k-2)$, which has density $(k-1)(k-2)\,y\,(1-y)^{k-3}$ on $(0,1)$. Since $(1-y)^{k-3}\le1$, for $t\in(0,1)$ we obtain
\[
\PP(1-R_l\le t\mid i\text{ hidden})\le(k-1)(k-2)\int_0^t y\,dy=\tfrac12(k-1)(k-2)t^2 .
\]
Fix $\varepsilon\in(0,1)$ and take $t=\varepsilon/k\in(0,1)$. By the union bound over the $m$ coordinates, the event
\[
E=\bigl\{1-R_l>\frac{\varepsilon}{k}\ \text{ for all } l=1,\dots,m\bigr\}
\]
satisfies $\PP(E\mid i\text{ hidden})\ge1-m\varepsilon^2/2$. On $E$, the set $V$ contains the product of the intervals above, whose side lengths are $2r_n(1-R_l)>2r_n\varepsilon/k$ (each at most $1$ since $r_n<1/2$), and hence
\[
\mathrm{vol}(V)\ge\prod_{l=1}^m2r_n(1-R_l)\ge(2r_n)^m\Bigl(\frac{\varepsilon}{k}\Bigr)^m .
\]
Therefore
\[
\PP\bigl(\mathrm{vol}(V)\ge (2r_n)^m\Bigl(\frac{\varepsilon}{k}\Bigr)^m\mid i\text{ hidden}\bigr)\ge\PP(E\mid i\text{ hidden})\ge1-\frac{m\varepsilon^2}{2}.
\]
We now additionally condition on all clique positions, so that $V$ is determined. By Lemma~\ref{lem:indep}, $|Q_i|\sim\mathrm{Bin}(n-k,\mathrm{vol}(V))$. On the event $E$, where $\mathrm{vol}(V)\ge(2r_n)^m(\varepsilon/k)^m$, its conditional mean is at least
\[
\nu_n=(n-k)(2r_n)^m\Bigl(\frac{\varepsilon}{k}\Bigr)^m\ge(1-c)\,n (2r_n)^m\varepsilon^m k^{-m},
\]
and $\nu_n\to\infty$ by~\eqref{eq:Dweak}, and $\nu_n/k\to\infty$ under condition~\eqref{eq:Dstrong}. Now condition on $i$ being hidden, on the event $E$, and on the clique positions $(X_s)_{s\in S}$. Then
\begin{align*}
\EE\bigl[|Q_i|\mid i\text{ hidden},E,(X_s)_{s\in S}\bigr]&=(n-k)\,\mathrm{vol}(V)\ge\nu_n,\\
\mathrm{Var}\bigl(|Q_i|\mid i\text{ hidden},E,(X_s)_{s\in S}\bigr)&=(n-k)\,\mathrm{vol}(V)\bigl(1-\mathrm{vol}(V)\bigr),
\end{align*}
and the conditional variance is at most the conditional mean. By Chebyshev's inequality,
\begin{align*}
&\PP\Bigl(|Q_i|<\tfrac12\EE\bigl[|Q_i|\mid i\text{ hidden},E,(X_s)_{s\in S}\bigr]\ \Big|\ i\text{ hidden},E,(X_s)_{s\in S}\Bigr)\\
&\qquad\le\frac{4}{\EE\bigl[|Q_i|\mid i\text{ hidden},E,(X_s)_{s\in S}\bigr]}\le\frac4{\nu_n}\to0 ,
\end{align*}
uniformly over all clique positions for which $i$ is hidden and $E$ holds. Let
\[
E_1=\Bigl\{|Q_i|\ge\tfrac12\EE\bigl[|Q_i|\mid i\text{ hidden},E,(X_s)_{s\in S}\bigr]\Bigr\}.
\]
On $E_1$, $|Q_i|\ge\nu_n/2$, and $\nu_n/2>M$ for all large $n$, because $\nu_n\to\infty$; similarly $\nu_n/2>Mk$ for all large $n$ when $\nu_n/k\to\infty$. Consequently, for large $n$, if $E$ and $E_1$ both occur, then $|Q_i|\ge\nu_n/2>M$. Hence $\{|Q_i|\le M\}\subseteq E^c\cup E_1^c$, and, since
\[
\PP\bigl(E_1^c\mid i\text{ hidden},E,(X_s)_{s\in S}\bigr)\le\frac4{\nu_n}
\]
for all clique positions in $E$, and hence $\PP(E_1^c\mid i\text{ hidden},E)\le4/\nu_n$ after averaging over them, we obtain
\[
\PP(|Q_i|\le M\mid i\text{ hidden})\le\PP(E^c\mid i\text{ hidden})+\PP\bigl(E_1^c\mid i\text{ hidden},E\bigr)\le\frac{m\varepsilon^2}{2}+\frac4{\nu_n},
\]
where $\PP(E^c\mid i\text{ hidden})\le m\varepsilon^2/2$ by the bound on $\PP(1-R_l\le\varepsilon/k\mid i\text{ hidden})$ above. Because $\varepsilon$ is arbitrary, we conclude that
\[
\PP(|Q_i|\le M\mid i\text{ hidden})\rightarrow0.
\]
The same argument with $M$ replaced by $Mk$ gives
\[
\PP(|Q_i|\le Mk\mid i\text{ hidden})\rightarrow0
\]
under~\eqref{eq:Dstrong}.
\end{proof}

\subsection{Common-neighbour algorithm and sharp thresholds}\label{sec:achieve}\label{sec:cn}

This subsection gives an algorithm that needs no knowledge of the latent geometry. It is stated so that it also covers the dense subgraph model of Section~\ref{sec:model}. Here $\Sigma\subseteq\T^m$ is the set of differences $X_j-X_i$ at which a pair inside $S$ can be adjacent although $d(X_i,X_j)>r_n$. Two models are considered.
\begin{itemize}
\item \emph{Clique model:} $\Sigma=\{u\in\T^m:d(0,u)>r_n\}$.
\item \emph{Dense subgraph model} (Section~\ref{sec:model}):
\[
\Sigma=\{u:r_n<d(0,u)\le\lambda r_n\}.
\]
\end{itemize}
In both models a pair $\{i,j\}\not\subseteq S$ is adjacent if and only if $d(X_i,X_j)\le r_n$. A pair inside $S$ is adjacent whenever $d(X_i,X_j)\le r_n$, and it can be adjacent in addition when $X_j-X_i\in\Sigma$ (in the clique model, a pair inside $S$ is always adjacent, whatever the positions). Assume $r_n\le1/4$. For $u\in\T^m$ with coordinate distances $|u_l|\in[0,1/2]$, let
\[
f(u)=\prod_{l=1}^m\bigl(2r_n-|u_l|\bigr)_+ .
\]
Since $2r_n\le1/2$, two arcs of length $2r_n$ whose centres are $|u_l|$ apart overlap in length $(2r_n-|u_l|)_+$, with no wrap-around overlap. Hence $f(X_j-X_i)$ is the volume of $B(X_i,r_n)\cap B(X_j,r_n)$. Two facts about $f(u)$ are used below. If $d(0,u)\le r_n$ then every factor is at least $r_n$, so $f(u)\ge r_n^m$. If $d(0,u)>r_n$ then some coordinate has $|u_l|>r_n$, so its factor is less than $r_n$ while every other factor is at most $2r_n$; hence $0\le f(u)<r_n(2r_n)^{m-1}=(2r_n)^m/2$.

For $i\ne j$ let $c_{ij}$ be the number of common neighbours of $i$ and $j$ in $A$, and let
\[
c^0_{ij}=\#\{v\notin\{i,j\}:d(X_v,X_i)\le r_n,\ d(X_v,X_j)\le r_n\}.
\]
Thus $c_{ij}$ counts the neighbours that $i$ and $j$ share in the observed graph, and can be computed from $A$. In contrast, $c^0_{ij}$ counts the vertices within distance $r_n$ of both $i$ and $j$. It depends on the unobserved positions and is used only in the analysis. A vertex $v\notin S$ contributes to both counts in the same way, because a pair that is not inside $S$ is adjacent if and only if its distance is at most $r_n$. Only vertices $v\in S$ can contribute differently, because a pair inside $S$ may be adjacent even though its distance exceeds $r_n$: in the clique model such a pair is always adjacent, and in the dense subgraph model it is adjacent whenever its distance is at most $\lambda r_n$. Hence $|c_{ij}-c^0_{ij}|\le k$.
\begin{lemma}[Concentration of common neighbours]\label{lem:cn}
Let $x_n=3\sqrt{n\,(2r_n)^m\log n}$. If $n\,(2r_n)^m\ge16\log n$ and $n\ge8$, then with probability at least $1-n^{-1/4}$,
\[
\bigl|c^0_{ij}-(n-2)f(X_j-X_i)\bigr|\le x_n\quad\text{for all } i\ne j,
\qquad\text{and}\qquad |c_{ij}-c^0_{ij}|\le k\quad\text{for all } i\ne j .
\]
\end{lemma}

\begin{proof}
Fix a pair $i\ne j$. The other $n-2$ positions are i.i.d.\ uniform and independent of $(X_i,X_j)$, and a vertex $v\notin\{i,j\}$ is a geometric common neighbour with probability $\vol\bigl(B(X_i,r_n)\cap B(X_j,r_n)\bigr)=f(X_j-X_i)$. Hence, given $X_i,X_j$, the count $c^0_{ij}$ is $\mathrm{Bin}\bigl(n-2,f(X_j-X_i)\bigr)$, where $f(X_j-X_i)\le (2r_n)^m$. We use Bernstein's inequality in the following form: if $Z\sim\mathrm{Bin}(n-2,p)$ and $x>0$, then
\[
\PP\bigl(|Z-(n-2)p|\ge x\bigr)\le2\exp\Bigl(-\frac{x^2}{2((n-2)p+x/3)}\Bigr).
\]
First, $x_n\le3(n-2)(2r_n)^m$ for $n\ge8$. Consequently $(n-2)f(X_j-X_i)+x_n/3\le2(n-2)(2r_n)^m$, and since $n-2\le n$ we have $x_n^2/(4(n-2)(2r_n)^m)\ge\tfrac94\log n$. Bernstein's inequality therefore gives
\[
\PP\bigl(|c^0_{ij}-(n-2)f|\ge x_n\bigr)\le2\exp\Bigl(-\frac{x_n^2}{4(n-2)(2r_n)^m}\Bigr)\le2n^{-9/4}.
\]
A union bound over fewer than $n^2/2$ pairs gives the first claim. For the second, a vertex $v\notin S$ is adjacent to $i$ if and only if $d(X_v,X_i)\le r_n$, and likewise for $j$. So $c_{ij}$ and $c^0_{ij}$ can differ only through vertices $v\in S$, and there are $k$ of them.
\end{proof}

Lemma~\ref{lem:cn} holds in both models, since its proof uses only that a pair not inside $S$ is adjacent if and only if its distance is at most $r_n$.

We now introduce the common-neighbour algorithm (Algorithm~\ref{alg:cn}). Its idea is as follows. If two vertices are adjacent because they are geometrically close, they share approximately $(n-2)f\ge(n-2)r_n^m$ common neighbours, which is a large number. In contrast, an edge inside $S$ whose endpoints are far apart is not explained by the geometry, and its endpoints share markedly fewer common neighbours. Algorithm~\ref{alg:cn} therefore flags every edge whose endpoints have unusually few common neighbours and returns the vertices incident to the flagged edges.

\begin{algorithm}
\caption{Common-neighbour flagging}\label{alg:cn}
\begin{algorithmic}[1]
\Require adjacency matrix $A$, $k$, radius $r_n$
\State $\mathcal F\gets\bigl\{\{i,j\}:A_{ij}=1,\ c_{ij}<(n-2)\,r_n^m-x_n-k\bigr\}$
\State $\Shat_0\gets\{i:\ i\text{ lies on an edge of }\mathcal F\}$
\State \Return $\Shat$: any $k$-subset of $\Shat_0$ if $|\Shat_0|\ge k$, otherwise $\Shat_0$ completed to size $k$ arbitrarily
\end{algorithmic}
\end{algorithm}

For $\varepsilon\in(0,1)$ put
\[
\Sigma_\varepsilon=\{u\in\Sigma:\ f(u)<(1-\varepsilon)\,r_n^m\}
\]
and
\[
\varepsilon_n=\frac{2^{m+1}(x_n+k)}{(n-2)(2r_n)^m}.
\]
Let $U_n$ be the set of $i\in S$ such that no $i'\in S\setminus\{i\}$ has $X_{i'}-X_i\in\Sigma_{\varepsilon_n}$.

The next proposition holds for both the clique model and the dense subgraph model, with the corresponding set $\Sigma$ above; the algorithm is the same in both cases.

\begin{proposition}\label{prop:cn}
Assume $n\,(2r_n)^m\ge16\log n$ and $\varepsilon_n\le1/2$, and let $E_n$ be the event of Lemma~\ref{lem:cn}. On $E_n$, Algorithm~\ref{alg:cn} satisfies $\Shat_0\subseteq S$, $S\setminus\Shat_0\subseteq U_n$ and $|\Shat\triangle S|\le2|U_n|$. Moreover
\[
\EE|U_n|=k\bigl(1-\vol(\Sigma_{\varepsilon_n})\bigr)^{k-1}.
\]
\end{proposition}

\begin{proof}
Work on $E_n$. If $A_{ij}=1$ and $d(X_i,X_j)\le r_n$, then $f(X_j-X_i)\ge r_n^m$, so by Lemma~\ref{lem:cn}, $c_{ij}\ge(n-2)f(X_j-X_i)-x_n-k\ge(n-2)r_n^m-x_n-k$ and the pair is not flagged. A pair $\{i,j\}\not\subseteq S$ with $A_{ij}=1$ has $d(X_i,X_j)\le r_n$, so no such pair is flagged. Hence $\Shat_0\subseteq S$.

Now suppose $i\in S$ and some $i'\in S$ has $X_{i'}-X_i\in\Sigma_{\varepsilon_n}$. In both models $A_{ii'}=1$, because $X_{i'}-X_i\in\Sigma$ implies $d(X_i,X_{i'})\le\lambda r_n$ in the dense subgraph model, and all pairs in $S$ are adjacent in the clique model. By Lemma~\ref{lem:cn} and the definition of $\Sigma_{\varepsilon_n}$, which gives $f(X_{i'}-X_i)<(1-\varepsilon_n)r_n^m$, we have
\[
c_{ii'}\le(n-2)f(X_{i'}-X_i)+x_n+k<(n-2)(1-\varepsilon_n)r_n^m+x_n+k=(n-2)r_n^m-x_n-k .
\]
So $\{i,i'\}\in\mathcal F$ and $i\in\Shat_0$. Therefore $S\setminus\Shat_0\subseteq U_n$. Since $\Shat_0\subseteq S$ and $|S|=k$, we have $|\Shat_0|\le k$. If $|\Shat_0|=k$, then $\Shat_0=S$ and $\Shat=\Shat_0$. If $|\Shat_0|<k$, then $\Shat$ is $\Shat_0$ completed to size $k$. In both cases $\Shat\supseteq\Shat_0$, so $S\setminus\Shat\subseteq S\setminus\Shat_0\subseteq U_n$ and $|S\setminus\Shat|\le|U_n|$. Because $|\Shat|=|S|=k$, we have $|\Shat\triangle S|=2|S\setminus\Shat|\le2|U_n|$.

For the expectation, fix $i\in S$; by Lemma~\ref{lem:indep} the other $k-1$ clique positions are independent and uniform given $X_i$, and each avoids $X_i+\Sigma_{\varepsilon_n}$ with probability $1-\vol(\Sigma_{\varepsilon_n})$.
\end{proof}

\begin{algorithm}
\caption{Largest degree}\label{alg:degree}
\begin{algorithmic}[1]
\Require adjacency matrix $A$, $k$
\State $\deg i\gets\sum_{j\ne i}A_{ij}$ for every $i\in[n]$
\State \Return $\Shat$: the $k$ vertices of largest degree, with ties broken arbitrarily
\end{algorithmic}
\end{algorithm}

\subsubsection{Proof of sufficiency in Theorem~\ref{thm:uncond} when $r_n\le1/4$ and~\eqref{eq:D3} holds}
\begin{proof}
Every subsequence contains a further subsequence along which one of the following holds for all $n$: $r_n>1/4$; or $r_n\le1/4$ and~\eqref{eq:D3} holds; or~\eqref{eq:D3} fails. The first situation is treated in Section~\ref{sec:large-r} and the last one in Section~\ref{sec:sparse}. Here we assume $r_n\le1/4$ and~\eqref{eq:D3}. Then $(2r_n)^m\le1/2$ and $n(2r_n)^m\ge2^{2m+17}\log n$. It suffices to treat separately the two cases below, since each subsequence contains a further subsequence in one of them.

\emph{Case $k\ge16\sqrt{n(2r_n)^m\log n}$ (large clique).} Here $k\to\infty$, so $(2r_n)^{m(k-1)}\to0$ and we show that the largest-degree algorithm (Algorithm~\ref{alg:degree}) is exactly correct with high probability. If $i\notin S$, every edge at $i$ is geometric by Lemma~\ref{lem:indep}. Given $X_i$ the indicators $\1\{d(X_i,X_v)\le r_n\}$, $v\ne i$, are i.i.d.\ Bernoulli$((2r_n)^m)$ by Lemma~\ref{lem:edge}, so $\deg i\sim\mathrm{Bin}(n-1,(2r_n)^m)$. If $i\in S$, the $k-1$ edges to the other clique vertices are all present and the edges to the $n-k$ outside vertices are geometric (Lemmas~\ref{lem:indep} and~\ref{lem:edge}), so $\deg i=(k-1)+B_i$ with $B_i\sim\mathrm{Bin}(n-k,(2r_n)^m)$. Hence, for $i\in S$, the mean of $\deg i$ is
\begin{align*}
\EE[\deg i]&=(k-1)+(n-k)(2r_n)^m=(n-1)(2r_n)^m+(k-1)(1-(2r_n)^m)\\
&\ge(n-1)(2r_n)^m+\frac{k-1}{2},
\end{align*}
where the last inequality holds because $(2r_n)^m\le1/2$. Recall $x_n=3\sqrt{n(2r_n)^m\log n}$. Since $n(2r_n)^m\ge16\log n$, we have
\[
x_n/3=\sqrt{n(2r_n)^m\log n}\le \frac{n(2r_n)^m}{4},
\]
and every binomial above has mean at most $n(2r_n)^m$. Bernstein's inequality, in the form recalled in the proof of Lemma~\ref{lem:cn}, gives for each of these binomials
\[
\PP(|B-\EE B|\ge x_n)\le2\exp\Bigl(-\frac{x_n^2}{2\cdot\frac54n(2r_n)^m}\Bigr)=2\exp\bigl(-\frac{18}{5}\log n\bigr)\le2n^{-9/4}.
\]
A union bound over the $n$ vertices shows that, with probability $1-o(1)$, every $i\notin S$ satisfies
\[
\deg i\le(n-1)(2r_n)^m+x_n,
\]
and every $i\in S$ satisfies
\[
\deg i\ge(n-1)(2r_n)^m+\frac{k-1}{2}-x_n.
\]
Since
\[
k-1\ge16\sqrt{n(2r_n)^m\log n}-1>12\sqrt{n(2r_n)^m\log n}=4x_n,
\]
all vertices of $S$ have strictly larger degree than all vertices outside $S$, so the $k$ largest degrees identify $S$, that is, $\Shat=S$ with probability $1-o(1)$. Hence exact recovery, and therefore almost exact recovery, is possible in this case.

\emph{Case $k<16\sqrt{n(2r_n)^m\log n}$ (small clique).} In this case, we use Algorithm~\ref{alg:cn} and Proposition~\ref{prop:cn}. Note that
\[
x_n+k=3\sqrt{n(2r_n)^m\log n}+k\le19\sqrt{n(2r_n)^m\log n}\le n(2r_n)^m\,2^{-m-4},
\]
because $n(2r_n)^m\ge2^{2m+17}\log n$ gives $\sqrt{n(2r_n)^m}\ge19\cdot2^{m+4}\sqrt{\log n}$. Hence
\[
\varepsilon_n=\frac{2^{m+1}(x_n+k)}{(n-2)(2r_n)^m}\le\frac12
\]
for $n\ge4$. Note that $\varepsilon_n$ need not tend to $0$; only $\varepsilon_n\le1/2$ is used below. Let
\[
\pi_n=1-\vol(\Sigma_{\varepsilon_n})=\vol\{u\in\T^m:\ f(u)\ge(1-\varepsilon_n)(2r_n)^m2^{-m}\}.
\]
Here $u$ ranges over all of $\T^m$, not only over $\Sigma$: in the clique model $\Sigma=\{u:d(u,0)>r_n\}$, and every $u\notin\Sigma$ has $d(u,0)\le r_n$, hence $f(u)\ge r_n^m=(2r_n)^m2^{-m}$, so it belongs to the set above. Two bounds hold.
\begin{itemize}
\item Since $\varepsilon_n\le1/2$, every $u$ counted in $\pi_n$ has $f(u)>0$. Now $f(u)>0$ forces $|u_l|<2r_n$ for all $l$, because $f(u)=\prod_{l=1}^m(2r_n-|u_l|)_+$ for $r_n\le1/4$. Thus these $u$ lie in the cube $\{u:|u_l|<2r_n\ \forall l\}$ of side $4r_n$, whose volume is $(4r_n)^m$. Hence $\pi_n\le(4r_n)^m=2^m(2r_n)^m$.
\item If $f(u)\ge (2r_n)^m2^{-m}/2$, then since
\[
f(u)\le(2r_n-|u_1|)_+(2r_n)^{m-1}
\]
we need $|u_1|\le2r_n-r_n2^{-m}$. This has probability $r_n(4-2^{1-m})\le1-2^{-m-1}$, using $r_n\le1/4$. So $\pi_n\le1-2^{-m-1}$.
\end{itemize}
Assume $(2r_n)^{m(k-1)}\to0$. To show $k\pi_n^{k-1}\to0$, it suffices to show that every subsequence has a further subsequence along which it tends to $0$. Such a further subsequence can be chosen so that either $k_n\to\infty$ or $k_n$ is bounded. Along a subsequence with $k_n\to\infty$ we get
\[
k\pi_n^{k-1}\le k(1-2^{-m-1})^{k-1}\to0.
\]
Along a subsequence with $k_n$ bounded, $(2r_n)^{m(k-1)}\to0$ forces $(2r_n)^m\to0$, so $\pi_n\le2^m(2r_n)^m\to0$ and again $k\pi_n^{k-1}\to0$. Hence $\EE|U_n|\to0$ and $\EE|U_n|/k\to0$. By Proposition~\ref{prop:cn} and Markov's inequality,
\[
\PP(\Shat\ne S)\le\PP(E_n^c)+\EE|U_n|\to0,
\]
and for every $\varepsilon>0$,
\[
\PP(|\Shat\triangle S|>\varepsilon k)\le\PP(E_n^c)+\frac{2\EE|U_n|}{\varepsilon k}\to0.
\]
This proves that exact recovery and almost exact recovery are possible.
\end{proof}

\subsection{Radii in $(1/4,1/2)$: counting paths of length three}\label{sec:large-r}

For $r_n>1/4$, the formula for $f(u)$ in Section~\ref{sec:cn} acquires a wrap-around term, so the common-neighbour algorithm is not used in this range. Instead, we propose and analyze the three-path algorithm (Algorithm~\ref{alg:three}), which replaces common neighbours by paths of length three and succeeds for every fixed radius below $1/2$. We first compute the overlap function of two balls for every radius below $1/2$, and then study the three-step kernel on which the algorithm is based.

\begin{lemma}[Overlap function]\label{lem:overlap}
Let $r_n\in(0,1/2)$. For $u\in\T^m$ with coordinate distances $|u_l|\in[0,1/2]$ the volume of $B(0,r_n)\cap B(u,r_n)$ equals
\[
f(u)=\prod_{l=1}^m g(|u_l|),
\]
where
\[
g(t)=(2r_n-t)_++(2r_n+t-1)_+=\begin{cases}
(2r_n-t)_+, & r_n\le1/4,\ 0\le t\le1/2,\\
2r_n-t, & r_n>1/4,\ 0\le t\le1-2r_n,\\
4r_n-1, & r_n>1/4,\ 1-2r_n<t\le1/2.
\end{cases}
\]
The function $g(t)$ is non-increasing in $t$ and $g(0)=2r_n$. If $r_n\le1/3$, then $g(r_n)=r_n$, so that $f(u)\ge r_n^m$ whenever $d(0,u)\le r_n$.
\end{lemma}

\begin{proof}
\emph{Reduction to one coordinate.} In the $\ell^\infty$ distance on $\T^m=(\mathbb R/\mathbb Z)^m$, the ball $B(x,r_n)$ is the product $\prod_{l=1}^m I(x_l)$ of the arcs $I(x_l)=\{y\in\mathbb R/\mathbb Z:\ d(y,x_l)\le r_n\}$ of length $2r_n<1$. Hence $B(0,r_n)\cap B(u,r_n)=\prod_l\bigl(I(0)\cap I(u_l)\bigr)$, and its volume is the product of the lengths $|I(0)\cap I(u_l)|$. The reflection $y\mapsto-y$ maps $I(0)$ to itself and $I(u_l)$ to $I(-u_l)$, so $|I(0)\cap I(u_l)|$ depends only on $t=|u_l|\in[0,1/2]$, the circle distance from $0$ to $u_l$. It remains to show that, for $t\in[0,1/2]$,
\[
|I(0)\cap I(t)|=g(t).
\]

\emph{Intersection of two arcs.} Lift to $\mathbb R$. Then $I(0)$ is the interval $[-r_n,r_n]$ and $I(t)$ is the union of the intervals $[t-r_n+j,\ t+r_n+j]$, $j\in\mathbb Z$. Because $r_n<1/2$ and $0\le t\le1/2$, only $j=0$ and $j=-1$ can meet $[-r_n,r_n]$: for $j\ge1$ the left endpoint satisfies $t-r_n+j\ge1-r_n>r_n$, and for $j\le-2$ the right endpoint satisfies $t+r_n+j\le r_n-3/2<-r_n$. The two remaining pieces are
\[
[-r_n,r_n]\cap[t-r_n,t+r_n]=[t-r_n,\,r_n]\quad\text{of length }(2r_n-t)_+,
\]
\[
[-r_n,r_n]\cap[t-1-r_n,\,t-1+r_n]=[-r_n,\,t-1+r_n]\quad\text{of length }(2r_n+t-1)_+.
\]
They are disjoint, because $t-1+r_n<t-r_n$ is equivalent to $2r_n<1$, and both lie in $[-r_n,r_n]$, an interval of length $2r_n<1$ that does not wrap around the circle. Therefore
\[
|I(0)\cap I(t)|=(2r_n-t)_++(2r_n+t-1)_+.
\]
Hence $f(u)=\prod_lg(|u_l|)$. The remaining properties of $g(t)$ stated in the lemma follow directly from the three-case formula for $g(t)$.
\end{proof}

\subsubsection{The three-step kernel}

For $i\ne j$ let
\[
P_{ij}=\#\bigl\{(v,w):\ v\ne w,\ v,w\notin\{i,j\},\ A_{iv}A_{vw}A_{wj}=1\bigr\}
\]
be the number of paths of length three from $i$ to $j$ in the observed graph $A$, and let $P^0_{ij}$ be the same count with $A$ replaced by the geometric adjacency matrix, $A^0_{uv}=\1\{d(X_u,X_v)\le r_n\}$.

Throughout this subsubsection $r\in(0,1/2)$, and $a=1-2r$. For $t\in[0,1/2]$ let
\[
h_r(t)=\mathrm{Leb}\bigl\{(y,z)\in(\mathbb R/\mathbb Z)^2:\ d(0,y)\le r,\ d(y,z)\le r,\ d(z,t)\le r\bigr\}.
\]
For $u\in\T^m$ with coordinate distances $|u_l|\in[0,1/2]$ put $F(u)=\prod_{l=1}^mh_r(|u_l|)$. Because the $\ell^\infty$ ball is a product of arcs and Lebesgue measure on $\T^m$ is a product measure, $F(X_j-X_i)$ is the volume of the set of $(y,z)\in(\T^m)^2$ such that $d(X_i,y)\le r$, $d(y,z)\le r$ and $d(z,X_j)\le r$. Hence, given $X_i$ and $X_j$,
\[
\EE\bigl[P^0_{ij}\,\big|\,X_i,X_j\bigr]=(n-2)(n-3)\,F(X_j-X_i).
\]

\begin{lemma}[Three-step kernel]\label{lem:three}
Let $r\in(0,1/2)$ and $a=1-2r$.
\begin{enumerate}
\item[(i)] $h_r(t)$ is non-increasing in $t\in[0,1/2]$ and $|h_r'(t)|\le1$.
\item[(ii)] $h_r(r)=\eta(r)$, where
\[
\eta(r)=\begin{cases}
2r^2, & r\le1/4,\\
10r^2-4r+\frac12, & r>1/4.
\end{cases}
\]
If $r>1/4$, then also $h_r(r)-h_r(1/2)=a^2/4$.
\item[(iii)] If $r>1/4$, then $h_r(t)\le h_r(r)-a^2/8$ for $t\in[1/2-a^2/8,\,1/2]$.
\end{enumerate}
\end{lemma}

\begin{proof}
Let $g(t)$ be the function of Lemma~\ref{lem:overlap} with $r$ in place of $r_n$, extended by $\tilde g(x)=g(d(0,x))$. Integrating first over $z$, the set $\{z:\ d(y,z)\le r,\ d(z,t)\le r\}$ is the intersection of two arcs of radius $r$ whose centres are at distance $d(y,t)$, so, by translation invariance and Lemma~\ref{lem:overlap} with $m=1$ (centres $0$ and $t-y$), its length is $g(d(y,t))$. Hence
\[
h_r(t)=\int_{-r}^{r}\tilde g(t-y)\,dy=\int_{t-r}^{t+r}\tilde g(x)\,dx .
\]

(i) Differentiating, $h_r'(t)=\tilde g(t+r)-\tilde g(t-r)$. For $t\in[0,1/2]$ we have $d(t,r)=|t-r|$ and $d(0,t+r)=\min\{t+r,\,1-t-r\}$. Now $t+r\ge|t-r|$ and $1-t-r\ge|t-r|$: the second holds because it reads $1-t-r\ge t-r$, that is $t\le1/2$, when $t\ge r$, and $1-t-r\ge r-t$, that is $r\le1/2$, when $t<r$. Since $g(t)$ is non-increasing in $t$, $\tilde g(t+r)\le\tilde g(t-r)$, so $h_r'\le0$. Also $0\le\tilde g\le2r<1$, so $|h_r'|\le1$.

(ii) Let $r\le1/4$. By Lemma~\ref{lem:overlap}, $g(x)=(2r-x)_+$ and $2r\le1/2$, so
\[
h_r(r)=\int_0^{2r}\tilde g(x)\,dx=\int_0^{2r}(2r-x)\,dx=2r^2.
\]
Now let $r>1/4$. By the explicit form of $g(t)$ in Lemma~\ref{lem:overlap}, $g(x)=2r-x$ for $x\le a$ and $g(x)=b:=4r-1=1-2a$ for $a\le x\le1/2$. The function $\tilde g(x)$ is $1$-periodic and even, and $\int_0^1\tilde g(x)\,dx=(2r)^2$. Take $t=r$. Then $h_r(r)=\int_0^{2r}\tilde g(x)\,dx$ and $2r=1-a$, so by symmetry
\[
h_r(r)=\int_0^1\tilde g(x)\,dx-\int_{1-a}^1\tilde g(x)\,dx=4r^2-\int_0^a(2r-x)\,dx=4r^2-2ra+\tfrac{a^2}2 .
\]
Substituting $a=1-2r$ gives $h_r(r)=10r^2-4r+\tfrac12$.

Take $t=1/2$. Then
\[
h_r(\frac12)=\int_{\frac12-r}^{\frac12+r}\tilde g(x)\,dx=2\int_{\frac a2}^{\frac12}g(x)\,dx,
\]
since $\tilde g(x)$ is symmetric about $1/2$ and $1/2-r=a/2$. Moreover
\[
\int_{\frac a2}^{\frac12}g(x)\,dx=\int_{\frac a2}^{a}(2r-x)\,dx+b\bigl(\frac12-a\bigr)=ra-\frac{3a^2}{8}+b\bigl(\frac12-a\bigr),
\]
so $h_r(1/2)=2ra-\tfrac{3a^2}4+b^2$, using $b=1-2a$. With $r=(1-a)/2$ and $b=1-2a$, the difference is
\[
h_r(r)-h_r(\frac12)=(1-a)^2-2a(1-a)+\frac{5a^2}{4}-(1-2a)^2=\frac{a^2}{4} .
\]

(iii) Let $r>1/4$. By (i), $h_r(t)$ is $1$-Lipschitz in $t$, so for $t\in[1/2-a^2/8,1/2]$ we have
\[
h_r(t)\le h_r(\frac12)+(\frac12-t)\le h_r(\frac12)+\frac{a^2}{8}=h_r(r)-\frac{a^2}{8}.
\]
\end{proof}

By (i), $F(u)$ is non-increasing in each coordinate distance $|u_l|$. Since $h_r(t)$ is non-increasing in $t$, every $u$ with $d(0,u)\le r$ has $F(u)\ge h_r(r)^m$. Part (ii) says that the pair at the antipode, which cannot be separated from geometric pairs by common neighbours, is separated by three-step counts with a gap $a^2/4$ in each coordinate.

The next lemma gives a quantitative decrease of $h_r(t)$ just beyond $r$, valid for every $r<1/2$; it is used for the dense subgraph in Section~\ref{sec:dense-large}.

\begin{lemma}\label{lem:decrease}
For $r\in(0,1/2)$ and $t\in[r,\min\{2r,1/2\}]$,
\[
h_r(t)\le h_r(r)-(t-r)\min\{r,\,1-2t\}.
\]
\end{lemma}

\begin{proof}
With $g(t)$ and $\tilde g(x)$ as in the proof of Lemma~\ref{lem:three}, $h_r'(s)=\tilde g(s+r)-\tilde g(s-r)$. Let $s\in[r,\min\{2r,1/2\}]$. Since $0\le s-r\le r$, we have
\[
\tilde g(s-r)=g(s-r)=(3r-s)_++(r+s-1)_+.
\]
Here $3r-s\ge r>0$ because $s\le2r$, and $r+s-1\le r-1/2<0$ because $s\le1/2$, so $\tilde g(s-r)=3r-s$. For $\tilde g(s+r)=g(d(0,s+r))$ there are two cases. If $s+r\le1/2$, then $r\le s\le1/2-r$ forces $r\le1/4$, and
\[
g(s+r)=(r-s)_+=0.
\]
If $s+r>1/2$, then $d(0,s+r)=1-s-r$ and
\[
g(1-s-r)=(3r+s-1)_++(r-s)_+=(3r+s-1)_+,
\]
because $s\ge r$. In both cases $\tilde g(s+r)=(3r+s-1)_+$, so
\[
h_r'(s)=(3r+s-1)_+-(3r-s).
\]
If $3r+s-1\le0$, then $h_r'(s)=-(3r-s)\le-r$, since $s\le2r$. Otherwise $h_r'(s)=-(1-2s)$. In both cases
\[
h_r'(s)\le-\min\{r,1-2s\}\le-\min\{r,1-2t\}
\]
for $s\le t$. Integrating from $r$ to $t$ gives the claim.
\end{proof}

\subsubsection{The three-path algorithm}

The statistic $P_{ij}$ is computed directly from $A$ in polynomial time, so the algorithm below runs in polynomial time.

Fix $r_0\in(1/4,1/2)$, put $a_0=1-2r_0$, and consider the clique model with $r_n\in(1/4,r_0]$. Let $\varrho_n=\eta(r_n)^m$, $s_n=\sqrt6\,(n-2)^{3/2}\sqrt{\log n}$ and $\xi_n=s_n+3kn$.

\begin{algorithm}
\caption{Three-path flagging}\label{alg:three}
\begin{algorithmic}[1]
\Require adjacency matrix $A$, $k$, radius $r_n$
\State $\mathcal F\gets\bigl\{\{i,j\}:A_{ij}=1,\ P_{ij}<(n-2)(n-3)\varrho_n-\xi_n\bigr\}$
\State $\Shat_0\gets\{i:\ i\text{ lies on an edge of }\mathcal F\}$
\State \Return $\Shat$: any $k$-subset of $\Shat_0$ if $|\Shat_0|\ge k$, otherwise $\Shat_0$ completed to size $k$ arbitrarily
\end{algorithmic}
\end{algorithm}

\begin{lemma}[Concentration of three-path counts]\label{lem:three-conc}
With probability at least $1-1/n$,
\[
\bigl|P^0_{ij}-(n-2)(n-3)F(X_j-X_i)\bigr|\le s_n\quad\text{for all }i\ne j .
\]
Moreover $0\le P_{ij}-P^0_{ij}\le3kn$ for all $i\ne j$.
\end{lemma}

\begin{proof}
Fix $i\ne j$ and condition on $X_i,X_j$. Then $P^0_{ij}$ is a function of the $n-2$ independent positions $X_v$, $v\notin\{i,j\}$, with conditional mean $(n-2)(n-3)F(X_j-X_i)$. Changing one $X_v$ changes only the paths in which $v$ is the first or the second interior vertex, and there are at most $n-3$ of each, so it changes $P^0_{ij}$ by at most $2(n-2)$. McDiarmid's inequality gives
\[
\PP\bigl(|P^0_{ij}-\EE P^0_{ij}|\ge s_n\bigr)\le2\exp\Bigl(-\frac{2s_n^2}{(n-2)\bigl(2(n-2)\bigr)^2}\Bigr)=2\exp\Bigl(-\frac{s_n^2}{2(n-2)^3}\Bigr)=2n^{-3}.
\]
A union bound over fewer than $n^2/2$ pairs gives the first claim.

For the second claim, in the clique model, and also in the dense subgraph model, $A\ge A^0$ entrywise, and $A_{uv}\ne A^0_{uv}$ only if $\{u,v\}\subseteq S$ and $d(X_u,X_v)>r_n$. So $P_{ij}-P^0_{ij}\ge0$, and $P_{ij}-P^0_{ij}$ is at most the number of pairs $(v,w)$ for which one of the edges $iv$, $vw$, $wj$ is such a pair. The edge $iv$ requires $i,v\in S$, which leaves at most $k$ choices of $v$ and at most $n-2$ choices of $w$; the edge $wj$ is the same; the edge $vw$ requires $v,w\in S$, which leaves at most $k^2$ choices. Hence $P_{ij}-P^0_{ij}\le2k(n-2)+k^2\le3kn$, since $k\le n$.
\end{proof}

Identify $\T^m$ with $[-1/2,1/2]^m$, so that $|u_l|\in[0,1/2]$ is the distance from $u_l$ to the origin. Let
\[
D=\Bigl\{u\in\T^m:\ |u_l|\ge\frac12-\frac{a_0^2}{8}\ \text{for all }l\Bigr\},
\]
a set of volume $\Bigl(\frac{a_0^2}{4}\Bigr)^m$, and let $U_n$ be the set of $i\in S$ such that no $i'\in S\setminus\{i\}$ has $X_{i'}-X_i\in D$.

\begin{proposition}\label{prop:three}
Let $r_n\in(1/4,r_0]$ and $k\le(7/c_0)\sqrt{n\log n}$. For all $n\ge n_0(m,r_0)$, on the event of Lemma~\ref{lem:three-conc}, Algorithm~\ref{alg:three} satisfies $\Shat_0\subseteq S$, $S\setminus\Shat_0\subseteq U_n$ and $|\Shat\triangle S|\le2|U_n|$. Moreover
\[
\EE|U_n|=k\Bigl(1-\Bigl(\frac{a_0^2}{4}\Bigr)^m\Bigr)^{k-1}.
\]
\end{proposition}

\begin{proof}
Choose $n_0$ so that, for $n\ge n_0$,
\[
(n-2)(n-3)\,\Bigl(\frac{a_0^2}{8}\Bigr)^m>2s_n+6\cdot\frac{7}{c_0}\,n^{3/2}\sqrt{\log n},
\]
which is possible because the left-hand side is of order $n^2$ and the right-hand side of order $n^{3/2}\sqrt{\log n}$. Then $(n-2)(n-3)\Bigl(\frac{a_0^2}{8}\Bigr)^m>2\xi_n$. Work on the event of Lemma~\ref{lem:three-conc}.

\emph{No geometric edge is flagged.} Suppose $A_{ij}=1$ and $d(X_i,X_j)\le r_n$. Then $F(X_j-X_i)\ge h_{r_n}(r_n)^m=\varrho_n$ by Lemma~\ref{lem:three}(i)--(ii), so by Lemma~\ref{lem:three-conc},
\[
P_{ij}\ge P^0_{ij}\ge (n-2)(n-3)\varrho_n-s_n\ge (n-2)(n-3)\varrho_n-\xi_n,
\]
and the pair is not flagged. A pair $\{i,j\}\not\subseteq S$ with $A_{ij}=1$ has $d(X_i,X_j)\le r_n$, so $\Shat_0\subseteq S$.

\emph{Detection.} Let $i,i'\in S$ with $u=X_{i'}-X_i\in D$. Then $A_{ii'}=1$, because all pairs inside $S$ are adjacent. Since $a_0^2\le(1-2r_n)^2$, Lemma~\ref{lem:three}(iii) gives, for every $l$,
\[
h_{r_n}(|u_l|)\le h_{r_n}(r_n)-\frac{a_0^2}{8}.
\]
Hence, because $x^m-(x-\delta)^m\ge\delta^m$ for $x\ge\delta\ge0$,
\[
F(u)\le\Bigl(h_{r_n}(r_n)-\frac{a_0^2}{8}\Bigr)^m\le\varrho_n-\Bigl(\frac{a_0^2}{8}\Bigr)^m .
\]
By Lemma~\ref{lem:three-conc},
\[
P_{ii'}\le P^0_{ii'}+3kn\le (n-2)(n-3)\Bigl(\varrho_n-\Bigl(\frac{a_0^2}{8}\Bigr)^m\Bigr)+s_n+3kn<(n-2)(n-3)\varrho_n-\xi_n,
\]
where the last inequality is $(n-2)(n-3)\Bigl(\frac{a_0^2}{8}\Bigr)^m>2\xi_n$. So $\{i,i'\}$ is flagged and $i\in\Shat_0$. Hence $S\setminus\Shat_0\subseteq U_n$. The inequality $|\Shat\triangle S|\le2|U_n|$ follows as in Proposition~\ref{prop:cn}.

\emph{Expectation.} Fix $i\in S$. Given $X_i$, the other $k-1$ clique positions are independent and uniform by Lemma~\ref{lem:indep}, and each lies in $X_i+D$ with probability $\Bigl(\frac{a_0^2}{4}\Bigr)^m$. So
\[
\PP(i\in U_n)=\Bigl(1-\Bigl(\frac{a_0^2}{4}\Bigr)^m\Bigr)^{k-1}.
\]
\end{proof}

\subsubsection{Proof of sufficiency in Theorem~\ref{thm:uncond} when $1/4<r_n\le r_0$}
\begin{proof}
Put $c_0=1-(2r_0)^m$ and $s=\sqrt{n(2r_n)^m\log n}$. Then $2^{-m}<(2r_n)^m\le1-c_0$, so $(2r_n)^{m(k-1)}\to0$ forces $k\to\infty$. For large $n$, $n(2r_n)^m\ge2^{-m}n\ge\log n$, so $s\ge1$. The case $k\ge7s/c_0$ is treated by degrees and the case $k<7s/c_0$ by Algorithm~\ref{alg:three}; each subsequence contains a further subsequence in one of the two cases.

\emph{Large cliques: $k\ge7s/c_0$.} As in the proof for $r_n\le1/4$ (Lemmas~\ref{lem:indep} and~\ref{lem:edge}), a vertex $i\notin S$ has $\deg i\sim\mathrm{Bin}(n-1,(2r_n)^m)$, and a vertex $i\in S$ has $\deg i=(k-1)+B_i$ with $B_i\sim\mathrm{Bin}(n-k,(2r_n)^m)$. The mean of $\deg i$ for $i\in S$ is
\[
(n-1)(2r_n)^m+(k-1)\bigl(1-(2r_n)^m\bigr)\ge(n-1)(2r_n)^m+(k-1)c_0 .
\]
Recall $x_n=3s$. Since $x_n/3=s\le n(2r_n)^m$ and every binomial above has variance at most $n(2r_n)^m$, Bernstein's inequality, in the form recalled in the proof of Lemma~\ref{lem:cn}, gives deviations of size at least $x_n$ with probability at most $2n^{-9/4}$ for each vertex. By a union bound, with probability $1-o(1)$ every $i\notin S$ has $\deg i\le(n-1)(2r_n)^m+x_n$ and every $i\in S$ has
\[
\deg i\ge(n-1)(2r_n)^m+(k-1)c_0-x_n.
\]
Since $s\ge1>c_0$,
\[
(k-1)c_0\ge7s-c_0>6s=2x_n,
\]
so the $k$ largest degrees identify $S$, that is, $\Shat=S$ with probability $1-o(1)$. Hence exact recovery, and therefore almost exact recovery, is possible in this case.

\emph{Small cliques: $k<7s/c_0$.} Then $k<(7/c_0)\sqrt{n\log n}$. By Proposition~\ref{prop:three} and Lemma~\ref{lem:three-conc}, with probability at least $1-1/n$ we have $S\setminus\Shat\subseteq U_n$, and
\[
\PP(U_n\ne\emptyset)\le\EE|U_n|=k\Bigl(1-\Bigl(\frac{a_0^2}{4}\Bigr)^m\Bigr)^{k-1}\to0
\]
as $k\to\infty$. Hence $\Shat=S$ with probability $1-o(1)$, which is exact recovery and implies almost exact recovery.
\end{proof}

\subsection{The necessary condition under a density assumption}\label{sec:converse}

The converse rests on an exact symmetry: a hidden vertex can be swapped with any of its competitors without changing the graph.

For a vector of positions $X=(X_1,\dots,X_n)$ and a set $T\subseteq[n]$ with $|T|=k$, let $A(X,T)$ denote the adjacency matrix of the graph generated by $X$ with planted clique $T$: a pair inside $T$ is always adjacent, and any other pair $\{u,v\}$ is adjacent if and only if $d(X_u,X_v)\le r_n$.

\begin{lemma}[Label swap]\label{lem:swap}
Let $i\in S$ be hidden and $j\in Q_i$, and set $S'=(S\setminus\{i\})\cup\{j\}$. Then
\[
A(X,S')=A(X,S).
\]
Moreover, in the configuration $(X,S')$ the vertex $j$ is hidden and $i\in Q'_j$, the competitor set of $j$ with respect to $S'$.
\end{lemma}

\begin{proof}
The two graphs can differ only on pairs that lie inside exactly one of $S$ and $S'$, namely $\{i,s\}$ and $\{j,s\}$ with $s\in S\setminus\{i\}$. For $\{i,s\}$: in $A(X,S)$ the edge is planted, and in $A(X,S')$ it is geometric, equal to $\1\{d(X_i,X_s)\le r_n\}=1$ because $i$ is hidden. For $\{j,s\}$: in $A(X,S)$ the edge is geometric and equals $1$ because $j\in Q_i$, and in $A(X,S')$ it is planted. All other pairs are treated identically. For the second claim, $j$ is within distance $r_n$ of every vertex of
\[
S'\setminus\{j\}=S\setminus\{i\}
\]
because $j\in Q_i$ and $j\notin S$ (so its edges to $S\setminus\{i\}$ are geometric); and $i\notin S'$ is adjacent to all of $S'\setminus\{j\}$.
\end{proof}

If a vertex of $S$ has a competitor, then in general $S$ is not uniquely determined by $(X,A)$, because the map $T\mapsto A(X,T)$ need not be injective: by Lemma~\ref{lem:swap}, a hidden vertex of $S$ and one of its competitors can be exchanged without changing $A$. Although $S$ is drawn first and $A$ is then determined by $(X,S)$, an observer who sees only $(X,A)$ cannot tell which set was planted. The next lemma shows that, given $(X,A)$, all sets $T$ with $A(X,T)=A$ are equally likely to be the planted set; in particular, $S$ is determined by $(X,A)$ exactly when there is only one such set. We call this the genie posterior, since it is the posterior of an estimator that is also given the positions $X$ by a genie. Such an estimator can only do better than one that observes $A$ alone.

\begin{lemma}[Genie posterior]\label{lem:genie}
For an adjacency matrix $A$ and a vector of positions $X$, let
\[
\mathcal{S}(X,A)=\{T\subseteq[n]:|T|=k,\ A(X,T)=A\}
\]
be the set of $k$-subsets that, when planted, produce $A$ from $X$. Let $A=A(X,S)$ be the observed adjacency matrix. Then, given $(X,A)$, the planted set $S$ is uniformly distributed on $\mathcal{S}(X,A)$. Consequently, for every estimator $\Shat=\Shat(A)$,
\[
\PP(\Shat=S)\le\EE\bigl[\,|\mathcal{S}(X,A)|^{-1}\bigr].
\]
\end{lemma}

\begin{proof}
We compute the conditional law of $S$ given $(X,A)$ by Bayes' formula. Fix a realization $(x,a)$ of $(X,A)$ for which $\mathcal S(x,a)$ is nonempty (this holds almost surely, since $S\in\mathcal S(X,A)$). The prior of $S$ is uniform over the $k$-subsets of $[n]$ and independent of $X$, so for every $T$ with $|T|=k$,
\[
\PP(S=T\mid X=x)=\binom nk^{-1}.
\]
Since $A=A(X,S)$ is a deterministic function of $(X,S)$, the likelihood is
\[
\PP(A=a\mid X=x,\,S=T)=\1\{A(x,T)=a\}=\1\{T\in\mathcal S(x,a)\}.
\]
Summing over all $k$-subsets $T'$, the evidence is
\[
\PP(A=a\mid X=x)=\sum_{T'}\binom nk^{-1}\1\{T'\in\mathcal S(x,a)\}=\binom nk^{-1}|\mathcal S(x,a)|.
\]
Bayes' formula therefore gives
\[
\PP(S=T\mid X=x,\,A=a)=\frac{\binom nk^{-1}\1\{T\in\mathcal S(x,a)\}}{\binom nk^{-1}|\mathcal S(x,a)|}=\frac{\1\{T\in\mathcal S(x,a)\}}{|\mathcal S(x,a)|}.
\]
This is the uniform law on $\mathcal S(x,a)$, which proves the first claim.

For the second claim, let $\Shat=\Shat(A)$ be any estimator. Given $(X,A)$, the set $\Shat$ is fixed, so by the first claim
\[
\PP(\Shat=S\mid X,A)=\PP(S=\Shat\mid X,A)=\frac{\1\{\Shat\in\mathcal S(X,A)\}}{|\mathcal S(X,A)|}\le\frac1{|\mathcal S(X,A)|}.
\]
The inequality is an equality when $\Shat\in\mathcal S(X,A)$, that is, when $\Shat$ is consistent with the observed graph, and the probability is $0$ otherwise.
Taking expectations on both sides, by the tower property,
\[
\PP(\Shat=S)\le\EE\bigl[\,|\mathcal S(X,A)|^{-1}\bigr].
\]
\end{proof}

In words, even a hypothetical estimator that is given $X$ by a genie can succeed with conditional probability at most $1/|\mathcal S(X,A)|$. Since every estimator $\Shat(A)$ is a special case of such an estimator, the same bound applies to it.

\begin{lemma}[Converse under a density condition]\label{lem:converse}
Let $m$ be fixed, $k\le cn$ for a constant $c\in(0,1)$, and $r_n<1/2$, and assume that
\begin{equation}\label{eq:Dconv}
\frac{n\,(2r_n)^m}{k^{m+1}}\longrightarrow\infty .
\end{equation}
If $(2r_n)^{m(k-1)}\ge c'>0$ along a subsequence, then $\liminf\EE|S\setminus\Shat|/k>0$ along it for every estimator. In particular, if almost exact recovery is possible, then $(2r_n)^{m(k-1)}\to0$.
\end{lemma}

\begin{proof}
The idea is as follows. A constant fraction of the clique vertices is hidden, and each hidden vertex has many competitors. Exchanging a hidden vertex with one of its competitors does not change the observed graph, so the estimator cannot tell them apart, and a guess of $k$ vertices cannot contain all of them.

Suppose $(2r_n)^{m(k-1)}\ge c'>0$ along a subsequence. Since
\[
|\Shat\triangle S|=2|S\setminus\Shat|,
\]
which holds because $|\Shat|=|S|=k$, so that $|\Shat\setminus S|=k-|\Shat\cap S|=|S\setminus\Shat|$, it suffices to show $\liminf\EE|S\setminus\Shat|/k>0$; indeed, $|S\setminus\Shat|/k\le1$, so convergence to $0$ in probability would force convergence of the expectation.

\emph{Step 1: a random clique vertex.} Here $S$, $X$ and $J$ are all random: $S$ is a uniform $k$-subset of $[n]$, independent of $X$, and, given $(S,X)$, the vertex $J$ is uniform on $S$. Since $J$ is uniform on $S$ given $(S,X)$ and $\Shat=\Shat(A)$ is a function of $(S,X)$,
\[
\PP(J\notin\Shat\mid S,X)=\frac{|S\setminus\Shat|}{k},\qquad\text{hence}\qquad \frac{\EE|S\setminus\Shat|}{k}=\PP(J\notin\Shat).
\]
Conditioning on $(S,X)$,
\[
\PP(J\text{ hidden}\mid S,X)=\sum_{i\in S}\PP(J=i\mid S,X)\,\1\{i\text{ hidden}\}=\frac Hk,
\]
where $H$ is the number of hidden vertices of $S$. By Lemma~\ref{lem:first}, $\EE[H]=k\,(2r_n)^{m(k-1)}$, so
\[
\PP(J\text{ hidden})=\frac{\EE[H]}{k}=(2r_n)^{m(k-1)}\ge c' .
\]
Since
\[
\PP(J\notin\Shat)\ge\PP(J\text{ hidden},\ J\notin\Shat)=\PP(J\text{ hidden})-\PP(J\text{ hidden},\ J\in\Shat),
\]
it remains to show that $\PP(J\text{ hidden},\ J\in\Shat)$ is a small fraction of $\PP(J\text{ hidden})$.

\emph{Step 2: generating $(S,J)$ from $(U,J)$.} It is convenient to describe the pair $(S,J)$ through $U=S\setminus\{J\}$. Draw $U$ uniformly among the $(k-1)$-subsets of $[n]$, independently of $X$. Then draw $J$ uniformly among the $n-k+1$ vertices outside $U$, and set $S=U\cup\{J\}$. This produces the same joint law of $(S,J)$ as in the model, in which $S$ is a uniform $k$-subset that is independent of $X$ (Lemma~\ref{lem:indep}) and, given $(S,X)$, $J$ is uniform on $S$. Indeed, every pair $(T,j)$ with $|T|=k$ and $j\in T$ arises from exactly one draw, namely $U=T\setminus\{j\}$ and $J=j$, and so it has probability
\[
\binom n{k-1}^{-1}\frac1{n-k+1}=\binom nk^{-1}\frac1k .
\]
In particular, given $(X,U)$, the vertex $J$ is uniform on the $n-k+1$ vertices outside $U$.

\emph{Step 3: the estimator cannot tell competitors apart.} Let
\[
\mathcal N=\bigl\{v\notin U:\ d(X_v,X_s)\le r_n\ \text{for all } s\in U\bigr\},
\]
a function of $(X,U)$. By definition, $J$ is hidden if and only if $J\in \mathcal N$, and on this event $\mathcal N=\{J\}\cup Q_J$. By Lemma~\ref{lem:swap}, on the event that $J$ is hidden we have $A(X,U\cup\{v\})=A(X,U\cup\{J\})=A$ for every $v\in \mathcal N$. Let $v_0$ be the smallest element of $\mathcal N$ (if $\mathcal N=\emptyset$, set $\Shat_0=\{1,\dots,k\}$) and put $\Shat_0=\Shat\bigl(A(X,U\cup\{v_0\})\bigr)$, a function of $(X,U)$ only. On the event that $J$ is hidden, $A=A(X,U\cup\{v_0\})$, so $\Shat=\Shat_0$. Since $J$ is uniform on the $n-k+1$ vertices outside $U$ given $(X,U)$,
\begin{align*}
\PP(J\text{ hidden},\ J\in\Shat\mid X,U)&=\frac{|\Shat_0\cap \mathcal N|}{n-k+1}\le\frac{\min\{k,|\mathcal N|\}}{n-k+1},\\
\PP(J\text{ hidden}\mid X,U)&=\frac{|\mathcal N|}{n-k+1},
\end{align*}
where we used $|\Shat_0|=k$. Fix $M>1$ and write $a=\min\{k,|\mathcal N|\}/(n-k+1)$ and $b=\PP(J\text{ hidden}\mid X,U)=|\mathcal N|/(n-k+1)$, so that the left side is at most $a$. We distinguish two cases.
\begin{itemize}
\item If $|\mathcal N|>Mk$, then $|\mathcal N|>k$ because $M>1$, so $\min\{k,|\mathcal N|\}=k<|\mathcal N|/M$ and $a<b/M$.
\item If $|\mathcal N|\le Mk$, then $\min\{k,|\mathcal N|\}\le|\mathcal N|$, so $a\le b$.
\end{itemize}
In both cases,
\[
\PP(J\text{ hidden},\ J\in\Shat\mid X,U)\le\Bigl(\frac1M+\1\{|\mathcal N|\le Mk\}\Bigr)\PP(J\text{ hidden}\mid X,U).
\]
Taking expectations gives
\[
\PP(J\text{ hidden},\ J\in\Shat)\le\frac1M\PP(J\text{ hidden})+\PP(J\text{ hidden},\ |\mathcal N|\le Mk),
\]
that is,
\[
\PP(J\text{ hidden},\ J\in\Shat)\le\PP(J\text{ hidden})\Bigl(\frac1M+\PP\bigl(|Q_J|\le Mk\mid J\text{ hidden}\bigr)\Bigr),
\]
because, when $J$ is hidden, $|\mathcal N|=1+|Q_J|$.

\emph{Step 4: conclusion.} By exchangeability of the clique vertices, the conditional law of $Q_J$ given that $J$ is hidden equals that of $Q_i$ given that $i$ is hidden, for any fixed $i\in S$. By Lemma~\ref{lem:competitors}, which applies under~\eqref{eq:Dconv}, $\PP(|Q_J|\le Mk\mid J\text{ hidden})\to0$ for every $M>1$. Hence
\begin{align*}
\frac{\EE|S\setminus\Shat|}{k}&=\PP(J\notin\Shat)\\
&\ge\PP(J\text{ hidden})-\PP(J\text{ hidden},\ J\in\Shat)\\
&\ge (2r_n)^{m(k-1)}\Bigl(1-\frac1M-o(1)\Bigr)\\
&\ge c'\Bigl(1-\frac1M-o(1)\Bigr).
\end{align*}
Letting $M\to\infty$ after $n\to\infty$ along the subsequence gives $\liminf\EE|S\setminus\Shat|/k\ge c'>0$, so almost exact recovery fails.
\end{proof}

\subsection{Proof of Theorem~\ref{thm:nec-free}}\label{sec:nodensity}

Theorem~\ref{thm:nec-free} has two parts. The necessity of $(2r_n)^{m(k-1)}\to0$ follows from Lemma~\ref{lem:converse}. The necessity of the second part of condition~\eqref{eq:clique-cond} rests on a different obstruction. When $kn(2r_n)^m$ is bounded, the planted clique is, with probability bounded away from zero, a connected component of the graph. When, in addition, $\Lambda_n$ is bounded away from zero, the random geometric graph has, with probability bounded away from zero, another connected component that is a $k$-clique. We need three lemmas.

\begin{lemma}[Close positions]\label{lem:close}
Let $0<r<1/3$ and let $V\subseteq[n]$ with $|V|=\ell\ge1$. The positions $X_v$, $v\in V$, are pairwise within distance $r$ with probability $(\ell r^{\ell-1})^m$. On this event, they lie in a product of $m$ arcs of length $r$, and $\bigcup_{v\in V}B(X_v,r)$ has volume at most $(3r)^m$.
\end{lemma}

\begin{proof}
The $m$ coordinates of the positions are independent, and the distance is the largest coordinate distance, so it suffices to consider one coordinate, that is, $\ell$ i.i.d.\ uniform points on a circle of circumference one with the circle distance. Suppose that the points are pairwise within distance $r$. Then they lie in the arc of length $2r$ centred at one of them. For two points of this arc, let $t\le2r<2/3$ be their distance along the arc. Their circle distance is $\min\{t,1-t\}$, and if $t>r$, then also $1-t>1/3>r$. Hence any two of the points are within distance $r$ along the arc, so all of them lie in a subarc of length $r$. Conversely, points in an arc of length $r$ are pairwise within distance $r$. The points lie in some arc of length $r$ if and only if they lie in the arc of length $r$ that starts at one of them and runs clockwise. Since $r<1/2$, almost surely at most one point starts such an arc. For each point, the probability is $r^{\ell-1}$. Hence the probability is $\ell r^{\ell-1}$, which proves the first claim. On this event, the positions lie in a product of arcs of length $r$, so the balls of radius $r$ around them lie in the product of the concentric arcs of length $3r<1$. This proves the last claim.
\end{proof}

\begin{lemma}[Relabelling symmetry]\label{lem:relabel}
For a permutation $\sigma$ of $[n]$ and an adjacency matrix $a$, let $\sigma a$ be the matrix with entries $(\sigma a)_{\sigma(u)\sigma(v)}=a_{uv}$. Then
\[
\PP(A=a,\ S=T)=\PP\bigl(A=\sigma a,\ S=\sigma(T)\bigr)
\]
for every adjacency matrix $a$ and every $k$-subset $T$ of $[n]$. In particular, if $\sigma a=a$ and $\PP(A=a)>0$, then $\PP(S=T\mid A=a)=\PP(S=\sigma(T)\mid A=a)$.
\end{lemma}

\begin{proof}
Put $X'_{\sigma(u)}=X_u$ for $u\in[n]$ and $S'=\sigma(S)$. The positions $X'_1,\dots,X'_n$ are again i.i.d.\ uniform, and $S'$ is again a uniform $k$-subset independent of them, so $(X',S')$ has the same law as $(X,S)$. A pair $\{\sigma(u),\sigma(v)\}$ lies inside $S'$ if and only if $\{u,v\}$ lies inside $S$, and $d(X'_{\sigma(u)},X'_{\sigma(v)})=d(X_u,X_v)$. Hence the adjacency matrix generated by $(X',S')$ is $\sigma A$, so $(\sigma A,\sigma(S))$ has the same law as $(A,S)$, and
\[
\PP(A=a,\ S=T)=\PP\bigl(\sigma A=\sigma a,\ \sigma(S)=\sigma(T)\bigr)=\PP\bigl(A=\sigma a,\ S=\sigma(T)\bigr).
\]
If $\sigma a=a$, dividing by $\PP(A=a)$ gives the second claim.
\end{proof}

\begin{lemma}[Isolated cliques]\label{lem:isolated}
Let $m$ be fixed and $r_n<1/2$, and let $\Lambda_n$ be as in Theorem~\ref{thm:uncond}. Suppose that, along a subsequence, $kn(2r_n)^m\le K$ and $\Lambda_n\ge1/K$ for a constant $K\ge1$. Put $K_1=(1+3^m/2^{m+1})K$ and $c_{m,K}=e^{-4K_1}/(16(2K+1))$. Then, for every estimator $\Shat$ and all large $n$ in the subsequence,
\[
\PP\bigl(|\Shat\triangle S|\ge k/2\bigr)\ge c_{m,K}.
\]
In particular, neither exact recovery nor almost exact recovery is possible.
\end{lemma}

\begin{proof}
Write $p=(2r_n)^m$. All statements below refer to large $n$ in the subsequence.

\emph{Step 1: consequences of the assumptions.} Since $k\ge2$, we have $np\le K/2$, so $p\to0$ and $r_n<1/3$. Moreover, $k^2/n\to0$. Indeed, $r_n^m=p/2^m\le K/(2^mnk)$, $\binom nk\le n^k/k!$ and $k!\ge(k/e)^k$ give
\[
\frac1K\le\Lambda_n\le\frac{n\,k^m}{k!}\Bigl(\frac{K}{2^mk}\Bigr)^{k-1}\le e\,n\,k^{m-1}\Bigl(\frac{eK}{2^mk^2}\Bigr)^{k-1}.
\]
If $k\ge\max\{eK,2m\}$, then $eK/(2^mk^2)\le1/k$ and the right-hand side is at most $e\,n\,k^{m-k}\le e\,n\,k^{-k/2}$, so that $k^{k/2}\le eKn$. Hence $k\le\max\{eK,2m,2\log(eKn)\}$, and in particular $k^2/n\to0$. Consequently, each factor of $\binom{n-k}k/\binom nk=\prod_{i=0}^{k-1}(n-k-i)/(n-i)$ is at least $1-2k/n$, so that
\[
\binom{n-k}k\ge\Bigl(1-\frac{2k}n\Bigr)^k\binom nk\ge\Bigl(1-\frac{2k^2}n\Bigr)\binom nk\ge\frac12\binom nk .
\]
Thus $\Lambda_n'=\binom{n-k}kk^mr_n^{m(k-1)}$ satisfies $\Lambda_n/2\le\Lambda_n'\le\Lambda_n$.

\emph{Step 2: the planted clique and another $k$-clique as components.} Let $E$ be the event that no vertex outside $S$ is adjacent to a vertex of $S$, so that the clique $S$ is a connected component of the graph. Let $Z$ be the number of $k$-subsets $T\subseteq[n]\setminus S$ that are cliques of the graph and have no neighbours outside $T$, that is, connected components that are $k$-cliques. Fix $S$ and a $k$-subset $T\subseteq[n]\setminus S$, and put $R=[n]\setminus(S\cup T)$. Consider the events
\begin{itemize}
\item[(a)] the positions of $T$ are pairwise within distance $r_n$;
\item[(b)] every vertex of $S$ is at distance more than $r_n$ from every vertex of $T$;
\item[(c)] every vertex of $R$ is at distance more than $r_n$ from every vertex of $S\cup T$.
\end{itemize}
Every pair involving a vertex outside $S$ is adjacent if and only if its distance is at most $r_n$ (Lemma~\ref{lem:indep}). Hence, on (a)--(c), $T$ is a clique, no vertex outside $T$ is adjacent to $T$, and no vertex outside $S$ is adjacent to $S$; thus $E$ holds and $T$ is counted by $Z$. By Lemma~\ref{lem:close}, (a) has probability $(kr_n^{k-1})^m$, and on (a) the union $U_T$ of the balls $B(X_t,r_n)$, $t\in T$, has volume at most $(3r_n)^m=(3/2)^mp$. Given the positions of $T$ on (a), each of the $k$ independent positions of $S$ avoids $U_T$ with probability at least $1-(3/2)^mp$, so (b) has conditional probability at least $1-(3/2)^mkp\ge1/2$, because $kp\le K/n$. Given the positions of $S\cup T$ on (a), the union of $U_T$ and of the balls $B(X_s,r_n)$, $s\in S$, has volume at most $(3/2)^mp+kp\le K_1/n$, because $p\le K/(2n)$ and $kp\le K/n$. Each of the $n-2k$ independent positions of $R$ avoids this union with probability at least $1-K_1/n$, so (c) has conditional probability at least $(1-K_1/n)^n\ge e^{-2K_1}$. Hence $\PP(E,\ T\text{ is counted by }Z)\ge\frac12e^{-2K_1}(kr_n^{k-1})^m$, and summing over $T$ gives
\[
\EE[Z\1_E]\ge\tfrac12e^{-2K_1}\Lambda_n' .
\]
For the second moment, note that $Z$ is at most the number of $k$-subsets of $[n]\setminus S$ satisfying (a), so $\EE Z\le\Lambda_n'$. Moreover, two distinct connected components are disjoint, so $Z(Z-1)$ is at most the number of ordered pairs of disjoint $k$-subsets of $[n]\setminus S$ that both satisfy (a). Since the positions of disjoint sets are independent, $\EE[Z(Z-1)]\le(\Lambda_n')^2$, and $\EE Z^2\le\Lambda_n'+(\Lambda_n')^2$. By the Cauchy--Schwarz inequality,
\[
(\EE[Z\1_E])^2=(\EE[Z\1_{E\cap\{Z\ge1\}}])^2\le\EE Z^2\,\PP(E\cap\{Z\ge1\}),
\]
so
\[
\PP\bigl(E\cap\{Z\ge1\}\bigr)\ge\frac{e^{-4K_1}}4\cdot\frac{(\Lambda_n')^2}{\Lambda_n'+(\Lambda_n')^2}=\frac{e^{-4K_1}}4\cdot\frac{\Lambda_n'}{1+\Lambda_n'}\ge\frac{e^{-4K_1}}{4(2K+1)},
\]
because $x\mapsto x/(1+x)$ is increasing and $\Lambda_n'\ge\Lambda_n/2\ge1/(2K)$.

\emph{Step 3: symmetry.} Let $F$ be the event that the graph has at least two connected components that are $k$-cliques; $F$ depends only on $A$. For an adjacency matrix $a$ in $F$, let $C_1(a),\dots,C_{N(a)}(a)$ be these components, so that $N(a)\ge2$. For any $j,j'$, a permutation that maps $C_j(a)$ onto $C_{j'}(a)$ and $C_{j'}(a)$ onto $C_j(a)$ and fixes all other vertices is an automorphism of $a$, because both components are complete graphs on $k$ vertices without further edges. By Lemma~\ref{lem:relabel}, the posterior probability $\pi(a)=\PP(S=C_j(a)\mid A=a)$ does not depend on $j$. Let $D$ be the event that $F$ holds and $S$ is one of the components $C_j(A)$. On $E\cap\{Z\ge1\}$, the clique $S$ and a set counted by $Z$ are two connected components that are $k$-cliques, so $E\cap\{Z\ge1\}\subseteq D$, and
\[
\PP(D)\ge e^{-4K_1}/(4(2K+1))
\]
by Step~2.

Now fix an estimator $\Shat$. Since the components $C_j(a)$ are disjoint and $|\Shat(a)|=k$, we have $\sum_j|\Shat(a)\cap C_j(a)|\le k$. Hence
\[
\EE\bigl[|\Shat\cap S|\,\1_D\bigr]=\sum_{a\in F}\PP(A=a)\,\pi(a)\sum_{j}|\Shat(a)\cap C_j(a)|\le k\sum_{a\in F}\PP(A=a)\,\pi(a)\le\frac k2\,\PP(D),
\]
where the last step uses $\PP(D)=\sum_{a\in F}\PP(A=a)N(a)\pi(a)$ and $N(a)\ge2$. Since $|S\setminus\Shat|=k-|\Shat\cap S|\le k$,
\[
\frac k2\,\PP(D)\le\EE\bigl[|S\setminus\Shat|\,\1_D\bigr]\le\frac k4\,\PP(D)+k\,\PP\Bigl(D,\ |S\setminus\Shat|\ge\frac k4\Bigr),
\]
so that
\[
\PP(|S\setminus\Shat|\ge k/4)\ge\PP(D)/4\ge c_{m,K}.
\] Since $|\Shat\triangle S|=2|S\setminus\Shat|$, this proves the claim. In particular, $\PP(\Shat\ne S)\ge c_{m,K}$ and $\PP(|\Shat\triangle S|\ge|S|/2)\ge c_{m,K}$ along the subsequence, so neither exact nor almost exact recovery holds.
\end{proof}

\begin{proof}[Proof of Theorem~\ref{thm:nec-free}]
We first show that $(2r_n)^{m(k-1)}\to0$. Suppose $(2r_n)^{m(k-1)}\ge c'>0$ along a subsequence, where we may take $c'<1$. Since $(2r_n)^m\le(2r_0)^m=:\theta<1$, the integer $k$ is bounded, and, as $k\ge2$, $(2r_n)^m\ge(c')^{1/(k-1)}\ge c'$. Hence $r_n\ge c_1>0$ for the constant $c_1=(c')^{1/m}/2$. Then
\[
\frac{n(2r_n)^m}{k^{m+1}}\to\infty,
\]
which is condition~\eqref{eq:Dstrong}. This holds because the lower bound on $(2r_n)^m$ is a constant. Since $k$ is bounded, $k\le n/2$ for large $n$, so Lemma~\ref{lem:converse}, with $c=1/2$, applies along this subsequence and shows that almost exact recovery fails. Exact recovery implies almost exact recovery, so exact recovery fails as well.

Next, suppose that the second part of condition~\eqref{eq:clique-cond} fails. Then there are a constant $K\ge1$ and a subsequence along which $kn(2r_n)^m\le K$ and $\Lambda_n\ge1/K$, and Lemma~\ref{lem:isolated} shows that neither exact nor almost exact recovery is possible along it.
\end{proof}

\section{Proofs for the planted dense subgraph}\label{sec:dense}

The proofs follow those for the clique, with the shell $\Sh(x)=B(x,r_1)\setminus B(x,r_2)$ in the role of the set of long edges. A vertex of $S$ is hidden if no other vertex of $S$ lies in its shell. Section~\ref{sec:dense} computes the moments of the number of hidden vertices, proves the necessary conditions by the label-swap argument, treats large radii with paths of length three, and finally proves the sufficient conditions for $\lambda r_n\le1/4$ with the induced-star algorithm. In contrast with the clique, the competitors of a hidden vertex range over the whole torus, which is why the necessary conditions need no restriction on $k$ beyond $k\le cn$. The standing assumption $\lambda r_n\le1/4$ of Subsection~\ref{sec:dense-notation} is used in Subsections~\ref{sec:dense-notation}--\ref{sec:dense-nec} and~\ref{sec:star}, except in Lemmas~\ref{lem:dswap} and~\ref{lem:dpair}, which hold for every $\lambda r_n<1/2$; the complementary regime $1/4<\lambda r_n<1/2$ is treated in Subsection~\ref{sec:dense-large}.

\subsection{Notation and standing assumption}\label{sec:dense-notation}

We write $r_1=r_{1n}=\lambda r_n$ and $r_2=r_{2n}=r_n$. The edge probability outside $S$ is $(2r_n)^m$, and inside $S$ it is $(2\lambda r_n)^m=\lambda^m(2r_n)^m$. Put
\[
\gamma_n=(\lambda^m-1)\,(2r_n)^m,\qquad\rho_n=1-\gamma_n .
\]
The \emph{shell} of a point $x\in\T^m$ is
\[
\Sh(x)=B(x,r_1)\setminus B(x,r_2),
\]
and $\vol(\Sh(x))=(2r_1)^m-(2r_2)^m=\gamma_n$ because $r_1<1/2$. Note that $y\in\Sh(x)$ if and only if $x\in\Sh(y)$, since both statements say $r_2<d(x,y)\le r_1$.

\emph{Standing assumption for the dense subgraph model: $\lambda r_n\le1/4$.} Then $(2\lambda r_n)^m\le2^{-m}\le1/2$, so $\gamma_n\le1/2$ and $\rho_n\in[1/2,1]$. The function $x\mapsto-\log(1-x)/x$ is increasing on $(0,1)$ and equals $2\ln2$ at $x=1/2$, so
\begin{equation}\label{eq:logbound}
\gamma\le-\log(1-\gamma)\le2\ln2\cdot\gamma\qquad\text{and}\qquad-\log(1-\gamma)\le\gamma+\gamma^2\qquad(\gamma\in[0,1/2]).
\end{equation}

\begin{lemma}\label{lem:drho}
Since $\lambda$ is fixed,
\begin{equation}\label{eq:drho}
\begin{gathered}
\rho_n^{\,k-1}\to0\iff k\,(2r_n)^m\to\infty,\\
k\rho_n^{\,k-1}\to0\iff(\lambda^m-1)(k-1)(2r_n)^m-\log k\to+\infty .
\end{gathered}
\end{equation}
\end{lemma}

\begin{proof}
By~\eqref{eq:logbound}, $(k-1)\gamma_n\le(k-1)(-\log\rho_n)\le2\ln2\,(k-1)\gamma_n$. Hence $\rho_n^{\,k-1}\to0$ if and only if $(k-1)\gamma_n\to\infty$. Since $\lambda^m-1>0$ is fixed, this is equivalent to $k(2r_n)^m\to\infty$. This is the first equivalence.

For the second equivalence, write $\Delta_n=(k-1)\gamma_n-\log k$. If $\Delta_n\to+\infty$, then
\[
k\rho_n^{\,k-1}=\exp\bigl(\log k-(k-1)(-\log\rho_n)\bigr)\le\exp\bigl(\log k-(k-1)\gamma_n\bigr)=e^{-\Delta_n}\to0 .
\]
Conversely, suppose $\Delta_n\le C$ along a subsequence; we show that $k\rho_n^{\,k-1}\not\to0$ along it. If $k$ is bounded along a further subsequence, then $\rho_n\ge1/2$ gives $k\rho_n^{\,k-1}\ge k\,2^{-(k-1)}$, which is bounded away from $0$ because $k$ is bounded. If $k\to\infty$ along a further subsequence, then $\gamma_n\le(\log k+C)/(k-1)\to0$, and by~\eqref{eq:logbound}
\[
(k-1)(-\log\rho_n)\le(k-1)\gamma_n(1+\gamma_n)\le\log k+C+(\log k+C)\gamma_n=\log k+C+o(1),
\]
because $(\log k+C)\gamma_n\le(\log k+C)^2/(k-1)\to0$. Therefore $k\rho_n^{\,k-1}\ge e^{-C-o(1)}$, which does not tend to $0$.
\end{proof}

\subsection{Hidden vertices}

For $\omega\ge0$ put
\[
\Sh_\omega(x)=B(x,r_1)\setminus B(x,(1+\omega)r_2).
\]
A vertex $i\in S$ is \emph{$\omega$-hidden} if $X_{i'}\notin\Sh_\omega(X_i)$ for every $i'\in S\setminus\{i\}$. Let $H_\omega$ be the number of $\omega$-hidden vertices, and write $H=H_0$ and call $0$-hidden vertices \emph{hidden}. A hidden vertex is joined to the rest of $S$ only by edges that look $r_2$-geometric.

\begin{lemma}[First moment]\label{lem:dfirst}
For $\omega\in[0,1]$,
\begin{align*}
\EE H_\omega&=k\bigl(1-(\gamma_n-(2r_n)^m((1+\omega)^m-1))_+\bigr)^{k-1}\le k\bigl(\rho_n+(2r_n)^m((1+\omega)^m-1)\bigr)^{k-1},\\
\EE H&=k\rho_n^{\,k-1}.
\end{align*}
Conditional on $X_i$ and on $i$ being hidden, the positions $(X_{i'})_{i'\in S\setminus\{i\}}$ are i.i.d.\ uniform on $\T^m\setminus\Sh(X_i)$.
\end{lemma}

\begin{proof}
Condition on $X_i$. The other clique positions are i.i.d.\ uniform (as in Lemma~\ref{lem:indep}), and each avoids $\Sh_\omega(X_i)$ with probability $1-\vol(\Sh_\omega(X_i))$. If $(1+\omega)r_2\le r_1$, then $\Sh_\omega(X_i)$ is a cube of volume $(2\lambda r_n)^m$ with a concentric cube of volume $(1+\omega)^m(2r_n)^m$ removed, so $\vol(\Sh_\omega)=(2\lambda r_n)^m-(1+\omega)^m(2r_n)^m$; otherwise $\Sh_\omega=\emptyset$. In both cases $\vol(\Sh_\omega)=((2\lambda r_n)^m-(1+\omega)^m(2r_n)^m)_+$ and the avoidance probability is $1-((2\lambda r_n)^m-(1+\omega)^m(2r_n)^m)_+$. Sum over $i\in S$. The conditional law is that of i.i.d.\ uniform points conditioned to lie in the complement of $\Sh(X_i)$, which has volume $\rho_n$.
\end{proof}

\begin{lemma}[Second moment]\label{lem:dsecond}
Let $r_1\le1/4$. Then
\[
\EE[H^2]\le \bar C_m\bigl(\EE H+(\EE H)^2\bigr),
\]
where $\bar C_m=6^m\,m!+9m+8$. Consequently
\[
\PP(H\ge1)\ge\frac{(\EE H)^2}{\EE H^2}\ge\frac{\min\{1,\EE H\}}{2\bar C_m}.
\]
\end{lemma}

\begin{proof}
If $k=2$ then $H^2\le2H$. Let $k\ge3$ and write $\varsigma=(2r_1)^{m-1}$, $\zeta=(k-2)/\rho_n$. Let $\mathrm{ov}(u)=\vol(\Sh(0)\cap\Sh(u))$ and
\[
D(u)=\gamma_n-\mathrm{ov}(u)=\vol(\Sh(u)\setminus\Sh(0)).
\]
Recall that a vertex $i\in S$ is hidden if no other vertex of $S$ lies in $\Sh(X_i)$. Since $H=\sum_{i\in S}\1\{i\text{ hidden}\}$,
\[
H^2=H+\sum_{i\ne j}\1\{i\text{ and }j\text{ are hidden}\},
\]
and, by exchangeability of the vertices of $S$,
\[
\EE H^2=\EE H+k(k-1)P_2,\qquad P_2=\PP(\text{vertices }1\text{ and }2\text{ of }S\text{ are both hidden}),
\]
where we label two clique vertices $1,2$. We now compute $P_2$. Condition on $(X_1,X_2)$ and put $u=X_2-X_1$. The other $k-2$ clique positions are i.i.d.\ uniform and independent of $(X_1,X_2)$ (Lemma~\ref{lem:indep}). Since $y\in\Sh(x)$ if and only if $x\in\Sh(y)$, and $\Sh(x)=x+\Sh(0)$, vertices $1$ and $2$ are adjacent through the shell, that is, one of them lies in the shell of the other, if and only if $u\in\Sh(0)$. Hence vertices $1$ and $2$ are both hidden if and only if $u\notin\Sh(0)$ and each of the other $k-2$ clique positions avoids $\Sh(X_1)\cup\Sh(X_2)$. Since $X_2=X_1+u$, we have $\Sh(X_1)=X_1+\Sh(0)$ and $\Sh(X_2)=X_1+\Sh(u)$, so
\[
\Sh(X_1)\cap\Sh(X_2)=\bigl(X_1+\Sh(0)\bigr)\cap\bigl(X_1+\Sh(u)\bigr)=X_1+\bigl(\Sh(0)\cap\Sh(u)\bigr).
\]
By translation invariance, $\Sh(X_1)\cap\Sh(X_2)$ has volume $\mathrm{ov}(u)$, and hence $\Sh(X_1)\cup\Sh(X_2)$ has volume $2\gamma_n-\mathrm{ov}(u)$. Each of the $k-2$ other positions avoids this union with probability $1-2\gamma_n+\mathrm{ov}(u)$, independently. Therefore
\[
\PP(1,2\text{ hidden}\mid X_1,X_2)=\1\{u\notin\Sh(0)\}\,\bigl(1-2\gamma_n+\mathrm{ov}(u)\bigr)^{k-2}.
\]
The vector $u=X_2-X_1$ is uniform on $\T^m$. Moreover, $1-2\gamma_n+\mathrm{ov}(u)=\rho_n-D(u)$, and
\[
0\le\rho_n-D(u)=1-2\gamma_n+\mathrm{ov}(u),
\]
since $\mathrm{ov}(u)\ge0$ and $\gamma_n\le1/2$. Integrating over $u$ gives
\[
P_2=\int_{u\notin\Sh(0)}(\rho_n-D(u))^{k-2}\,du\le\rho_n^{k-2}\int_{u\notin\Sh(0)}e^{-\zeta D(u)}\,du ,
\]
where we used $1-x\le e^{-x}$ and $\zeta=(k-2)/\rho_n$.

Next, we bound the integral in $P_2$. Recall
\[
\int_{\T^m}\mathrm{ov}(u)\,du=\gamma_n^2 .
\]
Indeed, $\mathrm{ov}(u)=\int_{\T^m}\1\{x\in\Sh(0)\}\,\1\{x\in\Sh(u)\}\,dx$, and, since the integrand is nonnegative, Fubini's theorem gives
\begin{align*}
\int_{\T^m}\mathrm{ov}(u)\,du&=\int_{\T^m}\int_{\T^m}\1\{x\in\Sh(0)\}\,\1\{x\in\Sh(u)\}\,dx\,du\\
&=\int_{\T^m}\1\{x\in\Sh(0)\}\Bigl(\int_{\T^m}\1\{x\in\Sh(u)\}\,du\Bigr)dx\\
&=\int_{\T^m}\1\{x\in\Sh(0)\}\,\vol\{u\in\T^m:\ x\in\Sh(u)\}\,dx\\
&=\gamma_n\int_{\T^m}\1\{x\in\Sh(0)\}\,dx=\gamma_n^2 .
\end{align*}
The last line holds because $x\in\Sh(u)$ if and only if $u\in\Sh(x)$, so $\{u:x\in\Sh(u)\}=\Sh(x)$, which has volume $\gamma_n$.

The integration region $\{u\notin\Sh(0)\}$ in the integral defining $P_2$ is the union of the three zones
\[
Z_1=\{|u|_\infty\le\min\{r_1-r_2,r_2\}\},\ \ \ \ 
Z_2=\{r_1-r_2<|u|_\infty\le r_2\},\ \ \ \ Z_3=\{|u|_\infty>r_1\}.\]
Indeed, $u\notin\Sh(0)$ if and only if $|u|_\infty\le r_2$ or $|u|_\infty>r_1$, and the first case is split at $r_1-r_2$, the point at which the lower bound on $D(u)$ changes. We bound the integral over each zone separately.

\emph{Lower bound on $D(u)$ near the origin.} Let $u\ne0$ with $|u|_\infty=|u_l|=t\le r_2$, and take $u_l>0$ (the other sign is symmetric). Let $Y$ be the set of $y$ with $y_l-u_l\in(\max\{r_2,r_1-t\},r_1]$ and $|y_{l'}-u_{l'}|\le r_1$ for $l'\ne l$. For $y\in Y$, $d(y,u)=\max_{l'}|y_{l'}-u_{l'}|$ is at least $y_l-u_l>r_2$ and at most $r_1$, so $d(y,u)\in(r_2,r_1]$ and $y\in\Sh(u)$. Moreover, $y_l>u_l+r_1-t=r_1$ and $y_l\le t+r_1\le2r_1\le1/2$, so $d(0,y)\ge y_l>r_1$ and $y\notin B(0,r_1)\supseteq\Sh(0)$. Hence
\[
D(u)\ge\vol(Y)=\min\{r_1-r_2,\,t\}\,\varsigma,
\]
where $\varsigma=(2r_1)^{m-1}$ is the volume of the set of $(y_{l'})_{l'\ne l}$ with $|y_{l'}-u_{l'}|\le r_1$, and $\min\{r_1-r_2,t\}$ is the length of the allowed interval for $y_l-u_l$.

\emph{Zone $Z_1$.} Here $D(u)\ge \varsigma|u|_\infty$, so
\[
\int_{Z_1}e^{-\zeta D(u)}\,du\le\int_{\mathbb R^m}e^{-\zeta \varsigma|u|_\infty}du=\frac{2^mm!}{(\zeta \varsigma)^m}.
\]
Also
\[
\int_{Z_1}e^{-\zeta D(u)}\,du\le\vol(Z_1)\le (2\lambda r_n)^m.
\]
The contribution of $Z_1$ to $k(k-1)P_2$ is at most $k^2\rho_n^{k-2}\int_{Z_1}e^{-\zeta D(u)}\,du$, and we compare it with $\EE H=k\rho_n^{k-1}$. Put $\chi=k(2\lambda r_n)^m=k(2r_1)^m$. Since $\varsigma=(2r_1)^{m-1}$, we have $\varsigma^m=(2\lambda r_n)^{m(m-1)}$ and $\chi^{1-m}=k^{1-m}\varsigma^{-m}$. By the two bounds above,
\[
\frac{k^2\rho_n^{k-2}}{k\rho_n^{k-1}}\int_{Z_1}e^{-\zeta D(u)}\,du=\frac{k}{\rho_n}\int_{Z_1}e^{-\zeta D(u)}\,du\le\min\Bigl\{\frac{k}{\rho_n}(2\lambda r_n)^m,\ \frac{k}{\rho_n}\cdot\frac{2^mm!}{(\zeta \varsigma)^m}\Bigr\}.
\]
We simplify the two terms separately.
\begin{itemize}
\item[(i)] Since $\rho_n\ge1/2$, the first term is at most $2k(2\lambda r_n)^m=2\chi$.
\item[(ii)] Since $\zeta=(k-2)/\rho_n$, we have $(\zeta \varsigma)^m=(k-2)^m\varsigma^m/\rho_n^m$, so the second term equals
\[
\frac{2^mm!\,\rho_n^{m-1}k}{(k-2)^m\varsigma^m}\le\frac{2^m\,m!\,k}{(k-2)^m\varsigma^m}\le\frac{6^m\,m!\,k}{k^m\varsigma^m}=6^mm!\,\chi^{1-m},
\]
where we used $\rho_n\le1$ and $k\le3(k-2)$ (valid because $k\ge3$), so that $(k-2)^m\ge(k/3)^m$.
\end{itemize}
Therefore
\[
\frac{k^2\rho_n^{k-2}}{k\rho_n^{k-1}}\int_{Z_1}e^{-\zeta D(u)}\,du\le\min\{2\chi,\,6^mm!\,\chi^{1-m}\}\le6^mm!.
\]
The last inequality holds because, if $\chi\ge1$, then $\chi^{1-m}\le1$ and $6^mm!\,\chi^{1-m}\le6^mm!$, whereas, if $\chi<1$, then $2\chi<2\le6^mm!$.

\emph{Zone $Z_2$} (nonempty only if $r_1-r_2<r_2$). Here $D(u)\ge \varsigma(r_1-r_2)$. Since $\gamma_n=(2r_1)^m-(2r_2)^m$, the mean value theorem applied to $x\mapsto x^m$ on $[2r_2,2r_1]$ gives
\[
\gamma_n\le m(2r_1)^{m-1}\cdot2(r_1-r_2)=2m\varsigma(r_1-r_2),
\]
so
\[
\mathrm{ov}(u)=\gamma_n-D(u)\le\theta\gamma_n
\]
with $\theta=1-\tfrac1{2m}$. We now use the elementary convexity bound
\[
e^{\zeta x}\le1+\frac{x}{b}\bigl(e^{\zeta b}-1\bigr)\qquad\text{for }x\in[0,b],
\]
with $x=\mathrm{ov}(u)\in[0,\theta\gamma_n]$ and $b=\theta\gamma_n$. Since $\mathrm{ov}(u)\ge0$, we also have
\[
\int_{Z_2}\mathrm{ov}(u)\,du\le\int_{\T^m}\mathrm{ov}(u)\,du=\gamma_n^2.
\]
Therefore
\begin{align*}
\int_{Z_2}e^{\zeta\,\mathrm{ov}(u)}\,du&\le\int_{Z_2}\Bigl(1+\frac{\mathrm{ov}(u)}{\theta\gamma_n}\bigl(e^{\zeta\theta\gamma_n}-1\bigr)\Bigr)du\\
&\le\vol(Z_2)+\frac{e^{\zeta\theta\gamma_n}}{\theta\gamma_n}\int_{Z_2}\mathrm{ov}(u)\,du\\
&\le\vol(Z_2)+\frac{e^{\zeta\theta\gamma_n}}{\theta\gamma_n}\,\gamma_n^2=\vol(Z_2)+\frac{\gamma_n}{\theta}\,e^{\zeta\theta\gamma_n},
\end{align*}
hence
\[
\int_{Z_2}e^{-\zeta D(u)}\,du\le (2r_n)^me^{-\zeta\gamma_n}+2\gamma_n e^{-\frac{\zeta\gamma_n}{2m}} .
\]

\emph{Zone $Z_3$.} Let $|u_{l^*}|>r_1$, and assume $u_{l^*}>0$; the case $u_{l^*}<0$ is symmetric, with $(0,r_1]$ replaced by $[-r_1,0)$. In coordinate $l^*$, the arcs $[-r_1,r_1]$ and $[u_{l^*}-r_1,u_{l^*}+r_1]$ overlap only inside $(0,r_1]$ (there is no wrap-around because $r_1\le1/4$). So, for every such $u$,
\[
\Sh(0)\cap\Sh(u)\subseteq\Sh(0)\cap\{x\in\T^m:\ x_{l^*}\in(0,r_1]\},
\]
which has volume $\gamma_n/2$ by the reflection symmetry $x\mapsto x'$, where $x'$ is $x$ with its $l^*$-th coordinate $x_{l^*}$ replaced by $-x_{l^*}$. Thus $\mathrm{ov}(u)\le\gamma_n/2$ on $Z_3$. Since $D(u)=\gamma_n-\mathrm{ov}(u)$, we have $e^{-\zeta D(u)}=e^{-\zeta\gamma_n}e^{\zeta\,\mathrm{ov}(u)}$. The convexity bound above, with $x=\mathrm{ov}(u)\in[0,\gamma_n/2]$ and $b=\gamma_n/2$, therefore gives
\begin{align*}
\int_{Z_3}e^{-\zeta D(u)}\,du&=e^{-\zeta\gamma_n}\int_{Z_3}e^{\zeta\,\mathrm{ov}(u)}\,du\\
&\le e^{-\zeta\gamma_n}\int_{Z_3}\Bigl(1+\frac{2\,\mathrm{ov}(u)}{\gamma_n}\bigl(e^{\zeta\gamma_n/2}-1\bigr)\Bigr)du\\
&\le e^{-\zeta\gamma_n}\Bigl(\vol(Z_3)+\frac{2e^{\zeta\gamma_n/2}}{\gamma_n}\int_{Z_3}\mathrm{ov}(u)\,du\Bigr)\\
&\le e^{-\zeta\gamma_n}+2\gamma_n e^{-\frac{\zeta\gamma_n}{2}}\\
&\le e^{-\zeta\gamma_n}+2\gamma_n e^{-\frac{\zeta\gamma_n}{2m}} .
\end{align*}
In the fourth line we used $\vol(Z_3)\le1$ and $\int_{Z_3}\mathrm{ov}(u)\,du\le\int_{\T^m}\mathrm{ov}(u)\,du=\gamma_n^2$, and in the last line $m\ge1$.

\emph{Collecting.} Since $k(k-1)\le k^2$, the decomposition of $\{u\notin\Sh(0)\}$ into the zones $Z_1$, $Z_2$, $Z_3$ gives
\[
k(k-1)P_2\le k^2\rho_n^{k-2}\bigl(I_1+I_2+I_3\bigr),\qquad I_j=\int_{Z_j}e^{-\zeta D(u)}\,du .
\]
By the bounds for the three zones, and since $(2r_n)^m\le1$,
\begin{align*}
k^2\rho_n^{k-2}I_1&\le6^mm!\,k\rho_n^{k-1},\\
k^2\rho_n^{k-2}(I_2+I_3)&\le k^2\rho_n^{k-2}\Bigl(2e^{-\zeta\gamma_n}+4\gamma_ne^{-\frac{\zeta\gamma_n}{2m}}\Bigr).
\end{align*}
We now bound the right-hand sides in terms of $\EE H$. Recall that $\EE H=k\rho_n^{k-1}$ by Lemma~\ref{lem:dfirst}. The inequality $\ln y\le y-1$ with $y=1/\rho_n$ gives $\ln(1/\rho_n)\le1/\rho_n-1=\gamma_n/\rho_n$, that is,
\[
e^{-\frac{\gamma_n}{\rho_n}}\le\rho_n=1-\gamma_n .
\]
Since $\zeta=(k-2)/\rho_n$, we have $e^{-\zeta\gamma_n}=\bigl(e^{-\gamma_n/\rho_n}\bigr)^{k-2}\le\rho_n^{k-2}$, so
\[
k^2\rho_n^{k-2}\cdot2e^{-\zeta\gamma_n}\le2k^2\rho_n^{2k-4}=2(\EE H)^2\rho_n^{-2}\le8(\EE H)^2 .
\]
With $ye^{-y/(2m\rho_n)}\le2m\rho_n/e$ and letting $y=(k-2)\gamma_n$,
\[
k^2\rho_n^{k-2}\cdot4\gamma_n e^{-\frac{\zeta\gamma_n}{2m}}\le4k\rho_n^{k-2}\cdot3y\,e^{-\frac{y}{2m\rho_n}}\le\frac{24m}{e}\,k\rho_n^{k-1}\le9m\,\EE H .
\]
Adding the three zones,
\[
\EE H^2\le\EE H+(6^mm!+9m)\EE H+8(\EE H)^2\le \bar C_m(\EE H+(\EE H)^2).
\]
Since $H$ is a nonnegative integer, $\EE H=\EE\bigl[H\,\1\{H\ge1\}\bigr]$, and the Cauchy--Schwarz inequality gives
\[
\EE H\le\sqrt{\EE H^2}\,\sqrt{\PP(H\ge1)},
\]
so
\[
\PP(H\ge1)\ge\frac{(\EE H)^2}{\EE H^2}\ge\frac{(\EE H)^2}{\bar C_m\bigl(\EE H+(\EE H)^2\bigr)} .
\]
Finally,
\[
\frac{(\EE H)^2}{\EE H+(\EE H)^2}=\frac{\EE H}{1+\EE H}\ge\frac12\min\{1,\EE H\},
\]
because $\EE H/(1+\EE H)\ge1/2$ if $\EE H\ge1$, and $\EE H/(1+\EE H)\ge\EE H/2$ if $\EE H<1$. This gives the claim.
\end{proof}

\subsection{Proof of Theorem~\ref{thm:dense-nec} for $r_1\le1/4$}\label{sec:dense-nec}

\begin{lemma}[Label swap]\label{lem:dswap}
Let $i\in S$ be hidden, let $j\notin S$, and suppose no $s\in S\setminus\{i\}$ has $X_s\in\Sh(X_j)$. Put $S'=(S\setminus\{i\})\cup\{j\}$. Then $A(X,S')=A(X,S)$.
\end{lemma}

\begin{proof}
Recall that for a set $T$ of size $k$, a pair $\{u,v\}$ is adjacent in $A(X,T)$ if and only if $d(X_u,X_v)\le r_1$ when $\{u,v\}\subseteq T$, and if and only if $d(X_u,X_v)\le r_2$ otherwise. Note that $S'$ and $S$ differ only in the vertices $i$ and $j$, with $i\in S\setminus S'$ and $j\in S'\setminus S$. We compare the two rules for each pair $\{u,v\}$.
\begin{itemize}
\item \emph{Neither $u$ nor $v$ belongs to $\{i,j\}$.} Then $\{u,v\}\subseteq S$ if and only if $\{u,v\}\subseteq S'$, so the same threshold is used under $S$ and $S'$.
\item \emph{The pair is $\{i,s\}$ with $s\in S\setminus\{i\}$.} Under $S$ both endpoints lie in $S$, so adjacency means $d(X_i,X_s)\le r_1$. Under $S'$ the vertex $i$ is not in $S'$, so adjacency means $d(X_i,X_s)\le r_2$. Since $i$ is hidden, $d(X_i,X_s)\le r_1$ implies $d(X_i,X_s)\le r_2$, and the converse implication holds because $r_2<r_1$. Hence
\[
\1\{d(X_i,X_s)\le r_1\}=\1\{d(X_i,X_s)\le r_2\},
\]
that is, the entry $A_{is}$ takes the same value in $A(X,S)$ and in $A(X,S')$.
\item \emph{The pair is $\{j,s\}$ with $s\in S\setminus\{i\}$.} Under $S$ the vertex $j$ is not in $S$, so adjacency means $d(X_j,X_s)\le r_2$. Under $S'$ both endpoints lie in $S'$, so adjacency means $d(X_j,X_s)\le r_1$. By assumption $X_s\notin\Sh(X_j)$, that is, $d(X_j,X_s)\le r_2$ or $d(X_j,X_s)>r_1$. In the first case $d(X_j,X_s)\le r_2<r_1$, so both indicators equal $1$. In the second case $d(X_j,X_s)>r_1>r_2$, so both equal $0$. Hence
\[
\1\{d(X_j,X_s)\le r_2\}=\1\{d(X_j,X_s)\le r_1\},
\]
that is, the entry $A_{js}$ takes the same value in $A(X,S)$ and in $A(X,S')$.
\item \emph{The pair is $\{i,j\}$.} Under $S$ the vertex $j$ is not in $S$, and under $S'$ the vertex $i$ is not in $S'$. So $\{i,j\}$ is not contained in $S$ or in $S'$, and adjacency means $d(X_i,X_j)\le r_2$ under both, so the entry $A_{ij}$ takes the same value in $A(X,S)$ and in $A(X,S')$.
\end{itemize}
Therefore every entry of $A(X,S')$ equals the corresponding entry of $A(X,S)$.
\end{proof}

For $i\in S$ let $Q_i$ be the set of $j\notin S$ with $X_s\notin\Sh(X_j)$ for all $s\in S\setminus\{i\}$; we call the elements of $Q_i$ the \emph{competitors} of $i$. By Lemma~\ref{lem:dswap}, a hidden vertex $i$ can be exchanged with any of its competitors without changing $A$. In the planted clique model, a competitor of a hidden vertex $i$ must lie within distance $r_n$ of every vertex of $S\setminus\{i\}$, and hence within distance $2r_n$ of $X_i$. Here, in contrast, whether $j$ is a competitor of $i$ depends only on the positions of $S\setminus\{i\}$ relative to the shell of $X_j$, and not on $X_i$, so competitors can lie anywhere on the torus. The genie lemma, Lemma~\ref{lem:genie}, holds verbatim for the dense subgraph model, since $A$ is a deterministic function of $(X,S)$ and $S$ is uniform and independent of $X$.

Lemma~\ref{lem:dswap}, the construction below and Lemma~\ref{lem:dpair} use neither the standing assumption $r_1\le1/4$ nor any condition on $k$ or on the density of the graph; they only use $r_1<1/2$, which ensures that every shell has volume $\gamma_n$.

\emph{A random planted vertex and a random outside vertex.} Assume $k\le n-1$. Let $J$ and $J'$ be random vertices that, given $(S,X)$, are independent, with $J$ uniform on $S$ and $J'$ uniform on $[n]\setminus S$. Their conditional law given $(S,X)$ depends only on $S$, so $(S,J,J')$ is independent of $X$. Put $U=S\setminus\{J\}$. Every triple $(T,j,j')$ with $T\subseteq[n]$, $|T|=k-1$, $j,j'\notin T$ and $j\ne j'$ arises from exactly one triple $(S,J,J')$, namely $S=T\cup\{j\}$, $J=j$ and $J'=j'$, and it therefore has probability $\binom nk^{-1}k^{-1}(n-k)^{-1}$, which does not depend on $(T,j,j')$. Hence $(U,J,J')$ is uniformly distributed over such triples and is independent of $X$. In particular, given $(X,U)$, the vertex $J$ is uniform on the $n-k+1$ vertices outside $U$, and the pair $(J,J')$ is uniform on the ordered pairs of distinct vertices outside $U$, so that $(J,J')$ and $(J',J)$ have the same conditional law given $(X,U)$. Moreover, given $(U,J,J')$ and the positions $(X_s)_{s\in U}$, the positions $X_v$, $v\notin U$, are i.i.d.\ uniform on $\T^m$. Define
\[
V=\T^m\setminus\bigcup_{s\in U}\Sh(X_s),\qquad \mathcal N=\{v\notin U:\ X_v\in V\},
\]
both functions of $(X,U)$. Since $y\in\Sh(x)$ if and only if $x\in\Sh(y)$, a vertex $v\notin U$ belongs to $\mathcal N$ if and only if no $s\in U$ has $X_s\in\Sh(X_v)$. Consequently, $J$ is hidden if and only if $J\in\mathcal N$, and on this event $\mathcal N=\{J\}\cup Q_J$. Given $U$, the $k-1$ positions $X_s$, $s\in U$, are i.i.d.\ uniform, and each avoids the shell of a fixed point $x$ with probability $1-\gamma_n=\rho_n$, so by Fubini's theorem
\begin{equation}\label{eq:EvolV}
\EE\,\vol(V)=\int_{\T^m}\PP\bigl(X_s\notin\Sh(x)\ \text{for all } s\in U\bigr)\,dx=\rho_n^{\,k-1}.
\end{equation}

\begin{lemma}[Pairing]\label{lem:dpair}
Let $2\le k\le n-1$. Every estimator $\Shat=\Shat(A)$ satisfies
\[
\frac{\EE|S\setminus\Shat|}{k}\ \ge\ \frac{n-k}{n}\,\rho_n^{\,2(k-1)} .
\]
\end{lemma}

\begin{proof}
Since $|\Shat|=|S|=k$, we have $|\Shat\setminus S|=|S\setminus\Shat|$. Given $(S,X)$, the vertex $J$ is uniform on $S$ and $J'$ is uniform on $[n]\setminus S$, so
\[
\PP(J\notin\Shat)=\frac{\EE|S\setminus\Shat|}{k},\qquad\PP(J'\in\Shat)=\frac{\EE|\Shat\setminus S|}{n-k}=\frac{k}{n-k}\,\PP(J\notin\Shat).
\]
Adding these identities gives $\PP(J\notin\Shat)+\PP(J'\in\Shat)=\frac{n}{n-k}\PP(J\notin\Shat)$, that is,
\begin{equation}\label{eq:pair-identity}
\frac{\EE|S\setminus\Shat|}{k}=\frac{n-k}{n}\Bigl(\PP(J\notin\Shat)+\PP(J'\in\Shat)\Bigr).
\end{equation}

Let $E=\{J\in\mathcal N,\ J'\in\mathcal N\}$, an event that is symmetric in $J$ and $J'$. For $v\notin U$ put $\Shat_v=\Shat\bigl(A(X,U\cup\{v\})\bigr)$, a $k$-subset of $[n]$ determined by $(X,U,v)$. Since $A=A(X,U\cup\{J\})$, we have $\Shat=\Shat_J$. On $E$, the vertex $J$ is hidden and $J'\in Q_J$, so Lemma~\ref{lem:dswap} gives $A(X,U\cup\{J'\})=A(X,U\cup\{J\})$, and hence $\Shat_{J'}=\Shat_J$. Using this identity in the first and the last step, and the exchangeability of $(J,J')$ given $(X,U)$ in the middle step, we obtain
\begin{align*}
\PP(J'\in\Shat,\ E\mid X,U)&=\PP\bigl(J'\in\Shat_{J'},\ E\mid X,U\bigr)\\
&=\PP\bigl(J\in\Shat_J,\ E\mid X,U\bigr)=\PP(J\in\Shat,\ E\mid X,U).
\end{align*}
Taking expectations,
\[
\PP(J\notin\Shat)+\PP(J'\in\Shat)\ \ge\ \PP(J\notin\Shat,\ E)+\PP(J\in\Shat,\ E)=\PP(E).
\]
In words, on $E$ the graph does not reveal which of $J$ and $J'$ belongs to $S$, and the probabilities of missing $J$ and of selecting $J'$ add up to at least $\PP(E)$.

It remains to bound $\PP(E)$ from below. Given $(U,J,J')$ and $(X_s)_{s\in U}$, the set $V$ is fixed and the positions $X_J$ and $X_{J'}$ are independent and uniform on $\T^m$, so the conditional probability of $E$ is $\vol(V)^2$. By the Cauchy--Schwarz inequality and~\eqref{eq:EvolV},
\[
\PP(E)=\EE\bigl[\vol(V)^2\bigr]\ge\bigl(\EE\,\vol(V)\bigr)^2=\rho_n^{\,2(k-1)} .
\]
Together with~\eqref{eq:pair-identity}, this proves the lemma.
\end{proof}

Lemma~\ref{lem:dpair} is nonasymptotic. Its constant $(n-k)/n$ cannot be improved: for fixed $n$ and $k$, when the radius tends to zero, the graph is empty with probability tending to one, so every estimator satisfies $\EE|S\setminus\Shat|/k\to1-k/n$, while $\rho_n\to1$.

\begin{proof}[Proof of Theorem~\ref{thm:dense-nec}\textnormal{(i)}]
Suppose that $k(2r_n)^m\not\to\infty$. By Lemma~\ref{lem:drho}, $\rho_n^{\,k-1}\not\to0$, so $\rho_n^{\,k-1}\ge c'>0$ along a subsequence. Since $k\le cn$, Lemma~\ref{lem:dpair} gives, for every estimator $\Shat$,
\[
\frac{\EE|S\setminus\Shat|}{k}\ge(1-c)\,\rho_n^{\,2(k-1)}\ge(1-c)\,(c')^2
\]
along this subsequence. If almost exact recovery were possible, then $|\Shat\triangle S|/k=2|S\setminus\Shat|/k$ would tend to $0$ in probability; since it is bounded by $2$, its expectation would tend to $0$ as well, which is a contradiction. Hence almost exact recovery is impossible.
\end{proof}

\begin{proof}[Proof of Theorem~\ref{thm:dense-nec}\textnormal{(ii)}]
Suppose that $(\lambda^m-1)(k-1)(2r_n)^m-\log k\not\to+\infty$. By Lemma~\ref{lem:drho}, $k\rho_n^{\,k-1}\not\to0$, and $\EE H=k\rho_n^{\,k-1}$ by Lemma~\ref{lem:dfirst}. Hence $\EE H\ge c'>0$ along a subsequence, and we work along it. Let $H^*$ be the number of hidden vertices $i\in S$ with $Q_i\ne\emptyset$.

\emph{Step 1: one competitor suffices.} On $\{H^*\ge1\}$ there are a hidden vertex $i\in S$ and a vertex $j\in Q_i$, and by Lemma~\ref{lem:dswap} the set $(S\setminus\{i\})\cup\{j\}\ne S$ produces the same graph as $S$. Hence $|\mathcal S(X,A)|\ge2$ on $\{H^*\ge1\}$, where $\mathcal S(X,A)$ is defined as in Lemma~\ref{lem:genie}, and Lemma~\ref{lem:genie} gives
\begin{align*}
\PP(\Shat=S)&\le\EE\bigl[|\mathcal S(X,A)|^{-1}\bigr]\\
&\le\PP(H^*=0)+\frac12\PP(H^*\ge1)=1-\frac12\PP(H^*\ge1).
\end{align*}

\emph{Step 2: first moment of $H^*$.} Let $J$, $J'$, $U$, $V$ and $\mathcal N$ be as above. Given $(S,X)$, the vertex $J$ is uniform on $S$, so $\PP(J\text{ hidden},\ Q_J\ne\emptyset\mid S,X)=H^*/k$. Moreover, the event $\{J\text{ hidden},\ Q_J\ne\emptyset\}$ equals $\{J\in\mathcal N,\ |\mathcal N|\ge2\}$. Given $(U,J,J')$ and $(X_s)_{s\in U}$, the position $X_J$ lies in $V$ with probability $\vol(V)$, and, independently, at least one of the $n-k$ vertices outside $U\cup\{J\}$ has its position in $V$ with probability $1-(1-\vol(V))^{n-k}$. Therefore
\[
\EE H^*=k\,\PP\bigl(J\in\mathcal N,\ |\mathcal N|\ge2\bigr)=k\,\EE\bigl[\phi(\vol(V))\bigr],
\]
where $\phi(p)=p\bigl(1-(1-p)^{n-k}\bigr)$. Since $(1-p)^{n-k}\le e^{-(n-k)p}\le1/(1+(n-k)p)$, we have $\phi(p)\ge\psi(p)$ for $p\in[0,1]$, where
\[
\psi(p)=\frac{(n-k)p^2}{1+(n-k)p}=p-\frac1{n-k}+\frac1{(n-k)\bigl(1+(n-k)p\bigr)}
\]
is convex. By Jensen's inequality and~\eqref{eq:EvolV},
\begin{align*}
\EE H^*&\ge k\,\psi\bigl(\rho_n^{\,k-1}\bigr)=\EE H\cdot\frac{(n-k)\rho_n^{\,k-1}}{1+(n-k)\rho_n^{\,k-1}}\\
&\ge\EE H\cdot\frac{\beta_c\,k\rho_n^{\,k-1}}{1+\beta_c\,k\rho_n^{\,k-1}}\ge\beta_c\,\frac{(\EE H)^2}{1+\EE H},
\end{align*}
where $\beta_c=\min\{1,(1-c)/c\}$. The second inequality uses $n-k\ge(1-c)n\ge(1-c)k/c\ge\beta_ck$ and the monotonicity of $x\mapsto x/(1+x)$, and the third uses $1+\beta_cx\le1+x$ for $x\ge0$.

\emph{Step 3: second moment.} Since $0\le H^*\le H$, Lemma~\ref{lem:dsecond} gives $\EE[(H^*)^2]\le\EE H^2\le \bar C_m\bigl(\EE H+(\EE H)^2\bigr)$. As $H^*$ is a nonnegative integer, the Cauchy--Schwarz inequality, as at the end of the proof of Lemma~\ref{lem:dsecond}, gives
\[
\PP(H^*\ge1)\ge\frac{(\EE H^*)^2}{\EE[(H^*)^2]}\ge\frac{\beta_c^2(\EE H)^4/(1+\EE H)^2}{\bar C_m\,\EE H\,(1+\EE H)}=\frac{\beta_c^2}{\bar C_m}\Bigl(\frac{\EE H}{1+\EE H}\Bigr)^3 .
\]

\emph{Step 4: conclusion.} By Steps~1 and~3,
\[
\PP(\Shat\ne S)\ge\frac{\beta_c^2}{2\bar C_m}\Bigl(\frac{\EE H}{1+\EE H}\Bigr)^3\ge\frac{\beta_c^2}{2\bar C_m}\Bigl(\frac{c'}{1+c'}\Bigr)^3
\]
for every estimator $\Shat$ along the subsequence, so exact recovery is impossible.
\end{proof}

\subsection{The case $\lambda r_n>1/4$}\label{sec:dense-large}

Subsections~\ref{sec:dense-notation}--\ref{sec:dense-nec} and~\ref{sec:star} assume $\lambda r_n\le1/4$. Theorems~\ref{thm:dense-uncond} and~\ref{thm:dense-nec} for $\lambda r_n\le r_0<1/2$ follow from that case and the proposition below, by passing to subsequences: every subsequence of $(n)$ contains a further subsequence along which either $\lambda r_n\le1/4$ for all $n$ or $\lambda r_n>1/4$ for all $n$, and each assertion of these theorems (that a condition holds, that recovery is possible, or that it is impossible) can be checked along such subsequences. The condition $\lambda r_n>1/4$ forces $r_n>1/(4\lambda)$, so the radius is of constant order and $(2r_n)^m\ge(2\lambda)^{-m}$.

\begin{proposition}[Large radius]\label{prop:dense-large}
Let $m$ be fixed, let $\lambda>1$ be a constant, let $r_0\in(1/4,1/2)$ be a constant, and assume $1/4<\lambda r_n\le r_0$.
\begin{enumerate}
\item[(a)] If $k\to\infty$, then exact recovery, and hence almost exact recovery, is possible.
\item[(b)] If $k$ is bounded along a subsequence, then almost exact recovery, and hence exact recovery, is impossible along that subsequence.
\end{enumerate}
\end{proposition}

The proof of part~(a) replaces common neighbours by paths of length three, as in Subsection~\ref{sec:large-r}, and uses the kernel $h_r(t)$, the function $\eta(r)$ and Lemmas~\ref{lem:three}, \ref{lem:decrease} and~\ref{lem:three-conc} from there. Part~(b) follows from Lemma~\ref{lem:dpair}. The standing assumption $\lambda r_n\le1/4$ is not used in this subsection.

\paragraph{Constants.} Put $c_0=1-(2r_0)^m$, $\gamma_0=(\lambda^m-1)(2\lambda)^{-m}$, $K_0=7/\gamma_0$,
\[
\delta_0=\frac{\min\{\lambda-1,\,1\}}{8\lambda},\qquad \kappa_0=\min\Bigl\{\frac1{4\lambda},\,1-2r_0\Bigr\}.
\]
Since $r_n>1/(4\lambda)$, we have $\delta_0\le(\lambda-1)r_n/2$ and $\delta_0\le r_n/2$, so $r_n+2\delta_0\le\min\{\lambda r_n,\,2r_n\}$, and $r_n+2\delta_0\le\lambda r_n\le r_0<1/2$. Moreover $(2\lambda r_n)^m\le1-c_0$ and $\gamma_n\ge\gamma_0$, because $(2r_n)^m\ge(2\lambda)^{-m}$ and $\gamma_n=(\lambda^m-1)(2r_n)^m$.

\begin{proof}[Proof of Proposition~\ref{prop:dense-large}\textnormal{(a)}]
Every subsequence contains a further subsequence in one of the two cases below, and in each of them exact recovery holds with probability $1-o(1)$.

\emph{Large $k$: $k\ge K_0\sqrt{n\log n}$.} Return the $k$ vertices of largest degree (Algorithm~\ref{alg:degree}). Given $X_i$ and $S$, the degree of $i\notin S$ is $\mathrm{Bin}(n-1,(2r_n)^m)$, and the degree of $i\in S$ is a sum of $n-k$ independent Bernoulli$((2r_n)^m)$ and $k-1$ independent Bernoulli$((2\lambda r_n)^m)$ variables. The mean degree of $i\in S$ is $(n-1)(2r_n)^m+(k-1)\gamma_n$. Put $x_n=3\sqrt{n\log n}$. Given $X_i$ and $S$, the degree $\deg i$ of every vertex $i\in[n]$, whether in $S$ or not, is a sum of $n-1$ independent Bernoulli variables, so its variance is at most $n$. Also $x_n/3\le n$. Bernstein's inequality gives deviations of size at least $x_n$ with probability at most $2n^{-9/4}$, so with probability $1-o(1)$ every $i\notin S$ has
\[
\deg i\le(n-1)(2r_n)^m+x_n
\]
and every $i\in S$ has
\[
\deg i\ge(n-1)(2r_n)^m+(k-1)\gamma_0-x_n.
\] Since $\gamma_0<1\le\sqrt{n\log n}$,
\[
(k-1)\gamma_0\ge7\sqrt{n\log n}-\gamma_0>6\sqrt{n\log n}=2x_n,
\]
so the $k$ largest degrees identify $S$, that is, $\Shat=S$ with probability $1-o(1)$. Hence exact recovery, and therefore almost exact recovery, is possible in this case.

\emph{Small $k$: $k<K_0\sqrt{n\log n}$.} Run Algorithm~\ref{alg:three} with $\varrho_n=\eta(r_n)^m$. Identify $\T^m$ with $[-1/2,1/2]^m$, so that $|u_l|\in[0,1/2]$ is the distance from $u_l$ to the origin, and let
\[
D=\bigl\{u\in\T^m:\ r_n+\delta_0\le|u_l|\le r_n+2\delta_0\ \text{for all }l\bigr\},
\]
a set of volume $(2\delta_0)^m$, and let $U_n$ be the set of $i\in S$ such that no $i'\in S\setminus\{i\}$ has $X_{i'}-X_i\in D$. Recall that $s_n=\sqrt6\,(n-2)^{3/2}\sqrt{\log n}$ and $\xi_n=s_n+3kn$, as in Subsection~\ref{sec:large-r}. Choose $n_0$ so that
\[
(n-2)(n-3)(\delta_0\kappa_0)^m>2s_n+6K_0n^{3/2}\sqrt{\log n}
\]
for $n\ge n_0$; then $(n-2)(n-3)(\delta_0\kappa_0)^m>2\xi_n$. Work on the event of Lemma~\ref{lem:three-conc}, which in the dense subgraph model has the same proof, because $A\ge A^0$ entrywise and $A_{uv}\ne A^0_{uv}$ only if $\{u,v\}\subseteq S$.

If $A_{ij}=1$ and $d(X_i,X_j)\le r_n$, then $F(X_j-X_i)\ge\varrho_n$, since $h_{r_n}(t)$ is non-increasing in $t$ and every coordinate distance is at most $r_n$. Hence
\[
P_{ij}\ge P^0_{ij}\ge (n-2)(n-3)\varrho_n-s_n,
\]
and the pair is not flagged. A pair $\{i,j\}\not\subseteq S$ with $A_{ij}=1$ has $d(X_i,X_j)\le r_n$, so $\Shat_0\subseteq S$.

Let $i,i'\in S$ with $u=X_{i'}-X_i\in D$. Then
\[
d(X_i,X_{i'})\in[r_n+\delta_0,\,r_n+2\delta_0]\subseteq(r_n,\lambda r_n],
\]
so $A_{ii'}=1$. For every coordinate, $r_n+\delta_0\le|u_l|$, and $r_n+\delta_0\le\min\{2r_n,1/2\}$, so Lemma~\ref{lem:decrease} and the monotonicity of $h_{r_n}(t)$ give
\[
h_{r_n}(|u_l|)\le h_{r_n}(r_n+\delta_0)\le h_{r_n}(r_n)-\delta_0\min\{r_n,\,1-2(r_n+\delta_0)\}\le h_{r_n}(r_n)-\delta_0\kappa_0,
\]
because $r_n>1/(4\lambda)$ and $r_n+\delta_0\le\lambda r_n\le r_0$. Using $x^m-(x-y)^m\ge y^m$ for $x\ge y\ge0$, we get $F(u)\le\varrho_n-(\delta_0\kappa_0)^m$. Then, exactly as in Proposition~\ref{prop:three},
\[
P_{ii'}\le P^0_{ii'}+3kn\le (n-2)(n-3)(\varrho_n-(\delta_0\kappa_0)^m)+s_n+3kn<(n-2)(n-3)\varrho_n-\xi_n,
\]
so $\{i,i'\}$ is flagged and $i\in\Shat_0$. Therefore $S\setminus\Shat\subseteq S\setminus\Shat_0\subseteq U_n$, and
\[
\PP(U_n\ne\emptyset)\le\EE|U_n|=k\bigl(1-(2\delta_0)^m\bigr)^{k-1}\to0
\]
as $k\to\infty$. Hence $\Shat=S$ with probability $1-o(1)$.
\end{proof}

\begin{proof}[Proof of Proposition~\ref{prop:dense-large}\textnormal{(b)}]
Suppose that $k\le k_0$ along a subsequence, for a constant $k_0$. Since $\rho_n=1-\gamma_n\ge1-(2\lambda r_n)^m\ge c_0$, we have $\rho_n^{\,k-1}\ge c_0^{\,k_0-1}$ along the subsequence. Lemma~\ref{lem:dpair}, which holds for every $\lambda r_n<1/2$, and $(n-k)/n\ge1/2$, which holds for large $n$ because $k$ is bounded, give
\[
\frac{\EE|S\setminus\Shat|}{k}\ge\frac12\,c_0^{\,2(k_0-1)}
\]
for every estimator $\Shat$ along the subsequence. As in the proof of Theorem~\ref{thm:dense-nec}(i), almost exact recovery fails along the subsequence, and hence so does exact recovery.
\end{proof}

\begin{proof}[Proof of Theorems~\ref{thm:dense-uncond} and~\ref{thm:dense-nec} when $\lambda r_n>1/4$]
Since $(2r_n)^m\ge(2\lambda)^{-m}$, the quantities $k(2r_n)^m$ and $(\lambda^m-1)(k-1)(2r_n)^m-\log k$ tend to infinity if and only if $k\to\infty$; moreover, if $k\le cn$ for a constant $c\in(0,1)$, then condition~\eqref{eq:dens-exact} holds automatically, because $(n-k)(2r_n)^m\ge(1-c)(2\lambda)^{-m}n$ and $\log k\le\log n$. Finally, $k\to\infty$ is equivalent to the statement that $k$ is not bounded along any subsequence.

Theorem~\ref{thm:dense-uncond}(a)--(b): each sufficient condition implies $k\to\infty$, and then exact recovery, hence almost exact recovery, is possible by Proposition~\ref{prop:dense-large}(a).

Theorem~\ref{thm:dense-nec}: if almost exact recovery, respectively exact recovery, is possible, then $k$ is bounded along no subsequence by Proposition~\ref{prop:dense-large}(b), so $k\to\infty$. Hence $k(2r_n)^m\to\infty$, respectively $(\lambda^m-1)(k-1)(2r_n)^m-\log k\to\infty$.
\end{proof}

\subsection{Recovery by induced stars for $\lambda r_n\le1/4$}\label{sec:star}

In this subsection, we prove Theorem~\ref{thm:dense-uncond}, parts~(a) and~(b), for $\lambda r_n\le1/4$. Note that $r_n<\lambda r_n\le1/4$. Then any two points of $\T^m$ whose coordinates differ by at most $\lambda r_n+r_n<1/2$ have distance equal to the largest coordinate difference.

We say that a vertex $i$ has an \emph{induced star of size $s$} if $i$ has $s$ neighbours in $A$ that are pairwise non-adjacent, that is, if the subgraph of $A$ induced by $i$ and these $s$ neighbours is a star with centre $i$ and $s$ leaves. We consider the induced-star algorithm (Algorithm~\ref{alg:star}), which flags the vertices that have an induced star of size $2^m+1$.

\begin{algorithm}
\caption{Induced-star flagging}\label{alg:star}
\begin{algorithmic}[1]
\Require adjacency matrix $A$, $k$, dimension $m$
\State $\Shat_0\gets\{i:\ \text{the neighbours of }i\text{ contain }2^m+1\text{ pairwise non-adjacent vertices}\}$
\State \Return $\Shat$: any $k$-subset of $\Shat_0$ if $|\Shat_0|\ge k$, otherwise $\Shat_0$ completed to size $k$ arbitrarily
\end{algorithmic}
\end{algorithm}

\begin{lemma}[No false positives]\label{lem:star-sound}
In the dense subgraph model, every vertex with an induced star of size $2^m+1$ belongs to $S$. Hence $\Shat_0\subseteq S$.
\end{lemma}

\begin{proof}
Let $i\notin S$. Every edge at $i$ is geometric (Lemma~\ref{lem:indep}), so the neighbours of $i$ have positions in the cube $B(X_i,r_n)$, of side $2r_n<1$. Split this cube into $2^m$ closed subcubes of side $r_n$. Two neighbours $u,w$ of $i$ whose positions lie in the same subcube satisfy $d(X_u,X_w)\le r_n$, and then $u$ and $w$ are adjacent: if $\{u,w\}\not\subseteq S$ the pair is adjacent because its distance is at most $r_n$; if $\{u,w\}\subseteq S$ it is adjacent because its distance is at most $r_n\le\lambda r_n$. Among $2^m+1$ neighbours of $i$, two lie in the same subcube, so they are adjacent, and $i$ has no induced star of size $2^m+1$.
\end{proof}

Next we show that a vertex of $S$ is flagged with probability exponentially close to one if another vertex of $S$ lies in its shell at distance at least $r_n+\delta$ from it. Put
\[
a_n=\frac{(n-k)\,r_n^{m-1}}{3\cdot4^{m-1}} .
\]

\begin{lemma}[Flagging a vertex with a shell neighbour]\label{lem:star-detect}
Let $k\le n-1$, $i\in S$ and $\delta\in(0,r_n]$, and suppose that some $j\in S\setminus\{i\}$ satisfies $r_n+\delta\le d(X_i,X_j)\le\lambda r_n$. Then, conditionally on $S$ and on the positions of $S$, with probability at least $1-2^me^{-a_n\delta}$ the vertex $i$ has an induced star of size $2^m+1$.
\end{lemma}

\begin{proof}
Translate so that $X_i=0$, and write $v=X_j$ and $|v|_\infty=r_n+\delta_0$, so that $\delta_0\ge\delta$; put $\delta'=\min\{\delta_0,r_n\}\ge\delta$. Let $l^*$ be a coordinate with $|v_{l^*}|=|v|_\infty$; after reflecting that coordinate we may assume $v_{l^*}>0$. Let $\vartheta=r_n/4$. For $\sigma\in\{-1,1\}^{m-1}$, indexed by the coordinates $l\ne l^*$, and $\tau\in\{-,+\}$ define the window $W_{\sigma,\tau}$ as follows.
\begin{itemize}
\item In a coordinate $l\ne l^*$: $[r_n-\vartheta,r_n]$ if $\sigma_l=+1$ and $[-r_n,-r_n+\vartheta]$ if $\sigma_l=-1$.
\item In coordinate $l^*$: $[-r_n,-r_n+\delta'/3]$ if $\tau=-$ and $[2\delta'/3,\delta')$ if $\tau=+$.
\end{itemize}
There are $2^{m-1}\cdot2=2^m$ windows. Each lies in $B(0,r_n)$ and has volume $(\delta'/3)\vartheta^{m-1}\ge(\delta/3)(r_n/4)^{m-1}$. We check three properties of any points $y\in W_{\sigma,\tau}$, $y'\in W_{\sigma',\tau'}$ with $(\sigma,\tau)\ne(\sigma',\tau')$.
\begin{enumerate}
\item \emph{The points are at distance more than $r_n$.} If $\tau\ne\tau'$, then in coordinate $l^*$ the difference is at least $2\delta'/3-(-r_n+\delta'/3)=r_n+\delta'/3>r_n$. If $\tau=\tau'$, then $\sigma\ne\sigma'$ differ in some coordinate $l\ne l^*$ and the difference there is at least $(r_n-\vartheta)-(-r_n+\vartheta)=3r_n/2>r_n$.
\item \emph{$y$ is at distance more than $r_n$ from $v$.} If $\tau=-$, then $v_{l^*}-y_{l^*}\ge r_n+\delta_0+r_n-\delta'/3>r_n$. If $\tau=+$, then $y_{l^*}<\delta'\le\delta_0$ and $v_{l^*}-y_{l^*}>r_n$.
\item \emph{The windows are pairwise disjoint}, by item~1.
\end{enumerate}
All coordinate differences are at most $\lambda r_n+r_n<1/2$, so these are torus distances. Now the $n-k$ vertices outside $S$ have i.i.d.\ uniform positions independent of the positions of $S$ (Lemma~\ref{lem:indep}). If every window contains a vertex $c_{\sigma,\tau}\notin S$, then $i$ is adjacent to each $c_{\sigma,\tau}$ because the pair is not inside $S$ and the distance is at most $r_n$; $i$ is adjacent to $j$ because $|v|_\infty\le\lambda r_n$; and by items~1--2 the vertices $c_{\sigma,\tau}$ are pairwise non-adjacent (they are not both in $S$) and non-adjacent to $j$ (the pair is not inside $S$ and the distance exceeds $r_n$). Thus $\{j\}\cup\{c_{\sigma,\tau}\}$ is an induced star of size $2^m+1$ at $i$. The probability that some window is empty is at most
\[
2^m\Bigl(1-\frac{\delta}{3}\Bigl(\frac{r_n}{4}\Bigr)^{m-1}\Bigr)^{n-k}\le2^m\exp\Bigl(-\frac{(n-k)\,\delta\,r_n^{m-1}}{3\cdot4^{m-1}}\Bigr)=2^me^{-a_n\delta}.
\]
\end{proof}

\begin{lemma}[Unflagged planted vertices]\label{lem:star-count}
Let $2\le k\le n-1$, and let $N_0=|S\setminus\Shat_0|$ be the number of vertices of $S$ that are not flagged by Algorithm~\ref{alg:star}. Put
\[
A_n=\frac{\min\{1,\lambda-1\}}{3\cdot2^{3m-2}}\,(n-k)(2r_n)^m .
\]
Then
\[
\frac{\EE N_0}{k}\le2^{1+m/2}e^{-(k-1)\gamma_n}+2^m(1+A_n)\,e^{-A_n/2}.
\]
\end{lemma}

\begin{proof}
Instead of using a common margin for all vertices of $S$, we let each vertex use its deepest shell neighbour. For $i\in S$ let
\[
D_i=\max\bigl\{d(X_i,X_j)-r_n:\ j\in S\setminus\{i\},\ r_n<d(X_i,X_j)\le\lambda r_n\bigr\},
\]
with $D_i=0$ if no other vertex of $S$ lies in the shell of $X_i$, so that $0\le D_i\le\delta_{\max}$, where $\delta_{\max}=(\lambda-1)r_n$. Put $\bar\delta=\min\{1,\lambda-1\}\,r_n\le\delta_{\max}$, so that $a_n\bar\delta=A_n$, and
\[
\phi(\delta)=\min\bigl\{1,\ 2^me^{-a_n\min\{\delta,\bar\delta\}}\bigr\},\qquad\delta\ge0 .
\]
If $D_i>0$, then Lemma~\ref{lem:star-detect} applies with $\min\{D_i,\bar\delta\}$ in place of $\delta$. Hence, conditionally on $S$ and on the positions of $S$, the vertex $i$ is not flagged with probability at most $\phi(D_i)$, and $\EE N_0\le k\,\EE\phi(D)$, where $D=D_i$ for a fixed $i\in S$.

\emph{Step 1: a layer-cake formula.} The function $\phi$ is non-increasing and Lipschitz, it is constant on $[\bar\delta,\infty)$, and $|\phi'(\delta)|=a_n2^me^{-a_n\delta}$ for $\delta_*<\delta<\bar\delta$, while $\phi'(\delta)=0$ for $\delta<\delta_*$, where $\delta_*=m\log2/a_n$. Since $\phi(D)=\phi(\bar\delta)+\int_0^{\bar\delta}\1\{D<\delta\}\,|\phi'(\delta)|\,d\delta$, Fubini's theorem gives
\begin{equation}\label{eq:star-layer}
\EE\phi(D)=\phi(\bar\delta)+\int_0^{\bar\delta}\PP(D<\delta)\,|\phi'(\delta)|\,d\delta .
\end{equation}

\emph{Step 2: the law of $D$.} Given $X_i$, the other $k-1$ positions of $S$ are i.i.d.\ uniform (Lemma~\ref{lem:indep}), and $D<\delta$ if and only if none of them lies in $X_i+\{u:\ r_n+\delta\le|u|_\infty\le\lambda r_n\}$, a set of volume $g(\delta)=(2\lambda r_n)^m-(2r_n+2\delta)^m$ for $0\le\delta\le\delta_{\max}$. The function $g$ is concave, with $g(0)=\gamma_n$ and $g(\delta_{\max})=0$, so that $g(\delta)\ge\gamma_n(1-\delta/\delta_{\max})$. Hence, for $0\le\delta\le\bar\delta$,
\[
\PP(D<\delta)=\bigl(1-g(\delta)\bigr)^{k-1}\le e^{-(k-1)g(\delta)}\le\exp\Bigl(-(k-1)\gamma_n\Bigl(1-\frac{\delta}{\delta_{\max}}\Bigr)\Bigr).
\]

\emph{Step 3: integration.} Write $\Gamma_n=(k-1)\gamma_n$ and $t_n=\Gamma_n\bar\delta/(A_n\delta_{\max})$, so that $\Gamma_n\delta/\delta_{\max}=t_na_n\delta$. By~\eqref{eq:star-layer}, Step~2 and the substitution $x=a_n\delta$,
\[
\EE\phi(D)\le\phi(\bar\delta)+2^m\int_{m\log2}^{A_n}e^{-\Gamma_n+(t_n-1)x}\,dx ,
\]
where the integral is zero if $A_n\le m\log2$. If $t_n\le1/2$, the integrand is at most $e^{-\Gamma_n}e^{-x/2}$, so the integral is at most $2^{1-m/2}e^{-\Gamma_n}$. If $t_n>1/2$, then $\Gamma_n=t_nA_n\delta_{\max}/\bar\delta>A_n/2$. The exponent $-\Gamma_n+(t_n-1)x$ is linear in $x$. If $t_n\le1$, it is at most its value at $x=m\log2$, which is at most $-\Gamma_n<-A_n/2$; if $t_n>1$, it is at most its value at $x=A_n$, which equals $-\Gamma_n(1-\bar\delta/\delta_{\max})-A_n\le-A_n$. In both cases the integrand is at most $e^{-A_n/2}$, so the integral is at most $A_ne^{-A_n/2}$. Since $\phi(\bar\delta)\le2^me^{-A_n}$, we obtain in all cases
\[
\EE\phi(D)\le2^{1+m/2}e^{-\Gamma_n}+2^me^{-A_n}+2^mA_ne^{-A_n/2}\le2^{1+m/2}e^{-\Gamma_n}+2^m(1+A_n)e^{-A_n/2},
\]
which proves the lemma.
\end{proof}

\begin{proof}[Proof of Theorem~\ref{thm:dense-uncond} for $\lambda r_n\le1/4$]
By Lemma~\ref{lem:star-sound}, $\Shat_0\subseteq S$, so $|\Shat_0|\le k$ and $\Shat\supseteq\Shat_0$ (if $|\Shat_0|=k$, then $\Shat=\Shat_0=S$). Hence $|S\setminus\Shat|\le N_0$ and $|\Shat\triangle S|=2|S\setminus\Shat|\le2N_0$, where $N_0$ is as in Lemma~\ref{lem:star-count}. By the definition of $C_{m,\lambda}$,
\[
A_n=\frac{4}{C_{m,\lambda}}\,(n-k)(2r_n)^m .
\]

\emph{Part~(a).} Suppose that $k(2r_n)^m\to\infty$. Every subsequence contains a further subsequence along which either $k\le c'n$ for a constant $c'\in(0,1)$ or $k/n\to1$. In the second case, almost exact recovery is trivial: $\Shat$ is a $k$-subset of $[n]$, so $|\Shat\triangle S|=2|\Shat\setminus S|\le2(n-k)=o(k)$. In the first case, $(k-1)\gamma_n\ge\frac12(\lambda^m-1)k(2r_n)^m\to\infty$, and $n-k\ge(1-c')n\ge(1-c')k/c'$, so that $A_n\ge4(1-c')k(2r_n)^m/(c'C_{m,\lambda})\to\infty$. Hence $\EE N_0/k\to0$ by Lemma~\ref{lem:star-count}, which applies because $k\le c'n\le n-1$. By Markov's inequality, for every $\varepsilon>0$,
\[
\PP\bigl(|\Shat\triangle S|\ge\varepsilon k\bigr)\le\PP(2N_0\ge\varepsilon k)\le\frac{2\,\EE N_0}{\varepsilon k}\to0 ,
\]
so almost exact recovery holds in this case as well.

\emph{Part~(b).} Exact recovery holds as soon as every $i\in S$ is flagged, so $\PP(\Shat\ne S)\le\PP(N_0\ge1)\le\EE N_0$. Condition~\eqref{eq:dens-exact} forces $(n-k)(2r_n)^m\to\infty$, so $k\le n-1$ for large $n$, and by Lemma~\ref{lem:star-count},
\[
\EE N_0\le2^{1+m/2}\exp\bigl(-\bigl((k-1)\gamma_n-\log k\bigr)\bigr)+2^mk(1+A_n)e^{-A_n/2}.
\]
The first term tends to zero because $(\lambda^m-1)(k-1)(2r_n)^m-\log k\to\infty$. For the second, $\log(1+A_n)\le1+A_n/4$, so
\[
k(1+A_n)e^{-A_n/2}\le\exp\Bigl(1+\log k-\frac{A_n}4\Bigr)=\exp\Bigl(1-\frac{(n-k)(2r_n)^m-C_{m,\lambda}\log k}{C_{m,\lambda}}\Bigr)\to0
\]
by~\eqref{eq:dens-exact}. Therefore $\Shat=S$ with probability $1-o(1)$.
\end{proof}

\section{Proof of Theorem~\ref{thm:uncond} for sparse graphs}\label{sec:sparse}

In this section we complete the proof of Theorem~\ref{thm:uncond}. By Sections~\ref{sec:cn} and~\ref{sec:large-r}, it remains to treat subsequences along which~\eqref{eq:D3} fails. Along such a subsequence $(2r_n)^m<2^{2m+17}\log n/n\to0$, so that $r_n\le1/4$ for large $n$. We therefore assume throughout this section that $r_n\le1/4$ and $n(2r_n)^m<2^{2m+17}\log n$. Then $r_n\to0$, so that $(2r_n)^{m(k-1)}\to0$ holds automatically, and we show that exact recovery, and hence almost exact recovery, is possible if condition~\eqref{eq:clique-cond} holds. We work in the planted clique model of Definition~\ref{def:clique} and put
\[
M_n=\max\bigl\{\sqrt{n(2r_n)^m\log n},\ \log n\bigr\}.
\]
Every subsequence contains a further subsequence along which either $k\ge13M_n$ for all $n$ or $k<13M_n$ for all $n$, and we treat the two cases separately.

\subsection{Large cliques: degrees}

Assume $k\ge13M_n$. We show that the largest-degree algorithm (Algorithm~\ref{alg:degree}) is exactly correct with high probability. As in Section~\ref{sec:cn}, a vertex $i\notin S$ has $\deg i\sim\mathrm{Bin}(n-1,(2r_n)^m)$, and a vertex $i\in S$ has $\deg i=(k-1)+B_i$ with $B_i\sim\mathrm{Bin}(n-k,(2r_n)^m)$. Since $(2r_n)^m\le1/2$, the mean degree of a vertex of $S$ exceeds that of a vertex outside $S$ by $(k-1)(1-(2r_n)^m)\ge(k-1)/2$. Each of these binomials has mean at most $n(2r_n)^m$. Put $y_n=3M_n$, and apply Bernstein's inequality in the form recalled in the proof of Lemma~\ref{lem:cn}. If $n(2r_n)^m\ge\log n$, then $M_n=\sqrt{n(2r_n)^m\log n}\le n(2r_n)^m$, and a deviation of size at least $y_n$ has probability at most
\[
2\exp\Bigl(-\frac{9\,n(2r_n)^m\log n}{2\bigl(n(2r_n)^m+M_n\bigr)}\Bigr)\le2\exp\Bigl(-\frac94\log n\Bigr).
\]
If $n(2r_n)^m<\log n$, then $M_n=\log n$, and the same probability is at most
\[
2\exp\Bigl(-\frac{9\log^2n}{2\bigl(n(2r_n)^m+\log n\bigr)}\Bigr)\le2\exp\Bigl(-\frac94\log n\Bigr).
\]
By a union bound over the $n$ vertices, with probability $1-o(1)$ every $i\notin S$ has $\deg i\le(n-1)(2r_n)^m+y_n$ and every $i\in S$ has $\deg i\ge(n-1)(2r_n)^m+(k-1)/2-y_n$. Since $M_n\ge\log n>1$, we have $(k-1)/2\ge(13M_n-1)/2>6M_n=2y_n$, so the $k$ largest degrees identify $S$, that is, $\Shat=S$ with probability $1-o(1)$.

\subsection{Small cliques}

Assume $k<13M_n$. Since $n(2r_n)^m<2^{2m+17}\log n$, we have $M_n<2^{m+9}\log n$, so that $k<13\cdot2^{m+9}\log n$. In particular, $k\le n/2$ for large $n$, and
\[
\frac{k^2}n\to0,\qquad k^2(2r_n)^m\to0 .
\]
We use the sparse-clique algorithm (Algorithm~\ref{alg:sparse}). It combines the induced-star test of Algorithm~\ref{alg:star} with a test at graph distance two, and, when these tests do not flag exactly $k$ vertices, it looks for a $k$-clique formed by the endpoints of an edge and their common neighbours. For a vertex $i$, let $W_i$ be the set of vertices at graph distance one or two from $i$.

\begin{algorithm}
\caption{Sparse-clique recovery}\label{alg:sparse}
\begin{algorithmic}[1]
\Require adjacency matrix $A$, $k$, dimension $m$
\State $F_1\gets\{i:\ \text{the neighbours of }i\text{ contain }2^m+1\text{ pairwise non-adjacent vertices}\}$
\State $F_2\gets\{i:\ W_i\text{ contains }4^m+2\text{ pairwise non-adjacent vertices}\}$
\If{$|F_1\cup F_2|=k$}
\State \Return $\Shat=F_1\cup F_2$
\EndIf
\For{each edge $\{u,v\}$ of $A$, in a fixed order}
\State $T\gets\{u,v\}\cup\{w:\ A_{uw}=A_{vw}=1\}$
\If{$|T|=k$ and $T$ is a clique}
\State \Return $\Shat=T$
\EndIf
\EndFor
\State \Return $\Shat$: $F_1\cup F_2$ completed to size $k$ arbitrarily
\end{algorithmic}
\end{algorithm}

For fixed $m$, Algorithm~\ref{alg:sparse} runs in polynomial time: $F_1$ and $F_2$ are found by examining all sets of $2^m+1$ neighbours and all sets of $4^m+2$ vertices of $W_i$, respectively, and the loop examines at most $n^2$ edges. The vertices in $F_1$ are those flagged by Algorithm~\ref{alg:star}, and we use the quantity $a_n$ of Subsection~\ref{sec:star}. The two lemmas on induced stars in Subsection~\ref{sec:star} carry over to the planted clique model as follows.

Lemma~\ref{lem:star-sound} holds in the planted clique model, with the same proof: two neighbours $u,w$ of a vertex $i\notin S$ whose positions lie in the same subcube of $B(X_i,r_n)$ are adjacent, because either both lie in $S$, and all pairs inside $S$ are adjacent, or the pair is not inside $S$ and $d(X_u,X_w)\le r_n$. Hence $F_1\subseteq S$.

\begin{lemma}[Flagging a clique vertex with a long edge]\label{lem:star-clique}
Consider the planted clique model with $r_n\le1/4$. Let $k\le n-1$, $i\in S$ and $\delta\in(0,r_n]$, and suppose that some $j\in S\setminus\{i\}$ satisfies $d(X_i,X_j)\ge r_n+\delta$. Then, conditionally on $S$ and on the positions of $S$, with probability at least $1-2^me^{-a_n\delta}$ the vertex $i$ has an induced star of size $2^m+1$.
\end{lemma}

\begin{proof}
We follow the proof of Lemma~\ref{lem:star-detect}. Translate so that $X_i=0$, identify $\T^m$ with $[-1/2,1/2)^m$, and write $v=X_j$ and $|v|_\infty=r_n+\delta_0$, so that $\delta\le\delta_0\le1/2-r_n$. Define $\delta'$, $l^*$, $\vartheta$ and the windows $W_{\sigma,\tau}$ as in that proof, except that the window in coordinate $l^*$ for $\tau=-$ is the half-open interval $(-r_n,-r_n+\delta'/3]$; after reflecting coordinate $l^*$ we have $r_n<v_{l^*}\le1/2$. All coordinates of points in the windows lie in $[-r_n,r_n]$ and $2r_n\le1/2$, so coordinate differences between such points are circle distances, and items~1 and~3 of that proof hold verbatim. For item~2, let $y\in W_{\sigma,\tau}$. If $\tau=+$, then $0\le y_{l^*}<\delta'\le\delta_0$, so that $r_n<v_{l^*}-y_{l^*}\le v_{l^*}\le1/2$. If $\tau=-$, then
\[
r_n<2r_n+\delta_0-\frac{\delta'}3\le v_{l^*}-y_{l^*}<v_{l^*}+r_n\le\frac12+r_n ,
\]
and hence $1-(v_{l^*}-y_{l^*})>1/2-r_n\ge r_n$, because $r_n\le1/4$. In both cases the circle distance between $v_{l^*}$ and $y_{l^*}$ exceeds $r_n$, so $d(v,y)>r_n$. Finally, $i$ is adjacent to $j$ because both lie in $S$, and the rest of the proof of Lemma~\ref{lem:star-detect} applies without change.
\end{proof}

\begin{lemma}[No false positives at distance two]\label{lem:twohop-sound}
In the planted clique model with $r_n\le1/4$, every vertex in $F_2$ belongs to $S$. Hence $F_1\cup F_2\subseteq S$.
\end{lemma}

\begin{proof}
Let $i\notin S$, and let $I\subseteq W_i$ consist of pairwise non-adjacent vertices. Since $S$ is a clique, at most one vertex of $I$ lies in $S$. Let $w\in I\setminus S$. If $w$ is adjacent to $i$, then $d(X_w,X_i)\le r_n$, because $i\notin S$. Otherwise, $w$ is adjacent to a neighbour $j$ of $i$; then $d(X_j,X_i)\le r_n$ because $i\notin S$, and $d(X_w,X_j)\le r_n$ because $w\notin S$. In both cases $d(X_w,X_i)\le2r_n$. Thus the positions of $I\setminus S$ lie in $B(X_i,2r_n)$, a product of $m$ arcs of length $4r_n\le1$. Splitting each arc into four arcs of length $r_n$ gives $4^m$ cells, and any two points in the same cell are within distance $r_n$. Two vertices of $I\setminus S$ are non-adjacent and not both in $S$, so their distance exceeds $r_n$, and they lie in different cells. Hence $|I\setminus S|\le4^m$ and $|I|\le4^m+1$, so that $i\notin F_2$. The second claim follows from the first and from $F_1\subseteq S$.
\end{proof}

\begin{lemma}[Flagging all clique vertices at distance two]\label{lem:twohop-detect}
Consider the planted clique model with $r_n\le1/4$ and $k\le n/2$, and put $q_n=1-(1-(2r_n)^m)^{n-k}$. If $kq_n\ge2(4^m+3)$, then
\[
\PP(S\not\subseteq F_2)\le\binom k2(6r_n)^m+\frac4{kq_n} .
\]
\end{lemma}

\begin{proof}
Write $p=(2r_n)^m$. Condition on $S$ and on the positions of $S$, and let $\Omega_n$ be the event that these positions are pairwise at distance more than $3r_n$. For distinct $u,v\in S$, $\PP(d(X_u,X_v)\le3r_n)\le(6r_n)^m$, so $\PP(\Omega_n^c)\le\binom k2(6r_n)^m$. On $\Omega_n$, the balls $B_j=B(X_j,r_n)$, $j\in S$, are pairwise disjoint. By Lemma~\ref{lem:indep}, the $n-k$ positions outside $S$ are i.i.d.\ uniform and independent of the positions of $S$. Let $N$ be the number of $j\in S$ such that $B_j$ contains the position of some vertex outside $S$. A ball $B_j$ receives no such position with probability $(1-p)^{n-k}=1-q_n$, and two disjoint balls both receive none with probability $(1-2p)^{n-k}\le(1-p)^{2(n-k)}$. Hence the indicators of the empty balls are pairwise non-positively correlated, and, given the positions of $S$ on $\Omega_n$, $N$ has mean $kq_n$ and variance at most $kq_n$. By Chebyshev's inequality, $N<kq_n/2$ with conditional probability at most $4/(kq_n)$.

Now suppose that $\Omega_n$ holds and $N\ge kq_n/2\ge4^m+3$, and fix $i\in S$. At least $4^m+2$ vertices $j\in S\setminus\{i\}$ have a vertex $w_j\notin S$ with $X_{w_j}\in B_j$. Each $w_j$ is adjacent to $j$, which is adjacent to $i$, and $w_j\ne i$, so $w_j\in W_i$. For two such vertices $j\ne j'$, $d(X_{w_j},X_{w_{j'}})\ge d(X_j,X_{j'})-2r_n>r_n$, so $w_j$ and $w_{j'}$ are non-adjacent, as neither lies in $S$. Hence $i\in F_2$, which proves the lemma.
\end{proof}

\begin{lemma}[A unique $k$-clique]\label{lem:unique-clique}
Consider the planted clique model with $r_n<1/3$ and $k\le n/2$. The expected number of $k$-cliques of the graph other than $S$ is at most $\Lambda_n\exp(2^mk^2/(n-k))$. Moreover, with probability at least $1-(4r_n)^m$, some edge $\{u,v\}\subseteq S$ satisfies $\{u,v\}\cup\{w:A_{uw}=A_{vw}=1\}=S$.
\end{lemma}

\begin{proof}
Let $T\ne S$ be a $k$-subset of $[n]$, let $s=|T\cap S|$, and put $B=T\setminus S$, which is nonempty because $|T|=|S|$. If $T$ is a clique, then the positions of $B$ are pairwise within distance $r_n$, because pairs not inside $S$ are adjacent only within distance $r_n$, and every vertex of $T\cap S$ lies within distance $r_n$ of a fixed vertex $b_0\in B$. The positions are i.i.d.\ uniform and independent of $S$ (Lemma~\ref{lem:indep}). By Lemma~\ref{lem:close}, applied to $B$, and since $B(X_{b_0},r_n)$ has volume $(2r_n)^m$,
\[
\PP(T\text{ is a clique})\le\bigl((k-s)\,r_n^{k-s-1}\bigr)^m(2r_n)^{ms}\le k^m\,2^{ms}\,r_n^{m(k-1)} .
\]
There are $\binom ks\binom{n-k}{k-s}$ such sets $T$. Moreover, $\binom ks\le k^s/s!$ and $\binom{n-k}{k-s}\le\binom n{k-s}$, and
\[
\binom n{k-s}\Big/\binom nk=\prod_{i=0}^{s-1}\frac{k-i}{n-k+s-i}\le\Bigl(\frac k{n-k}\Bigr)^s .
\]
Hence the expected number of $k$-cliques other than $S$ is at most
\[
\sum_{s=0}^{k-1}\frac{k^s}{s!}\Bigl(\frac k{n-k}\Bigr)^s\binom nk\,k^m\,2^{ms}\,r_n^{m(k-1)}\le\Lambda_n\sum_{s\ge0}\frac1{s!}\Bigl(\frac{2^mk^2}{n-k}\Bigr)^s=\Lambda_n\exp\Bigl(\frac{2^mk^2}{n-k}\Bigr).
\]
For the second claim, fix distinct $u,v\in S$. They are adjacent, and $d(X_u,X_v)>2r_n$ with probability at least $1-(4r_n)^m$. In that case no vertex outside $S$ is adjacent to both $u$ and $v$, since it would lie within distance $r_n$ of both, whereas every vertex of $S\setminus\{u,v\}$ is adjacent to both. Hence $\{u,v\}\cup\{w:A_{uw}=A_{vw}=1\}=S$.
\end{proof}

\begin{proof}[Proof of Theorem~\ref{thm:uncond} for small cliques]
Assume~\eqref{eq:clique-cond}. By Lemma~\ref{lem:twohop-sound}, $F_1\cup F_2\subseteq S$, so Algorithm~\ref{alg:sparse} returns $S$ whenever $F_1\cup F_2=S$. Every subsequence has a further subsequence along which one of the following holds:
\begin{itemize}
\item[(A)] $k$ is bounded and $n(2r_n)^m\to\infty$;
\item[(B)] $k\to\infty$ and $kn(2r_n)^m\to\infty$;
\item[(C)] $kn(2r_n)^m$ is bounded and $\Lambda_n\to0$.
\end{itemize}
Indeed, if $kn(2r_n)^m$ is unbounded along a subsequence, then it tends to infinity along a further subsequence, and along a yet further one either $k$ is bounded, which gives~(A), or $k\to\infty$, which gives~(B). If $kn(2r_n)^m$ is bounded along a subsequence, condition~\eqref{eq:clique-cond} forces $\Lambda_n\to0$ along it, which gives~(C). We show that $\Shat=S$ with probability $1-o(1)$ in each case.

\emph{Case (A).} Fix $i\in S$, and let $L_i$ be the event that some $j\in S\setminus\{i\}$ has $d(X_i,X_j)\ge3r_n/2$. Given $X_i$, the other $k-1$ positions of $S$ are i.i.d.\ uniform (Lemma~\ref{lem:indep}), and $L_i$ fails if and only if all of them lie within distance less than $3r_n/2$ of $X_i$, that is, in a cube of side $3r_n<1$; hence $\PP(L_i^c)=(3r_n)^{m(k-1)}$. On $L_i$, Lemma~\ref{lem:star-clique} with $\delta=r_n/2$ shows that $i\notin F_1$ with conditional probability at most $2^me^{-a_nr_n/2}$, and, since $n-k\ge n/2$,
\[
a_n\,\frac{r_n}2=\frac{(n-k)\,r_n^m}{6\cdot4^{m-1}}\ \ge\ \frac{n(2r_n)^m}{3\cdot2^{3m}} .
\]
Summing over the $k$ vertices of $S$,
\[
\PP(F_1\ne S)\le k\,(3r_n)^{m(k-1)}+2^mk\exp\Bigl(-\frac{n(2r_n)^m}{3\cdot2^{3m}}\Bigr),
\]
which tends to zero because $k$ is bounded, $r_n\to0$ and $n(2r_n)^m\to\infty$. Hence $F_1\cup F_2=S$, and $\Shat=S$, with probability $1-o(1)$.

\emph{Case (B).} Since $n-k\ge n/2$, we have $(1-(2r_n)^m)^{n-k}\le e^{-n(2r_n)^m/2}$. As $1-e^{-x}\ge(1-e^{-1})\min\{x,1\}$ for $x\ge0$,
\[
kq_n\ge(1-e^{-1})\min\Bigl\{\frac{kn(2r_n)^m}2,\ k\Bigr\}\to\infty .
\]
Moreover, $\binom k2(6r_n)^m\le3^mk^2(2r_n)^m\to0$. By Lemma~\ref{lem:twohop-detect}, $F_2=S$, and hence $\Shat=S$, with probability $1-o(1)$.

\emph{Case (C).} Since $r_n\to0$, we have $r_n<1/3$ for large $n$. By Lemma~\ref{lem:unique-clique} and Markov's inequality, with probability at least $1-\Lambda_n\exp(2^mk^2/(n-k))-(4r_n)^m=1-o(1)$, the set $S$ is the only $k$-clique of the graph and some edge $\{u,v\}\subseteq S$ satisfies $\{u,v\}\cup\{w:A_{uw}=A_{vw}=1\}=S$. On this event, Algorithm~\ref{alg:sparse} returns $S$. Indeed, if $|F_1\cup F_2|=k$, then $F_1\cup F_2=S$ because $F_1\cup F_2\subseteq S$. Otherwise, the loop reaches an edge whose set $T$ is a $k$-clique, at the latest at the edge $\{u,v\}$, and every such $T$ equals $S$.

Therefore $\Shat=S$ with probability $1-o(1)$ along every subsequence of the kind above, and hence along the whole sequence.
\end{proof}

Together with Sections~\ref{sec:cn} and~\ref{sec:large-r}, this completes the proof of Theorem~\ref{thm:uncond}.

\begin{acks}[Acknowledgments]
During the preparation of this work, the author used Anthropic's Claude Opus 5.5 Max interactively to detail the technical proofs and refine the language. The author reviewed, revised, and edited the content as needed and takes full responsibility for the content of the manuscript.
\end{acks}

\end{document}